\documentclass[11pt]{article}
\usepackage[margin=1in]{geometry}

\usepackage{caption}
\usepackage{subcaption}
\usepackage{amsmath, amssymb} 
\usepackage{tikz}
\usetikzlibrary{arrows.meta,positioning,calc,backgrounds}
\usepackage{mathtools}
\usepackage{amsthm}
\usepackage{enumitem}

\usepackage[authoryear,round]{natbib}
\usetikzlibrary{calc,positioning}

\usepackage{algorithm}
\usepackage{algorithmic}
\usepackage{tabularx}

\newtheorem{example}{Example}
\newtheorem{theorem}{Theorem}
\newtheorem{definition}{Definition}

\newtheorem{assumption}{Assumption}
\newtheorem{lemma}{Lemma}
\newtheorem{proposition}{Proposition}

\newtheorem{corollary}{Corollary}
\newtheorem{remark}{Remark}

\usepackage[dvipsnames]{xcolor}        

\usepackage[colorlinks=true, linkcolor={rgb,255:red,0;green,20;blue,115}, citecolor={rgb,255:red,0;green,20;blue,115}]{hyperref}

\usepackage{breakurl}

\usepackage{cleveref}

\usepackage{enumitem}
\usepackage{bbding}
\usepackage{bm}

\crefformat{subfigure}{#2Fig.~#1#3}
\Crefformat{subfigure}{#2Fig.~#1#3}

\crefname{theorem}{Theorem}{Theorems}
\crefname{lemma}{Lemma}{Lemmas}
\crefname{property}{Property}{Properties}
\crefname{assumption}{Assumption}{Assumptions}
\crefname{proposition}{Proposition}{Propositions}
\crefname{property}{Property}{Properties}
\crefname{corollary}{Corollary}{Corollaries}
\crefname{figure}{Fig.}{Figs.}
\crefname{section}{Section}{Sections}
\crefname{definition}{Definition}{Definitions}
\crefname{table}{Table}{Tables}

\crefname{algorithm}{Algorithm}{Algorithms}
\crefname{example}{Example}{Examples}
\crefname{remark}{Remark}{Remarks}
\crefname{appendix}{Appendix}{Appendices}
\crefname{section}{Section}{Sections}

\usepackage{float}
\usepackage{placeins}

\DeclareMathOperator{\Pa}{\mathrm{Pa}}

\DeclareMathOperator{\std}{\mathrm{std}}

\usepackage{titletoc}

\usepackage[textsize=tiny]{todonotes}

\usepackage{adjustbox}

\usepackage{centernot}

\newdimen\arrowsize

\pgfarrowsdeclare{arcsq}{arcsq}
{
	\arrowsize=0.5pt
	\advance\arrowsize by .5\pgflinewidth
	\pgfarrowsleftextend{-10\arrowsize-.10\pgflinewidth}
	\pgfarrowsrightextend{.10\pgflinewidth}
}
{
	\arrowsize=0.5pt
	\advance\arrowsize by .5\pgflinewidth
	\pgfsetdash{}{0pt} 
	\pgfsetroundjoin   
	\pgfsetroundcap    
	\pgfpathmoveto{\pgfpoint{0\arrowsize}{0\arrowsize}}
	\pgfpatharc{-90}{-130}{7\arrowsize}
	\pgfusepathqstroke
	\pgfpathmoveto{\pgfpointorigin}
	\pgfpatharc{90}{130}{7\arrowsize}
	\pgfusepathqstroke
}
\pgfarrowsdeclare{arcsqblue}{arcsqblue}
{
	\arrowsize=0.5pt 
	\advance\arrowsize by .5\pgflinewidth
	\pgfarrowsleftextend{-12\arrowsize-.10\pgflinewidth}
	\pgfarrowsrightextend{.10\pgflinewidth}
}
{
	\arrowsize=0.8pt 
	\advance\arrowsize by .5\pgflinewidth
	\pgfsetdash{}{0pt} 
	\pgfsetroundjoin   
	\pgfsetroundcap    
	\pgfsetcolor{blue} 
	\pgfsetlinewidth{1.5pt} 
	\pgfpathmoveto{\pgfpoint{0\arrowsize}{0\arrowsize}}
	\pgfpatharc{-90}{-130}{6\arrowsize}
	\pgfusepathqstroke
	\pgfpathmoveto{\pgfpointorigin}
	\pgfpatharc{90}{130}{6\arrowsize}
	\pgfusepathqstroke
}

\tikzset{
    every path/.style={line width=0.75pt},
    every node/.style={font=\normalsize,inner sep=0pt,
        text=black,
        text opacity=1},
    selection/.style={
        draw,
        rectangle,
        fill=black!50,
        minimum width=5.5mm,
        minimum height=5.5mm,text=white,
    },
    latent/.style={
        draw,
        circle,
        dash pattern={on 3.0pt off 2.5pt},
        fill=black!50,
        line width=1.0pt, minimum size=5.5mm,text=white,
    },
    obs/.style={
        circle, draw=Gray, fill=Gray!10, line width=0.8pt, minimum size=5.5mm
    },
    geneobs/.style={
        rectangle,
        rounded corners=2pt,
        draw=Gray,
        fill=Gray!10,
        line width=0.8pt,
        minimum width=7.5mm,
        minimum height=5.5mm
    },
   target/.style={
        circle, 
        draw=OrangeRed, 
        fill=OrangeRed!10, 
        line width=1.5pt, 
        minimum size=5.5mm, 
        inner sep=0pt
   },
   genetarget/.style={
        rectangle,
        rounded corners=2pt,
        draw=OrangeRed,
        fill=OrangeRed!10,
        line width=1.5pt,
        minimum width=7.5mm,
        minimum height=5.5mm,
        inner sep=0pt
    },
    mb/.style={
        circle, 
        draw=RoyalBlue, 
        fill=RoyalBlue!10, 
        line width=1pt, 
        minimum size=5.5mm, 
        inner sep=0pt
    }
    }
\usetikzlibrary{arrows.meta}

\makeatletter
\pgfarrowsdeclare{circle}{circle}
{
    \pgfarrowsleftextend{0pt}
    \pgfarrowsrightextend{6\pgflinewidth}
}
{
    \pgfpathcircle{\pgfqpoint{1.5pt}{0pt}}{1.5pt} 
    \pgfusepathqstroke 
}
\makeatother

\usepackage{xspace}
\newcommand{\eg}{e.g.\@\xspace}           
\newcommand{\ie}{i.e.\@\xspace}           

\usepackage{threeparttable}
\usepackage{booktabs}    
\usepackage{multirow}    
\usepackage{xcolor}      
\usepackage{colortbl}    
\usepackage{pifont}      
\usepackage{fontawesome5}
\usepackage{arydshln} 
\usepackage{array}
\newcolumntype{C}[1]{>{\centering\arraybackslash}m{#1}}

\definecolor{lightblue}{RGB}{220,240,244}

\newlength{\localfigbodyheight}
\newlength{\seqfigbodyheight}
\date{}

\begin{document}

\title{
Discovering Multiple Root Causes with Few Anomalous Samples:\\ A Causal Graphical Approach under Mean-Shift Interventions
}

\author{Xichen Guo\textsuperscript{1}, Feng Xie\textsuperscript{*1}, Zheng Li\textsuperscript{2}, Jinzhou Li\textsuperscript{3}, Yan Zeng\textsuperscript{1}, \\Zhi Geng\textsuperscript{1,4}, Ruichu Cai\textsuperscript{5,6}, and Kun Zhang\textsuperscript{7,8}%
}

\maketitle

\begingroup
\makeatletter
\insert\footins{%
    \reset@font\footnotesize
    \interlinepenalty\interfootnotelinepenalty
    \splittopskip\footnotesep
    \splitmaxdepth\dp\strutbox
    \floatingpenalty\@MM
    \hsize\columnwidth
    \@parboxrestore
    \noindent
    \textsuperscript{1}Department of Applied Statistics, Beijing Technology and Business University, Beijing, China. 
    \textsuperscript{2}College of Computer Science and Artificial Intelligence, Fudan University, Shanghai, China.
    \textsuperscript{3}Department of Statistics and Data Science, National University of Singapore, Singapore.
    \textsuperscript{4}School of Mathematical Sciences, Peking University, Beijing, China. 
    \textsuperscript{5}School of Computer Science, Guangdong University of Technology, Guangzhou, China. 
    \textsuperscript{6}Peng Cheng Laboratory, Shenzhen, China. 
    \textsuperscript{7}Department of Philosophy, Carnegie Mellon University, Pittsburgh, USA. 
    \textsuperscript{8}Mohamed bin Zayed University of Artificial Intelligence, Abu Dhabi, United Arab Emirates.
    *Corresponding author: Feng Xie (e-mails: fengxie@btbu.edu.cn).\par
}
\makeatother
\endgroup

\begin{abstract}
We study the identification of multiple root causes from observational data and a small number of anomalous samples under nonlinear structural equation models with additive mean-shift interventions. To this end, we propose a local Parent-based Residual Mean-shift (PRiM) score, which quantifies abnormality by measuring shifts in residual means relative to the observational residual standard deviation after adjusting for candidate parent variables. We establish that the multiple root cause set is uniquely identifiable when the causal graph is known, and, under a mild non-absorption condition, is the unique minimum cardinality support induced by candidate DAGs in the Markov equivalence class. Building on these identifiability results, we develop two root-cause recovery algorithms, namely, a standard PRiM-score algorithm and a local PRiM-score algorithm, and establish their asymptotic consistency. Experiments on synthetic and real-world datasets demonstrate the effectiveness of the proposed methods in identifying multiple root causes. 
\end{abstract}


\section{Introduction}
\label{sec:introduction}

\begin{figure}[t]
    \centering
    \includegraphics[
        trim=0.0cm 0.2cm 0.0cm 0.2cm,
        clip,
        width=0.6\columnwidth,
        page=1
    ]{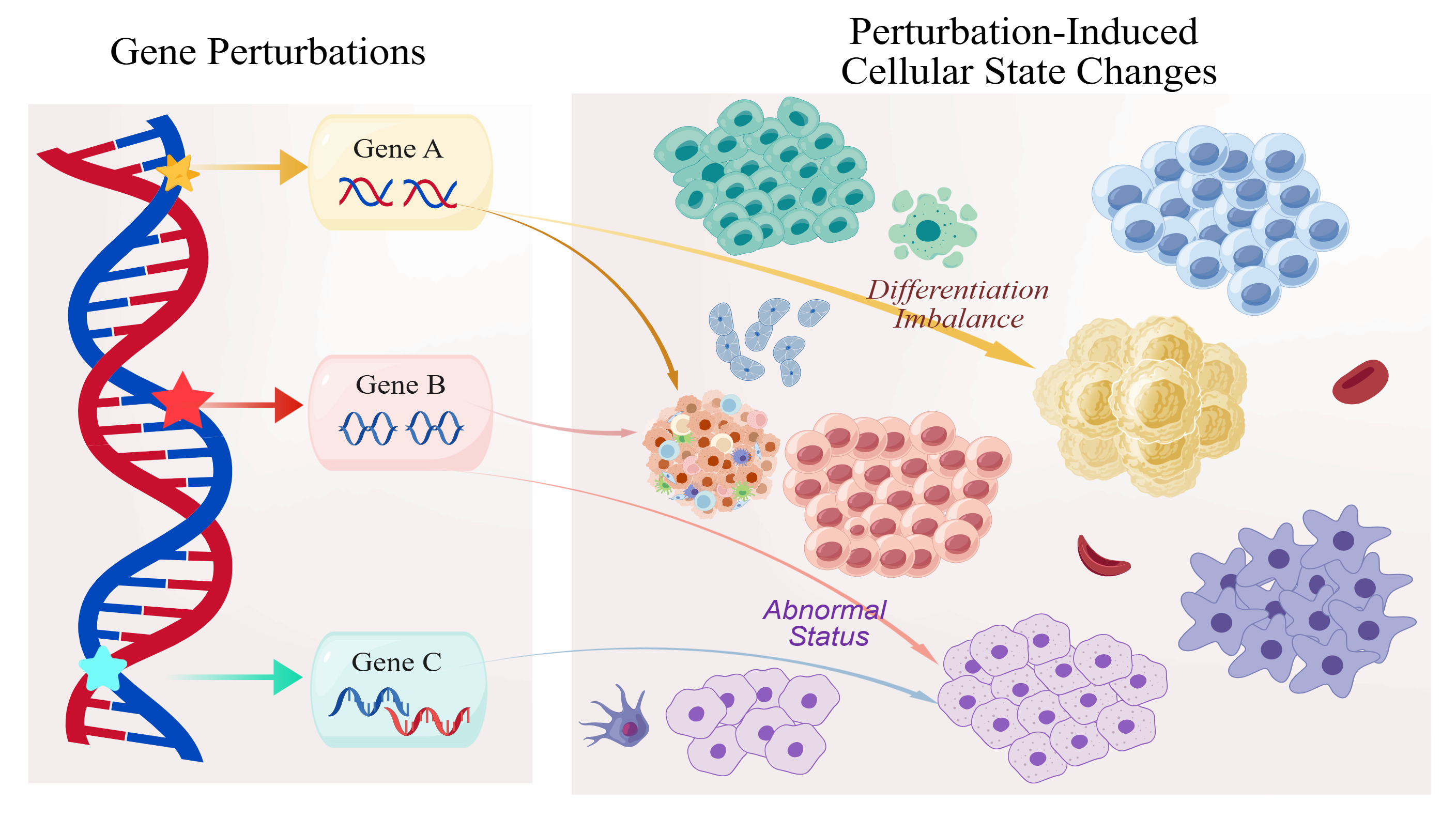}
    \caption{Schematic illustration of cellular state changes induced by single-gene and polygenic perturbations. Such perturbations may disrupt normal cellular processes and lead to abnormal cellular states \cite{norman2019exploring}. More details are provided in Section~\ref{sec_real_data}.}
    \label{fig:cell}
\end{figure}

Root cause analysis (RCA) aims to identify the underlying factors responsible for observed anomalies in complex systems. It has become an increasingly important problem across a wide range of domains, including engineering \cite{zhuo2026abigx,jiang2023partial,liu2025semi,susto2017anomaly,liu2021microhecl,ikram2022root,mehling2026enabling}, IT operations\cite{whitney2013root,huang2025opdiag,drasar2019operations}, and biomedicine \cite{li2026mechanisms,latino2015effectiveness,kellogg2017our,strobl2023identifying,strobl2024counterfactual}. Modern systems often consist of many interacting components, where anomalous behaviors can be readily detected from observational data, but identifying the variables that truly drive these anomalies remains challenging. This difficulty is further amplified by high dimensionality and complex dependency structures among variables. For example, in biomedicine, diseases such as cancer often involve alterations in single or multiple driver genes, which may propagate through gene regulatory networks and induce widespread changes in downstream gene expression \cite{vogelstein2013cancer,fearon1990genetic,jungwirth2022mutational,smit2020driver}. As illustrated in Figure~\ref{fig:cell}, single-gene and combinatorial perturbations can disrupt normal cellular processes and induce abnormal cellular states \cite{norman2019exploring}. 
Therefore, a central challenge in RCA is to identify the variables where perturbations originate and distinguish them from those affected by downstream propagation.

Some existing RCA approaches identify candidate root causes by assessing statistical associations between observed variables and anomalous events \cite{luo2014correlating,zeng2014mining,wang2020root}. Although such approaches can help localize potential causes, statistical associations alone cannot reliably distinguish causal origins from downstream effects or spurious correlations \cite{nagalapatti2025robust,li2025root}. This limitation motivates the development of causal RCA methods that exploit causal mechanisms to identify the underlying sources of observed anomalies. In this context, existing causal RCA methods differ in how they utilize causal structural information: some identify root causes without explicitly reconstructing the causal graph, whereas others rely on known or learned causal structures.

One line of research investigates causal RCA without explicitly reconstructing the underlying causal graph. For example, \cite{orchard2024root} proposes the SCORE ORDERING algorithm and establishes guarantees for single root-cause recovery under additional structural assumptions such as polytrees. From an information-theoretic perspective, \cite{ebtekar2025toward} investigates the propagation of outliers through causal mechanisms and establishes theoretical properties governing the relationship between upstream and downstream anomalies. Moreover, \cite{varici2021scalable} identifies intervention targets with altered noise variances using differences between observational and interventional precision matrices. Related recent work by \cite{li2025root} studies identifiability for RCA under mean-shift interventions using Cholesky decomposition in the linear structural equation model. Building upon these foundations, \cite{schkoda2026root} extended the scope to unknown cyclic graphs, employing regression methods to isolate a short list of potential root causes. More recently, \cite{lin2026stablerca} proposes StableRCA, which detects changes in conditional distributions using estimated local Markov boundaries. Despite these advances, such approaches may rely on restrictive structural or functional assumptions, posing challenges for multiple root-cause recovery under flexible causal mechanisms.

Another line of research explicitly exploits causal structural information for RCA. These graph-based approaches can be broadly divided into two categories according to the availability of causal structural knowledge: 
\begin{itemize}

    \item \textbf{RCA with known causal structures.} This line of research assumes that the causal graph, or even the full structural causal model, is available. For instance, \cite{li2022causal} proposes CIRCA, which identifies root-cause indicators by detecting changes in local conditional distributions, while \cite{orchard2024root} introduces SMOOTH TRAVERSAL to identify potential root causes from anomaly-score increases along causal paths. Other approaches quantify causal contributions through counterfactual reasoning and Shapley-based attribution \cite{budhathoki2021did,budhathoki2022causal}, or extend causal attribution to nodes and edges \cite{nguyen2024root}. Related developments include RCA based on temporal causal information \cite{assaad2023root}, in-distribution interventions \cite{nagalapatti2025robust}, probabilities of causation \cite{laurentino2025probabilities}, and multiply robust causal change attribution \cite{quintas2024multiply}. However, these methods rely on prior causal structural knowledge, while some additionally require sufficient anomalous observations to estimate distributional changes.

    \item \textbf{RCA with learned or partial causal structures.} To relax the requirement of known causal structures, several approaches incorporate causal discovery or exploit partial causal information for root-cause identification. For instance, RCD \cite{ikram2022root} employs hierarchical and localized causal discovery, while CausalRCA \cite{xin2023causalrca} combines gradient-based causal structure learning with root-cause ranking. Other methods, such as RUN \cite{lin2024root} and AERCA \cite{han2025root}, integrate Granger causal discovery with root-cause identification in multivariate time series. Moreover, RCG \cite{ikram2025root} exploits partial causal structures and invariance tests to identify root causes. More recently, \cite{lee2026root} proposes Bayesian Root Cause Discovery, which leverages a completed partially directed acyclic graph learned from observational data and performs Bayesian inference over candidate intervention targets and compatible causal structures. Nevertheless, identifying multiple root causes under uncertain causal structures remains challenging, particularly when anomalous samples are too scarce for reliable estimation of distributional changes.
\end{itemize}

These observations highlight the need for a theoretical framework and practical algorithms for identifying multiple root causes from observational data and few anomalous samples when the causal graph is unknown. In this paper, following the mean-shift intervention framework of \cite{li2025root}, we investigate the identifiability of multiple root causes under nonlinear structural equation models. We further develop practical algorithms for multiple root-cause recovery. Our main contributions are summarized as follows: 
\begin{enumerate}[leftmargin=15pt,itemsep=2pt,topsep=2pt,parsep=2pt]
    \item We propose a local \textbf{P}arent-based \textbf{R}es\textbf{i}dual \textbf{M}ean-shift (PRiM) score, which quantifies intervention-induced shifts in residual means relative to their observational standard deviations. Under the true parent sets, its nonzero entries identify the directly intervened variables. Under a non-absorption condition, we establish unique identification of the root-cause set within the true Markov equivalence class without requiring unique identification of the causal DAG.

    \item Based on the proposed PRiM score, we develop a standard algorithm that compares candidate DAGs and a local algorithm that enumerates candidate parent sets. We then establish asymptotic consistency of both algorithms in two regimes: (i) fixed intervention strengths, with both observational and anomalous sample sizes tending to infinity; and (ii) varying intervention strengths, with a fixed number of anomalous samples, as the observational sample size and the intervention strength tend to infinity, under suitable regularity conditions.

    \item We evaluate the proposed algorithms through simulations under linear and nonlinear SEMs with single and multiple root causes, as well as applications to real-world gene-expression datasets, demonstrating their effectiveness across these settings. 
\end{enumerate}

\section{Preliminaries}\label{sec:preliminaries}

\subsection{Causal Graph Terminology and Notation}
\textbf{Causal Graph Terminology.}
Let $\mathcal{G}$ be a directed acyclic graph (DAG) whose nodes correspond to the variables $X_1, \dots, X_p$ and whose edges encode causal relationships among them~\cite{pearl2009causality,spirtes2000causation,peters2017elements}. 
A \emph{\textbf{v-structure}} in a graph $\mathcal{G}$ is an ordered triple of vertices, say $(X_i, X_j, X_k)$, such that $\mathcal{G}$ contains directed edges $X_i \to X_j$ and $X_j \leftarrow X_k$, and $X_i$ and $X_k$ are not adjacent in $\mathcal{G}$: the vertex $X_j$ is then called a collider. A \textbf{partially directed graph} may contain both directed (\ie, $X_i \to X_j$ or $X_j \to X_i$) and undirected edges (\ie, $X_i - X_j$). $\Pa_{\mathcal{G}^{\star}}(X_i)$, also written as $\Pa(X_i)$, denotes the true parent set of variable $X_i$ under the ground-truth DAG $\mathcal{G}^\star$, while $\Pa_{\mathcal{G}}(X_i)$ denotes the candidate parent set of $X_i$ under a candidate causal graph $\mathcal{G}$, which may or may not coincide with the true parent set. 
Two DAGs are \emph{\textbf{Markov equivalent}} if they encode the same set of conditional independence relations among the variables, and a \emph{\textbf{Markov equivalence class}} (MEC) is a set of DAGs that are Markov equivalent to each other. Such an equivalence class can be uniquely described by a \emph{\textbf{completed partially directed acyclic graph}} (CPDAG). 
Consider a partially directed graph $\mathcal{C}$; vertex $X_j$ is said to be a \emph{\textbf{sibling}} of $X_i$ in $\mathcal{C}$ if there is an undirected edge $X_i - X_j$. The set of all siblings of $X_i$ in $\mathcal{C}$ is denoted by $\mathit{sib}_i(\mathcal{C})$. For any subset $Q$ of $\mathit{sib}_i(\mathcal{C})$, we let $\mathcal{C}_{Q \to i}$ denote the graph that is obtained by changing all undirected edges $X_j - X_i$ with $X_j \in Q$ into directed edges $X_i \leftarrow X_j$, and all undirected edges $X_j - X_i$ with $X_j \in \mathit{sib}_i(\mathcal{C}) \setminus Q$ into directed edges $X_i \to X_j$. $\mathcal{C}_{Q \to i}$ is \emph{\textbf{locally valid}}, meaning that $\mathcal{C}_{Q \to i}$ does not contain an additional v-structure with $X_i$ as a collider \cite{maathuis2009estimating}.

\textbf{Notation.} 
Let $[p] := \{1, \dots, p\}$. We use $\|\cdot\|_0$ to denote the $\ell_0$ pseudo-norm, namely, the number of nonzero entries of a vector, and $\|\cdot\|_{\infty}$ to denote the $\ell_\infty$ norm, namely, the maximum absolute entry of a vector. The symbol $|x|$ denotes the absolute value of a scalar $x$ and $\#A$ denotes the cardinality of a set $A$. The hat symbol, as in $\widehat{\mu}$, denotes an estimator of the corresponding population quantity $\mu$. Bold symbols denote vectors or sets, depending on the context.

\subsection{Problem Setting}\label{sec:problem_setting}
We adopt the nonlinear structural equation models (SEMs), in which each variable is generated according to 
\begin{equation}\label{model_observation}
X_i = f_i(\Pa(X_i),\varepsilon_i), \qquad i=1,\ldots,p,
\end{equation}
where $\Pa(X_i)$ denotes the set of parents of $X_i$, $f_i$ is an arbitrary nonlinear structural function, and $\varepsilon_i$ denotes a zero-mean noise term, with the noise terms $\varepsilon_1,\ldots,\varepsilon_p$ being mutually independent, \ie, there are no latent confounders. 

We consider a \emph{mean-shift intervention}, under which the structural mechanism of an intervened variable is perturbed by an additive constant. Specifically, under the interventional regime,
\begin{equation}\label{model_intervention}
X_i^I = f_i(\Pa(X_i^I),\varepsilon_i^I) + \delta_i,
\qquad \delta_i \in \mathbb{R},
\end{equation}
where $\Pa(X_i^I)$ denotes the values of the parent variables under the interventional regime, $\varepsilon_i^I \overset{d}{=} \varepsilon_i$, and $\delta_i$ represents the intervention-induced shift. For variables that are not directly intervened upon, we set $\delta_i=0$. Collecting the node-wise shifts, we define the intervention shift vector as $\boldsymbol{\delta}:=(\delta_1,\ldots,\delta_p)^\top \in\mathbb{R}^p$. The model considered by Li et al.~\cite{li2025root} can be viewed as a special case of our framework. In contrast to Li et al.~\cite{li2025root}, which assumes a single root cause, we allow a system with $k$ root causes. For notational convenience, we define the set of root causes as
\begin{equation}
    \begin{aligned}
        \mathcal{R}:=\{X_i:\delta_i\neq0\},
\qquad 
\#\mathcal{R}=\|\boldsymbol{\delta}\|_0=k.
    \end{aligned}
\end{equation}

\textbf{Goal.}
Our goal is twofold. 
First, we investigate the identifiability of the multiple root cause set $\mathcal{R}$, both with and without knowledge of the causal graph, and characterize the conditions under which $\mathcal{R}$ can be uniquely recovered. 
Second, we develop practical algorithms for identifying $\mathcal{R}$ by combining observational data generated from $\mathbf{X}$ with a small number of anomalous observations from $\mathbf{X}^I$.

\section{Identifiability Results}\label{sec:identifiability_results}
In this section, we first introduce the local \textbf{P}arent-based \textbf{R}es\textbf{i}dual \textbf{M}ean-shift (PRiM) score, which plays a central role in our analysis. 
We then use the PRiM score to establish the unique identifiability of the multiple root cause set $\mathcal{R}$ when the causal graph is known. 
Finally, we study the unknown-graph setting, where unique identifiability fails in general, but can still be recovered under the additional condition via the PRiM score.

\subsection{Parent-based Residual Mean-Shift Score}
\label{section:PRM_score}
Below, we first give the definition of the PRiM score, followed by an illustrative example. 

\begin{definition}[PRiM score]\label{def:PRiM_score}
For any variable $X_i$ and a DAG $\mathcal{G}$, let $\Pa_\mathcal{G}(X_i)$ denote the parent set of $X_i$ in $\mathcal{G}$. The PRiM score of $X_i$ with respect to $\Pa_\mathcal{G}(X_i)$ is defined as 
\begin{equation}\label{eq:population_prim}
\operatorname{PRiM}_i\bigl(\Pa_\mathcal{G}(X_i)\bigr)
:= \frac{\mathbb{E}[r_i^{I,\mathcal{G}} - r_i^\mathcal{G}]}{\operatorname{std}(r_i^\mathcal{G})},
\end{equation}
where $\operatorname{std}(r_i^\mathcal{G}) := \sqrt{\operatorname{Var}(r_i^\mathcal{G})}$ with $0 < \operatorname{Var}(r_i^\mathcal{G}) < \infty$, and the residuals (assumed to have finite means) are defined as 
\begin{equation*}
r_i^\mathcal{G} := X_i - \omega_i^\mathcal{G}\bigl(\Pa_\mathcal{G}(X_i)\bigr), \quad 
r_i^{I,\mathcal{G}} := X_i^I - \omega_i^\mathcal{G}\bigl(\Pa_\mathcal{G}(X_i^I)\bigr).
\end{equation*}
Here, $\omega_i^\mathcal{G}(\cdot)$ denotes the observational population regression function of $X_i$ on $\Pa_\mathcal{G}(X_i)$, \ie, $\quad$ $\omega_i^\mathcal{G}\bigl(\Pa_\mathcal{G}(X_i)\bigr) := \mathbb{E}\bigl[X_i \mid \Pa_\mathcal{G}(X_i)\bigr]$.
\end{definition}

Throughout the paper, we require that the interventional parent distribution is absolutely continuous with respect to the observational one, \ie, $P_{\operatorname{Pa}_{\mathcal{G}}(X_i^I)} \ll P_{\operatorname{Pa}_{\mathcal{G}}(X_i)}$ for every $i \in [p]$ and candidate DAG $\mathcal{G}$, so that $\omega_i^{\mathcal{G}}(\operatorname{Pa}_{\mathcal{G}}(X_i^I))$ in Equation~\eqref{eq:population_prim} is uniquely well-defined. Under this condition, the observational regression function $\omega_i^{\mathcal{G}}(\cdot)$ is uniquely determined almost surely under the interventional parent distribution, and for the ground-truth DAG $\mathcal{G}^\star$, $\omega_i^{\mathcal{G}^\star}(\mathbf{u}) = \mathbb{E}[f_i(\mathbf{u}, \varepsilon_i)]$ holds almost surely under both the observational and interventional regimes. Intuitively, once $\operatorname{Pa}_{\mathcal{G}^\star}(X_i)$ is specified, the PRiM score captures the residual mean shift at $X_i$ after regressing on its parent variables relative to its observational residual standard deviation: it vanishes for non-root causes with invariant local mechanisms and equals $\delta_i/\operatorname{std}(r_i^\mathcal{G})$ for root causes, as illustrated below.

\begin{example}\label{ex:multiple_known_dag}
Consider the chain DAG $\mathcal{G}^\star:$ $X_1 \rightarrow X_2 \rightarrow X_3$ and the nonlinear SEMs (\ie, Equations \eqref{model_observation} and \eqref{model_intervention}) under the mean-shift intervention $\boldsymbol{\delta}=(\delta_1,0,\delta_3)^\top$, where $\delta_1\neq 0$ and $\delta_3\neq 0$. Then, the root cause set is $\mathcal{R}=\{X_1,X_3\}$. 
For the root cause $X_1$, taking $\Pa_{\mathcal{G}^\star}(X_1)=\varnothing$, we have 
$\mathbb{E}[r_1^{\mathcal{G}^\star}] = 0$ and $\mathbb{E}[r_1^{I,\mathcal{G}^\star}] = \delta_1$, and hence $\operatorname{PRiM}_1(\varnothing) = \frac{\mathbb{E}[r_1^{I,\mathcal{G}^\star}-r_1^{\mathcal{G}^\star}]}{\operatorname{std}(r_1^{\mathcal{G}^\star})} = \frac{\delta_1}{\operatorname{std}(r_1^{\mathcal{G}^\star})}$. Similarly, for the root cause $X_3$, we have $\operatorname{PRiM}_3(\{X_2\}) = \frac{\mathbb{E}[r_3^{I,\mathcal{G}^\star}-r_3^{\mathcal{G}^\star}]}{\operatorname{std}(r_3^{\mathcal{G}^\star})} = \frac{\delta_3}{\operatorname{std}(r_3^{\mathcal{G}^\star})}$. However, for the non-root-cause $X_2$, taking $\Pa_{\mathcal{G}^\star}(X_2)=\{X_1\}$, we have $\mathbb{E}[r_2^{\mathcal{G}^\star}] = 0$ and $\mathbb{E}[r_2^{I,\mathcal{G}^\star}] = 0$, and hence $\operatorname{PRiM}_2(\{X_1\}) = \frac{\mathbb{E}[r_2^{I,\mathcal{G}^\star}-r_2^{\mathcal{G}^\star}]}{\operatorname{std}(r_2^{\mathcal{G}^\star})} = 0$. This example illustrates the key intuition behind the PRiM score. 
\end{example}

A natural marginal measure of aberrancy is the squared Z-score $Z_i^2 := (\mu_i^I - \mu_i)^2/\sigma_i^2$, where $\mu_i := \mathbb{E}[X_i]$ and $\sigma_i^2 := \operatorname{Var}(X_i)$ are computed under the observational distribution, and $\mu_i^I := \mathbb{E}[X_i^I]$ is the interventional mean. Since it uses only marginal information, the squared Z-score may confuse direct interventions with propagated effects. In contrast, the PRiM score adjusts for candidate parent variables and measures the standardized residual mean shift, thereby capturing local mechanism changes, as illustrated in the following example.

\begin{example}[Squared Z-score fails while PRiM succeeds]
\label{ex:zscore_fail}
Consider the DAG $X_1 \to X_2$, $X_1 \to X_3$, and $X_2 \to X_3$ with the linear SEM
\[
X_1 = \varepsilon_1,\qquad
X_2 = X_1 + \varepsilon_2,\qquad
X_3 = -2X_1 + 2X_2 + \varepsilon_3,
\]
where $\varepsilon_1,\varepsilon_2,\varepsilon_3$ are independent with mean $0$ and variance $1$. Suppose $\boldsymbol{\delta} = (0,\delta_2,0)^\top$ with $\delta_2 \neq 0$, so that $X_2$ is the unique root cause. Under the observational distribution, $\mu_2 = \mu_3 = 0$, $\sigma_2^2 = 2$, and $\sigma_3^2 = 5$. Under the intervention, the shift at $X_2$ propagates to $X_3$, yielding $\mu_2^I = \delta_2$ and $\mu_3^I = 2\delta_2$. Hence, the population squared Z-scores are
\[
Z_2^2 = \frac{\delta_2^2}{2}, \qquad Z_3^2 = \frac{4\delta_2^2}{5}, \qquad Z_3^2 - Z_2^2 = \frac{3}{10}\delta_2^2 > 0
\]
for every $\delta_2 \neq 0$. Thus, the downstream variable $X_3$ receives a strictly higher squared Z-score than the true root cause $X_2$, even at the population level. By contrast, using the true parent sets, we have $\operatorname{std}(r_i^{\mathcal{G}^\star}) = 1$ for all $i \in \{1,2,3\}$, yielding $\operatorname{PRiM}_1(\varnothing) = 0$, $\operatorname{PRiM}_2(\{X_1\}) = \delta_2 \neq 0$, and $\operatorname{PRiM}_3(\{X_1,X_2\}) = 0$. Therefore, the PRiM score eliminates propagated effects and accurately identifies $X_2$ as the unique root cause.
\end{example}

\subsection{Identifiability with a Known Causal Graph}
\label{sec:identify_known_graph}

In the remainder of this subsection, we investigate whether the multiple root cause set $\mathcal{R}$ is identifiable from the PRiM scores when the causal graph is known. Following Li et al.~\cite{li2025root}, we focus on population quantities to address identifiability, and defer the sample-level algorithms based on a small number of interventional samples to the next section. 

When the causal graph $\mathcal{G}$ is known, \ie, ground-truth DAG $\mathcal{G}^\star$ is known, the natural choice is to take $\Pa_{\mathcal{G}^\star}(X_i)=\Pa(X_i)$ for each variable $X_i$. Under this choice, the PRiM score removes all propagated effects from upstream variables and isolates the direct intervention effect at $X_i$. The following lemma formalizes this observation. 

\begin{lemma}\label{lem:PRiM_known_graph}
Let $\mathbf X$ and $\mathbf X^I$ follow the nonlinear SEMs in \eqref{model_observation}
and \eqref{model_intervention}, respectively, with
ground-truth DAG $\mathcal G^\star$ and root cause set $\mathcal R$. For each $i \in [p]$, the PRiM score evaluated under the ground-truth DAG $\mathcal{G}^\star$ satisfies $\operatorname{PRiM}_i\bigl(\Pa_{\mathcal{G}^\star}(X_i)\bigr) = \delta_i/\std(r_i^{\mathcal{G}^\star})$. In particular,
\begin{equation}
    \begin{aligned}
        \operatorname{PRiM}_i\bigl(\Pa_{\mathcal{G}^\star}(X_i)\bigr)=0 \quad \Longleftrightarrow \quad \delta_i=0.
    \end{aligned}
\end{equation}
\end{lemma}

Lemma~\ref{lem:PRiM_known_graph} shows that, once the true parent variables are available, the PRiM score equals the direct intervention shift divided by the observational residual standard deviation. Since this standard deviation is strictly positive, the score is nonzero if and only if $X_i$ is a root 
cause. This immediately yields the following identifiability result. 

\begin{theorem}[Identifiability of Multiple Root Causes with a Known Causal Graph]\label{the:identifiability_known_dag}
Let $\mathbf X$ and $\mathbf X^I$ follow the nonlinear
SEMs in \eqref{model_observation}
and \eqref{model_intervention}, respectively, with ground-truth DAG $\mathcal G^\star$ and root cause set $\mathcal{R}$. If the causal DAG $\mathcal G^\star$ is known, then the multiple root cause set $\mathcal{R}$ is uniquely identifiable. In particular, $\mathcal{R} = \{X_i : \operatorname{PRiM}_i(\Pa_{\mathcal G^\star}(X_i)) \neq 0\}$.
\end{theorem}

Theorem~\ref{the:identifiability_known_dag} establishes unique identifiability in the known-graph setting and provides the foundation for the more challenging unknown-graph analysis in the next subsection.

\subsection{Identifiability without Knowledge of the Causal Graph}
\label{sec:theoretical-results}
The preceding analysis relies on knowledge of the true parent sets. We now extend our results to the setting where the underlying causal graph is unknown. In this subsection, we first show that, in the special case of a single root cause under a linear Gaussian SEM, the root cause remains uniquely identifiable without knowledge of the underlying causal graph. We then show by example that, in the multiple root cause setting, unique identifiability fails in general. Finally, under an additional Non-Absorption Condition (Assumption \ref{ass:nonlinear_non_absorption}), we establish a general identifiability result for multiple root causes. For the remainder of the paper, let $\mathcal{G}$ denote any candidate DAG over $\{X_1,\ldots,X_p\}$ that belongs to the MEC $[\mathcal{C}]$. For each $i \in [p]$ and DAG $\mathcal{G} \in [\mathcal{C}]$, we define $\std_i^\mathcal{G} := \std(r_i^\mathcal{G})$ and $\operatorname{PRiM}_i^{\mathcal{G}} := \operatorname{PRiM}_i\bigl(\Pa_{\mathcal{G}}(X_i)\bigr)$, and let $\std^\mathcal{G} := (\std_1^\mathcal{G}, \dots, \std_p^\mathcal{G})^\top$ and $\operatorname{PRiM}^{\mathcal{G}} := (\operatorname{PRiM}_1^{\mathcal{G}}, \dots, \operatorname{PRiM}_p^{\mathcal{G}})^\top$ be the corresponding residual standard deviation vector and PRiM score vector, respectively.

We begin with the special case of a single root cause under a linear Gaussian SEM, and show that identifiability still holds even without knowledge of the causal graph via the PRiM score. To facilitate the subsequent analysis, we introduce the matrix representation of the linear SEM in the following remark. 

\begin{remark}
In the linear case, the observational and interventional structural equation model (\ie, Equations~\eqref{model_observation} and~\eqref{model_intervention}) can be written in matrix form as 
\begin{equation}\label{model: linear}
\mathbf{X} = \boldsymbol{b} + \mathbf{B}\mathbf{X} + \boldsymbol{\varepsilon}, \quad \mathbf{X}^I = \boldsymbol{b} + \mathbf{B}\mathbf{X}^I + \boldsymbol{\varepsilon}^I + \boldsymbol{\delta},
\end{equation} 
where $\mathbf{X}, \mathbf{X}^I, \boldsymbol{b}, \boldsymbol{\varepsilon}, \boldsymbol{\varepsilon}^I, \boldsymbol{\delta} \in \mathbb{R}^p$, and $\mathbf{B} \in \mathbb{R}^{p \times p}$. Here, $\boldsymbol{b}$ is an intercept vector, and $\mathbf{B}$ encodes the underlying causal structure: $B_{jk} \neq 0$ if and only if there is a directed edge $X_k \to X_j$ in the ground-truth DAG $\mathcal{G}^\star$. 
The noise vector $\boldsymbol{\varepsilon} = (\varepsilon_1, \dots, \varepsilon_p)^\top$ has mean zero and diagonal covariance matrix $\mathbf{D_\varepsilon} = \operatorname{diag}(\sigma_{\varepsilon_1}^2, \ldots, \sigma_{\varepsilon_p}^2)$, and $\boldsymbol{\varepsilon}^I \stackrel{d}{=} \boldsymbol{\varepsilon}$.
\end{remark}

\begin{proposition}[Identifiability of a Single Root Cause under the Linear Gaussian Model within the Markov Equivalence Class]\label{pro:single_linear_mec}
Suppose that the data are generated from the linear
SEMs~\eqref{model: linear} with Gaussian noise terms
and a single root cause, i.e., $\#\mathcal R=1$.
Let $\mathcal G^\star$ denote the ground-truth DAG,
and let $[\mathcal C]$ denote its MEC. For any $\mathcal G\in[\mathcal C]$, if $\|\operatorname{PRiM}^{\mathcal G}\|_0=1$,
then the variable corresponding to its unique nonzero entry is the root cause.
\end{proposition}

Next, we provide a simple example showing that, in the multiple root cause setting, the PRiM score alone is not sufficient for uniquely identifying the root cause set.

\begin{example}\label{ex:nonidentifiable_multiple_unknown}
Consider the chain DAG $\mathcal{G}^\star: X_1 \to X_2 \to X_3$ and its Markov equivalent reversed chain $\mathcal{G}: X_3 \to X_2 \to X_1$. 
Suppose the linear Gaussian SEMs in \eqref{model: linear} hold with $\boldsymbol{b}=\boldsymbol{0}$, $B_{jk}=1$ for each edge $X_k \to X_j$ in $\mathcal{G}^\star$, and $\mathbf{D}_{\boldsymbol\varepsilon}=\mathbf{D}_{\boldsymbol\varepsilon^I}=\operatorname{diag}(1,1,1)$. 
Let $\boldsymbol{\delta}=(1,1,0)^\top$, yielding the true root cause set $\mathcal{R}=\{X_1,X_2\}$. 

\begin{itemize}[leftmargin=*, nosep]
    \item \textbf{Under the true DAG $\mathcal{G}^\star$:} Since $r_i^{\mathcal{G}^\star}=\varepsilon_i$ and $r_i^{I,\mathcal{G}^\star}=\varepsilon_i^I + \delta_i$ with $\operatorname{std}_i^{\mathcal{G}^\star}=1$, we have $\operatorname{PRiM}_i^{\mathcal{G}^\star} = \delta_i$, which directly gives
    \[
        \operatorname{PRiM}^{\mathcal{G}^\star} = (1,\, 1,\, 0)^\top \Longrightarrow \{X_i : \operatorname{PRiM}_i^{\mathcal{G}^\star} \neq 0\} = \{X_1, X_2\}.
    \]
    \item \textbf{Under the DAG $\mathcal{G}$:} The population regression functions are $\omega_1^{\mathcal{G}}(X_2) = \tfrac{1}{2}X_2$, $\omega_2^{\mathcal{G}}(X_3) = \tfrac{2}{3}X_3$, and $\omega_3^{\mathcal{G}}(\varnothing) = 0$. Consequently, direct calculations yield the residuals~\footnote{Under the linear Gaussian model, the population conditional regression function coincides with the population least-squares regression function.}:
    \begin{align*}
        r_1^{\mathcal{G}} &= \tfrac{1}{2}(\varepsilon_1-\varepsilon_2), & 
        r_1^{I,\mathcal{G}} &= \tfrac{1}{2}(\varepsilon_1^I-\varepsilon_2^I), \\
        r_2^{\mathcal{G}} &= \tfrac{1}{3}(\varepsilon_1+\varepsilon_2)-\tfrac{2}{3}\varepsilon_3, & 
        r_2^{I,\mathcal{G}} &= \tfrac{1}{3}(\varepsilon_1^I+\varepsilon_2^I)-\tfrac{2}{3}\varepsilon_3^I + \tfrac{2}{3}, \\
        r_3^{\mathcal{G}} &= \varepsilon_1+\varepsilon_2+\varepsilon_3, & 
        r_3^{I,\mathcal{G}} &= \varepsilon_1^I+\varepsilon_2^I+\varepsilon_3^I + 2.
    \end{align*}
    This gives residual mean shifts $\mathbb{E}[\boldsymbol{r}^{I,\mathcal{G}} - \boldsymbol{r}^{\mathcal{G}}] = (0,\, 2/3,\, 2)^\top$ and standard deviations $\operatorname{std}^{\mathcal{G}} = \bigl(1/\sqrt{2},\, \sqrt{2/3},\, \sqrt{3}\bigr)^\top$. Hence, normalizing the mean shifts by $\operatorname{std}_i^{\mathcal{G}}$ yields
    \begin{equation*}
    \begin{aligned}
        \operatorname{PRiM}^{\mathcal{G}} 
        &= (0, \sqrt{2/3}, 2/\sqrt{3})^\top \\
        &\Rightarrow \{X_i : \operatorname{PRiM}_i^{\mathcal{G}} \neq 0\} = \{X_2, X_3\}.
    \end{aligned}
    \end{equation*}
\end{itemize}
Both $\operatorname{PRiM}^{\mathcal{G}}$ and $\operatorname{PRiM}^{\mathcal{G}^\star}$ share the exact same support size ($k=2$), yet $\mathcal{G}$ identifies an incorrect support location $\{X_2, X_3\}$. 
\end{example}

The above example shows that, when the causal graph is unknown, the multiple root cause set $\mathcal{R}$ is not uniquely identifiable in general. To understand how Example~\ref{ex:nonidentifiable_multiple_unknown} arises in general, we decompose the population PRiM score under an arbitrary candidate DAG $\mathcal{G} \in [\mathcal{C}]$. 
Let $\boldsymbol{\delta}_{\mathcal R}\in\mathbb R^k$
denote the subvector of $\boldsymbol{\delta}$
consisting of its nonzero entries, where $k=\#\mathcal R$. 
Specifically, for each $i \in [p]$, let 
\[
\Pi_i(\boldsymbol{\delta}_{\mathcal R}) := \mathbb{E}\!\left[f_i(\operatorname{Pa}(X_i^I), \varepsilon_i^I)\right] - \mathbb{E}\!\left[f_i(\operatorname{Pa}(X_i), \varepsilon_i)\right]
\]
denote the propagated structural shift from upstream parents, and let 
\[
S_i(\boldsymbol{\delta}_{\mathcal R}) := \delta_i + \Pi_i(\boldsymbol{\delta}_{\mathcal R}) = \mathbb{E}[X_i^I] - \mathbb{E}[X_i]
\]
denote the total intervention-induced mean shift. Under a candidate DAG $\mathcal{G} \in [\mathcal{C}]$, let
\[
A_i^{\mathcal{G}}(\boldsymbol{\delta}_{\mathcal R}) := \mathbb{E}\!\left[\omega_i^{\mathcal{G}}(\operatorname{Pa}_{\mathcal{G}}(X_i^I))\right] - \mathbb{E}\!\left[\omega_i^{\mathcal{G}}(\operatorname{Pa}_{\mathcal{G}}(X_i))\right]
\]
be the shift absorbed by regressing $X_i$ on its candidate parent set $\operatorname{Pa}_{\mathcal{G}}(X_i)$. By Definition~\ref{def:PRiM_score}, the PRiM score under $\mathcal{G}$ admits the exact decomposition 
\begin{equation}\label{eq:prim_decomposition}
\operatorname{PRiM}_i^{\mathcal{G}}
=
\frac{S_i(\boldsymbol{\delta}_{\mathcal R})
- A_i^{\mathcal{G}}(\boldsymbol{\delta}_{\mathcal R})}
{\std_i^{\mathcal{G}}}
=
\frac{\delta_i + \Pi_i(\boldsymbol{\delta}_{\mathcal R})
- A_i^{\mathcal{G}}(\boldsymbol{\delta}_{\mathcal R})}
{\std_i^{\mathcal{G}}}.
\end{equation}
When $\operatorname{Pa}_{\mathcal{G}}(X_i) = \operatorname{Pa}_{\mathcal{G}^\star}(X_i)$, the candidate regression exactly removes the upstream propagated shift, \ie, $A_i^{\mathcal{G}}(\boldsymbol{\delta}_{\mathcal R}) = \Pi_i(\boldsymbol{\delta}_{\mathcal R})$, yielding $\operatorname{PRiM}_i^{\mathcal{G}} = \delta_i/\std_i^{\mathcal{G}}$. However, when $\operatorname{Pa}_{\mathcal{G}}(X_r) \neq \operatorname{Pa}_{\mathcal{G}^\star}(X_r)$ for a root cause $X_r \in \mathcal{R}$ (e.g., when a child of $X_r$ is misoriented as its parent in $\mathcal{G}$), specific combinations of intervention shifts (such as $\delta_1 = \delta_2 = 1$ in Example~2) can cause the absorbed shift $A_r^{\mathcal{G}}(\boldsymbol{\delta}_{\mathcal R})$ to exactly cancel the total shift $S_r(\boldsymbol{\delta}_{\mathcal R})$.

\begin{definition}[Shift Absorption]\label{def:absorption}
Under an intervention shift vector $\boldsymbol{\delta}$, a variable $X_i$ is said to be \emph{shift-absorbed} by its candidate parent set $\operatorname{Pa}_{\mathcal{G}}(X_i)$ in a DAG $\mathcal{G}$ if its total intervention-induced mean shift is completely accounted for by the candidate parent regression. 
\end{definition}
By Definition~\ref{def:absorption}, any non-root cause $X_j \notin \mathcal{R}$ ($\delta_j = 0$) is naturally shift-absorbed under the ground-truth DAG $\mathcal{G}^\star$ since $A_j^{\mathcal{G}^\star}(\boldsymbol{\delta}_{\mathcal{R}}) = \Pi_j(\boldsymbol{\delta}_{\mathcal{R}})$. In contrast, a true root cause $X_r \in \mathcal{R}$ ($\delta_r \neq 0$) is never shift-absorbed under $\mathcal{G}^\star$, but can be accidentally shift-absorbed under an incorrect DAG $\mathcal{G} \in [\mathcal{C}]$ if the intervention parameters are coincidentally chosen, as illustrated below.

\begin{figure}[ht]
\centering
\begin{tikzpicture}[
    scale=1,
    transform shape,
    every node/.style={font=\scriptsize},
    var/.style={
        circle,
        draw=black,
        line width=0.6pt,
        inner sep=0.6pt,
        minimum size=16pt
    },
    rootvar/.style={
        circle,
        draw=red!75!black,
        fill=red!15,
        text=red!75!black,
        line width=1pt,
        inner sep=0.6pt,
        minimum size=16pt
    },
    arrow/.style={->, >=stealth, line width=0.8pt}
]

\node[rootvar] (X1a) at (0,0.9) {$X_1$};
\node[rootvar] (X2a) at (-1.2,-0.3) {$X_2$};
\node[var]     (X3a) at (0,-0.3) {$X_3$};
\node[var]     (X4a) at (1.2,-0.3) {$X_4$};

\draw[arrow] (X1a) -- (X2a);
\draw[arrow] (X1a) -- (X3a);
\draw[arrow] (X1a) -- (X4a);

\node at (0,-1.0) {(a) Ground-truth DAG $\mathcal G^\star$};

\begin{scope}[xshift=5.6cm]
    \node[rootvar] (X2b) at (-1.2,0.35) {$X_2$};
    \node[rootvar] (X1b) at (0,0.35) {$X_1$};
    \node[var]     (X3b) at (1.2,1.0) {$X_3$};
    \node[var]     (X4b) at (1.2,-0.3) {$X_4$};

    \draw[arrow] (X2b) -- (X1b);
    \draw[arrow] (X1b) -- (X3b);
    \draw[arrow] (X1b) -- (X4b);

    \node at (0,-1.0) {(b) Incorrect candidate DAG $\mathcal G$ in MEC $[\mathcal{C}]$};
\end{scope}

\end{tikzpicture}
\caption{The ground-truth DAG $\mathcal{G}^\star$ and an incorrect candidate DAG $\mathcal{G}$ in the same Markov equivalence class $[\mathcal{C}]$.}
\label{fig:violate-non-absorption}
\end{figure}
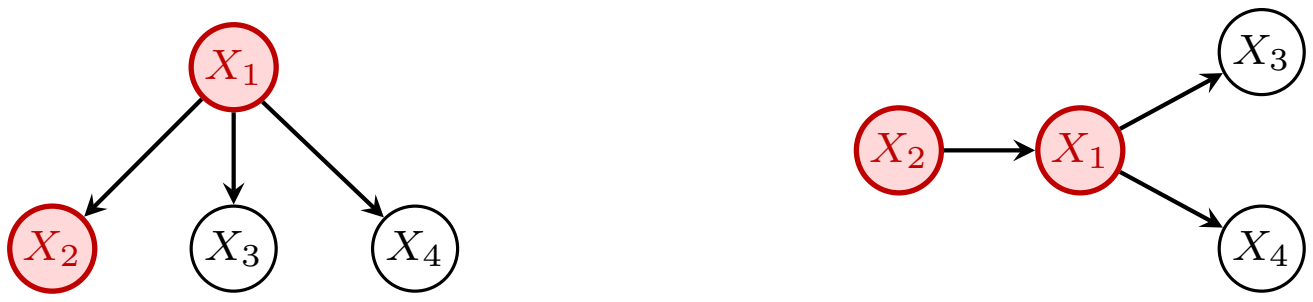

\begin{example}[Shift Absorption of a Root Cause]
\label{ex:violate-non-absorption}
Consider the ground-truth DAG $\mathcal G^\star$ and an incorrect candidate DAG $\mathcal G \in [\mathcal{C}]$ shown in Figure~\ref{fig:violate-non-absorption}. Suppose the observational distribution follows the linear Gaussian SEM over $\mathcal G^\star$: 
\[
X_1=\varepsilon_1,\quad
X_2=X_1+\varepsilon_2,\quad
X_3=X_1+\varepsilon_3,\quad
X_4=X_1+\varepsilon_4,
\]
where $\varepsilon_1,\varepsilon_2,\varepsilon_3,\varepsilon_4$ are mutually independent standard Gaussian variables. Consider a general intervention vector $\boldsymbol\delta=(\delta_1,\delta_2,0,0)^\top$ with $\delta_1, \delta_2 \neq 0$, so that $\mathcal R=\{X_1,X_2\}$ and $\boldsymbol{\delta}_{\mathcal{R}} = (\delta_1, \delta_2)^\top$. 

Under $\mathcal G^\star$, the mean shifts are $S_1(\boldsymbol\delta_{\mathcal R})=\delta_1$ and $S_2(\boldsymbol\delta_{\mathcal R})=\delta_1+\delta_2$. Under the incorrect DAG $\mathcal G$ in Figure~\ref{fig:violate-non-absorption}(b), where $\operatorname{Pa}_{\mathcal G}(X_1)=\{X_2\}$, joint Gaussianity implies $\omega_1^{\mathcal G}(X_2)
=\mathbb E[X_1\mid X_2]=\frac{1}{2}X_2$. The observational residual is $r_1^{\mathcal G}
=X_1-\frac{1}{2}X_2
=\frac{1}{2}(\varepsilon_1-\varepsilon_2)$, so that $\std_1^{\mathcal G}=1/\sqrt{2}$. Hence, $A_1^{\mathcal G}(\boldsymbol\delta_{\mathcal R})
=\frac{1}{2}(\delta_1+\delta_2)$, and consequently, $\operatorname{PRiM}_1^{\mathcal G}
=(S_1(\boldsymbol\delta_{\mathcal R})
-A_1^{\mathcal G}(\boldsymbol\delta_{\mathcal R}))/
\std_1^{\mathcal G}
=(\delta_1-\delta_2)/\sqrt{2}$. By Definition~\ref{def:absorption},
the root cause $X_1$ is shift-absorbed under 
$\mathcal G$ if and only if $\delta_1=\delta_2$, 
which defines a one-dimensional line in $\mathbb R^2$ and hence has Lebesgue measure zero. For any intervention pair $(\delta_1, \delta_2)$ outside this line, $\operatorname{PRiM}_1^{\mathcal{G}} = (\delta_1-\delta_2)/\sqrt{2} \neq 0$, and shift absorption does not occur. 
\end{example}

Example~\ref{ex:violate-non-absorption} illustrates how shift absorption of a true root cause can arise from exact cancellation under specific combinations of intervention shifts. This is analogous, at the level of exact parameter cancellation, to path cancellation in causal discovery. To ensure unique identifiability across $[\mathcal{C}]$, we introduce the following non-absorption condition.

\begin{assumption}[Non-Absorption Condition]\label{ass:nonlinear_non_absorption}
For every true root cause $X_r \in \mathcal{R}$ and every candidate DAG $\mathcal{G} \in [\mathcal{C}]$ with $\operatorname{Pa}_{\mathcal{G}}(X_r) \neq \operatorname{Pa}(X_r)$, $X_r$ is not shift-absorbed by $\operatorname{Pa}_{\mathcal{G}}(X_r)$.
\end{assumption}

This assumption excludes exact cancellation of a root cause's residual mean shift by adjustment for an incorrect parent set. The following remark provides a geometric interpretation of this condition and explains why it holds generically.

\begin{remark}
\label{rem:genericity}
From a geometric perspective, for a root-cause set $\mathcal{R}$ of cardinality $k$, the active intervention shifts $\boldsymbol{\delta}_{\mathcal{R}} \in (\mathbb{R} \setminus \{0\})^k$ lie in a $k$-dimensional space. For any root cause $X_r \in \mathcal{R}$ and candidate DAG $\mathcal{G} \in [\mathcal{C}]$ with $\operatorname{Pa}_{\mathcal{G}}(X_r) \neq \operatorname{Pa}_{\mathcal{G}^\star}(X_r)$, complete shift absorption requires the equality $S_r(\boldsymbol{\delta}_{\mathcal{R}}) - A_r^{\mathcal{G}}(\boldsymbol{\delta}_{\mathcal{R}})=0$, which imposes a single equation constraint on the $k$ intervention parameters. Provided that $S_r(\boldsymbol{\delta}_{\mathcal{R}}) - A_r^{\mathcal{G}}(\boldsymbol{\delta}_{\mathcal{R}})$ is not identically zero, its zero set has Lebesgue measure zero in $\mathbb{R}^k$ under standard regularity conditions: specifically, in linear SEMs, the shift combinations $\boldsymbol{\delta}_{\mathcal{R}}$ that induce absorption lie on a $(k-1)$-dimensional hyperplane in $\mathbb{R}^k$ (for instance, the $1$-dimensional line $\delta_1 = \delta_2$ in $\mathbb{R}^2$ for $k=2$ in Example~\ref{ex:violate-non-absorption}); more generally, in nonlinear SEMs where this function is real-analytic (or smooth with nonvanishing gradient on its zero set), the absorption set is a measure-zero subset (locally a $(k-1)$-dimensional hypersurface in $\mathbb{R}^k$). Since both $[\mathcal{C}]$ and $\mathcal{R}$ are finite, the set of pathological intervention shifts violating Assumption~\ref{ass:nonlinear_non_absorption} is a finite union of measure-zero sets, which still has Lebesgue measure zero in $\mathbb{R}^k$. Consequently, shift absorption only occurs under specific combinations of interventions and vanishes generically. 
\end{remark}

\begin{theorem}[Identifiability of the Root Cause Set within the Markov Equivalence Class]
\label{thm:identifiability_unknown_dag}
Let $\mathbf X$ and $\mathbf X^I$ follow the nonlinear SEMs in \eqref{model_observation} and \eqref{model_intervention}, respectively, with ground-truth DAG $\mathcal G^\star$ and root cause set $\mathcal R$ of cardinality $k$. Let $[\mathcal C]$ denote the MEC containing $\mathcal G^\star$. Suppose that Assumption~\ref{ass:nonlinear_non_absorption} holds. Then, among all support sets $\{X_i : \operatorname{PRiM}_i^{\mathcal G}\neq 0\}$ with $\mathcal G\in [\mathcal{C}]$, the true root cause set $\mathcal R$ is the unique support set of minimum cardinality. 
\end{theorem}

Theorem~\ref{thm:identifiability_unknown_dag} shows that, under Assumption~\ref{ass:nonlinear_non_absorption}, the true root cause set $\mathcal{R}$ is exactly the sparsest support induced by the PRiM scores over the MEC.

\begin{remark}
Theorem \ref{thm:identifiability_unknown_dag} establishes root-cause identifiability without requiring the underlying DAG to be uniquely determined within its MEC. Notably, additional restrictions on the SEMs or noise distributions can make the ground-truth DAG $\mathcal{G}^{\star}$ itself uniquely identifiable from the observational distribution. Under causal sufficiency, representative model classes in which the causal DAG is identifiable include: 
\begin{enumerate}
    \item [(i)]nonlinear additive noise models, $X_i=f_i(\Pa(X_i))+\varepsilon_i$, satisfying causal minimality and the restricted additive noise conditions in \cite{peters2014causal};
    \item [(ii)] post-nonlinear models, $X_i=g_i(f_i(\Pa(X_i))+\varepsilon_i)$, with invertible $g_i$, under the corresponding regularity and identifiability conditions that exclude exceptional non-identifiable cases \cite{zhang2009identifiability,peters2014causal}; 
    \item [(iii)] linear models with non-Gaussian noise terms of nonzero finite variance, known as linear non-Gaussian acyclic models (LiNGAM) \cite{shimizu2006linear,peters2017elements}; and
    \item [(iv)] linear Gaussian models with equal noise variances, $\varepsilon_i\sim\mathcal{N}(0,\sigma^2)$ for all $i$, where $\sigma^2>0$ and all coefficients corresponding to existing edges are nonzero \cite{peters2014identifiability}. 
\end{enumerate}
When these assumptions identify $\mathcal{G}^{\star}$, root cause recovery under the mean-shift interventions considered here reduces to the known-graph setting of Theorem~\ref{the:identifiability_known_dag}: $\mathcal{R}=\left\{X_i:\operatorname{PRiM}_i
\bigl(\Pa_{\mathcal{G}^{\star}}(X_i)\bigr)
\neq 0\right\}$. Thus, evaluating PRiM scores across multiple candidate DAGs is unnecessary, and Assumption~\ref{ass:nonlinear_non_absorption} is not required for root cause identifiability in these settings.
\end{remark}

\section{Practical Algorithms without Knowledge of the Causal Graph}\label{sec:algorithm}

In this section, we develop sample-level algorithms for identifying multiple root causes when the causal graph is unknown. Motivated by Theorem~\ref{thm:identifiability_unknown_dag}, the algorithms can directly search over the MEC and select the sparsest support induced by the estimated PRiM scores. We first present the standard algorithm that compares candidate DAGs, and then extend it to the local version that enumerates candidate parent sets. 

\subsection{Standard PRiM Score Algorithm}
A direct implementation of the identifiability result in Theorem~\ref{thm:identifiability_unknown_dag} consists of the following five steps: (1) learning the MEC from observational data, represented by a CPDAG $\mathcal{C}$, (2) enumerating all DAGs $\mathcal{G}$ in the MEC, (3) selecting a candidate DAG $\mathcal G$ from the MEC, (4) determining the parent set $\Pa_\mathcal{G}(X_i)$ for each $i\in[p]$ under the selected DAG $\mathcal{G}$, and (5) computing the corresponding PRiM score $\operatorname{PRiM}_i^\mathcal{G}$ for each $i\in[p]$. Below, we first introduce a sample level PRiM score for each candidate DAG $\mathcal{G}$ in the MEC $[\mathcal C]$, and then identify the candidate DAG and root cause set from the resulting score vectors.

\begin{algorithm}[t]
\caption{PRiM score Algorithm}
\label{alg:prim_standard}
\footnotesize
\begin{algorithmic}[1]

\REQUIRE Observational data 
$\mathcal{D}_N=\{\boldsymbol{x}_1,\ldots,\boldsymbol{x}_n\}$,
interventional data 
$\mathcal{D}_A=\{\boldsymbol{x}^{I}_1,\ldots,\boldsymbol{x}^{I}_m\}$,
CPDAG $\mathcal{C}$, and the number of root causes $k$

\ENSURE Estimated root cause set $\widehat{\mathcal{R}}$

\STATE Enumerate the DAGs in the MEC of $\mathcal{C}$
to obtain $[\mathcal{C}]$

\FOR{each DAG $\mathcal{G}\in [\mathcal{C}]$}

    \STATE Compute the sample PRiM score vector 
    $\widehat{\operatorname{PRiM}}^{\mathcal{G}}$ 
    using Equation \eqref{eq:sample_score}

    \STATE Compute
    $\widehat{L}(\mathcal{G})
    = \bigl\| |\widehat{\operatorname{PRiM}}^{\mathcal{G}}|_
    {(\widehat{T}^{\mathcal{G}})^c}
    \bigr\|_{\infty}$,
    where $\widehat{T}^{\mathcal{G}}$ is the top-$k$ 
    support of $|\widehat{\operatorname{PRiM}}^{\mathcal{G}}|$

\ENDFOR

\STATE
$\widehat{\mathcal{G}}
\leftarrow \arg\min_{\mathcal{G}\in[\mathcal{C}]}
\widehat{L}(\mathcal{G})$

\STATE
$\widehat{\mathcal{R}} 
\leftarrow \widehat{T}^{\widehat{\mathcal{G}}}$

\RETURN $\widehat{\mathcal{R}}$

\end{algorithmic}
\end{algorithm}

Given $n$ observational samples $\mathcal{D}_N=\{\boldsymbol{x}_{1},\ldots,\boldsymbol{x}_{n}\}$
and $m$ abnormal samples $\mathcal{D}_A=\{\boldsymbol{x}^{I}_1,\ldots,\boldsymbol{x}^{I}_m\}$, we define the sample PRiM score of $X_i$ under a candidate DAG $\mathcal G$ in MEC as
\begin{equation}\label{eq:sample_score}
\widehat{\operatorname{PRiM}}_i^{\mathcal G}
:=
\frac{
\bar r_i^{I,\mathcal G}-\bar r_i^{\mathcal G}
}{\widehat{\std}_i^{\mathcal G}}
=
\frac{
\frac{1}{m}\sum_{t=1}^{m}\widehat r_{it}^{I,\mathcal G}
-
\frac{1}{n}\sum_{\ell=1}^{n}\widehat r_{i\ell}^{\mathcal G}
}{\widehat{\std}_i^{\mathcal G}},
\end{equation}
where the estimated residuals are 
\begin{align}\nonumber
\widehat r_{it}^{I,\mathcal G}
&=
x_{it}^{I}
-
\widehat \omega_i^{\mathcal G}
\left(\mathrm{pa}_{\mathcal{G}}(x_{it}^I)
\right), \quad
\widehat r_{i\ell}^{\mathcal G} = x_{i\ell} - \widehat \omega_i^{\mathcal G}
\left(\mathrm{pa}_{\mathcal{G}}(x_{i\ell})
\right),
\end{align}
and their sample means are 
\[ \bar r_i^{I,\mathcal G} := 
\frac{1}{m}\sum_{t=1}^{m}
\widehat r_{it}^{I,\mathcal G},
\qquad
\bar r_i^{\mathcal G}
:=
\frac{1}{n}\sum_{\ell=1}^{n}
\widehat r_{i\ell}^{\mathcal G}.
\]
Here, the observational residual standard deviation is estimated by 
\begin{equation}\label{eq:sample_residual_std}
\widehat{\std}_i^{\mathcal G}
:=
\left\{
\frac{1}{n}\sum_{\ell=1}^{n}
\left(
\widehat r_{i\ell}^{\mathcal G}
-
\bar r_i^{\mathcal G}
\right)^2
\right\}^{1/2},
\end{equation}
provided that $\widehat{\std}_i^{\mathcal G}>0$. And $\widehat \omega_i^{\mathcal G}(\cdot)$ denotes an estimator of the conditional mean function of $x_i$ given its candidate parent set $\operatorname{pa}_{\mathcal G}(x_{i})$, estimated using the observational samples. Collecting the nodewise scores yields
\[
\widehat{\operatorname{PRiM}}^{\mathcal G}
=
\left(
\widehat{\operatorname{PRiM}}_1^{\mathcal G},
\ldots,
\widehat{\operatorname{PRiM}}_p^{\mathcal G}
\right)^\top.
\]

For each candidate DAG $\mathcal G$, let
$$
\widehat T^{\mathcal G}
:=
\operatorname{Top}\text{-}k\bigl(|\widehat{\operatorname{PRiM}}^{\mathcal G}|\bigr)
$$
denote the set of variables corresponding to the top-$k$ largest absolute scores. If $\mathcal G$ is a correct causal graph, then the multiple root cause set is expected to coincide with $\widehat T^{\mathcal G}$, while the scores on its complement $(\widehat T^{\mathcal G})^c$ are expected to be close to zero. We therefore define the sample support-leakage score as
\begin{equation}\nonumber
\widehat L(\mathcal G)
:=
\bigl\|
\widehat{|\operatorname{PRiM}}^{\mathcal G}|_{(\widehat T^{\mathcal G})^c}
\bigr\|_\infty.
\end{equation}
We finally estimate the candidate DAG and the root cause set by 
\begin{equation}\nonumber
\widehat{\mathcal G}
=
\arg\min_{\mathcal G\in [\mathcal C]}\widehat L(\mathcal G),
\qquad
\widehat{\mathcal R}
=
\widehat T^{\widehat{\mathcal G}}.
\end{equation}

The complete procedure is summarized in Algorithm~\ref{alg:prim_standard}.

\subsection{Local PRiM Score 
Algorithm}\label{sec_local_prim}

The standard algorithm implements Theorem~\ref{thm:identifiability_unknown_dag} by enumerating all candidate DAGs in the estimated MEC $[\mathcal{C}]$, which can be computationally expensive when the equivalence class is large. To overcome this bottleneck, we exploit the locality of the PRiM score: for each variable $X_i$, $\operatorname{PRiM}_i^{\mathcal{G}}$ depends on a candidate DAG $\mathcal{G} \in [\mathcal{C}]$ solely through its local parent set $\operatorname{Pa}_{\mathcal{G}}(X_i)$. Under Assumption \ref{ass:nonlinear_non_absorption}, every true root cause has a nonzero population PRiM score for every parent set induced by a DAG in the true MEC, whereas each non-root cause has a zero score under its true parent set. Consequently, the minimum absolute PRiM score over these candidate parent sets is strictly positive for root causes and zero for non-root causes. 

Inspired by the local parent-set enumeration strategy used in intervention calculus when the DAG is absent (IDA)~\cite{maathuis2009estimating}, we recall the following lemma, which characterizes the possible parent sets of a variable within an MEC through locally valid edge orientations. 
\begin{lemma}[Lemma~3.1 of~\cite{maathuis2009estimating}]
\label{lem:ida_local}
Let $\mathcal{C}$ be a CPDAG representing the MEC $[\mathcal{C}]$, and let $Q \subseteq \mathit{sib}_i(\mathcal{C})$. Then $\mathcal{C}_{Q \to i}$ is locally valid if and only if there exists a DAG $\mathcal{G} \in [\mathcal{C}]$ such that
\[
\Pa_{\mathcal{G}}(X_i) = \Pa_{\mathcal{C}}(X_i) \cup Q.
\]
\end{lemma}
By Lemma~\ref{lem:ida_local}, the collection of parent sets of $X_i$ induced by all DAGs in $[\mathcal{C}]$, denoted $\mathcal{P}_i(\mathcal{C}) := \{\Pa_{\mathcal{G}}(X_i) : \mathcal{G} \in [\mathcal{C}]\}$, can be enumerated purely locally as 
\[
\begin{aligned}
\mathcal{P}_i(\mathcal{C})
= \bigl\{\Pa_{\mathcal{C}}(X_i) \cup Q : \;& Q \subseteq \mathit{sib}_i(\mathcal{C}), \\[-1mm]
& \mathcal{C}_{Q \to i} \text{ is locally valid}\bigr\}.
\end{aligned}
\]

Although enumerating locally valid parent sets discards the multiplicity of each parent set across $[\mathcal{C}]$, taking the minimum absolute PRiM score over $\mathcal{P}_i(\mathcal{C})$ is invariant to multiplicities and suffices to separate root causes from non-root causes, as formalized in the following corollary. 

\begin{corollary}[Local Identifiability of the Root Cause Set]
\label{cor:local_identifiability}
Let $\mathcal{C}$ be the CPDAG corresponding to the 
ground-truth DAG $\mathcal{G}^\star$, and let $\mathcal{P}_i(\mathcal{C})$ denote the collection of locally valid candidate parent sets of $X_i$. Define the minimum absolute PRiM score of $X_i$ as $M_i(\mathcal C)
:=
\min_{\pi_i\in\mathcal{P}_i(\mathcal C)}
\left|
\operatorname{PRiM}_i(\pi_i)
\right|$. Under Assumption~\ref{ass:nonlinear_non_absorption}, for every $i \in [p]$, $M_i(\mathcal C)>0\Longleftrightarrow
X_i\in\mathcal R$. Equivalently, 
$$\mathcal R=\left\{X_i:M_i(\mathcal C)>0\right\}.$$
\end{corollary}

Based on Corollary~\ref{cor:local_identifiability}, we propose a local procedure for estimating the root cause set without enumerating global DAGs: (1)~learn a CPDAG $\mathcal{C}$ from observational data to represent the estimated MEC; (2)~enumerate, for each variable $X_i$, all locally valid candidate parent sets $\pi_i$ compatible with $\mathcal{C}$; (3)~estimate the sample score ${\operatorname{PRiM}}_i(\pi_i)$ for each candidate parent set; (4)~assign to each variable the minimum absolute score $|{\operatorname{PRiM}}_i|$ over its candidate parent sets; and (5)~select the $k$ variables with the largest resulting local scores as the estimated root cause set $\widehat{\mathcal{R}}$. The complete procedure is summarized in Algorithm~\ref{alg:prim_local}.

\begin{algorithm}[t]
\caption{Local PRiM score Algorithm}
\label{alg:prim_local}
\footnotesize
\begin{algorithmic}[1]

\REQUIRE Observational data 
$\mathcal{D}_N=\{\boldsymbol{x}_1,\ldots,\boldsymbol{x}_n\}$,
interventional data 
$\mathcal{D}_A=\{\boldsymbol{x}^{I}_1,\ldots,\boldsymbol{x}^{I}_m\}$,
CPDAG $\mathcal{C}$, and the number of root causes $k$

\ENSURE Estimated root cause set $\widehat{\mathcal{R}}$

\FOR{$i=1$ to $p$}

    \STATE $\Theta_i \gets \emptyset$

    \FOR{each subset $Q \subseteq \mathit{sib}_{i}(\mathcal{C})$}
        \IF{$\mathcal{C}_Q \to i$ is locally valid (i.e., has no new v-structure with collider $X_i$)}
            \STATE $\pi_i
            \gets
            Q \cup \operatorname{Pa}_{\mathcal{C}}(X_i)$

            \STATE Compute 
            $\widehat{\operatorname{PRiM}}_i(\pi_i)$
            using $\pi_i$ as the candidate parent set

            \STATE $\Theta_i
            \gets
            \Theta_i
            \cup
            \left\{
            \widehat{\operatorname{PRiM}}_i(\pi_i)
            \right\}$
        \ENDIF
    \ENDFOR

    \STATE $|\widehat{\operatorname{PRiM}}_i|
    \gets
    \min_{\theta \in \Theta_i} |\theta|$

\ENDFOR

\STATE $\widehat{\mathcal{R}} \leftarrow \mathrm{Top}\text{-}k\big((|\widehat{\mathrm{PRiM}}_i|)_{i=1}^p\big)$

\RETURN $\widehat{\mathcal{R}}$

\end{algorithmic}
\end{algorithm}

\subsection{Asymptotic Consistency}
In this subsection, we establish the asymptotic consistency of the standard and local PRiM score algorithms in two regimes: a fixed intervention strength and varying intervention strengths. For each regime, we state the required assumptions and establish conditions under which both algorithms recover the true root cause set with probability tending to one. 

\begin{assumption}[Moment and Estimation Conditions]\label{ass:estimation_regularity}
Let $\mathcal{C}$ denote the CPDAG corresponding to the ground-truth DAG $\mathcal{G}^\star$, and let $n$ and $m$ denote the observational and interventional sample sizes, respectively. For each $i \in [p]$ and $\mathcal{G} \in [\mathcal{C}]$, let $\widehat{\omega}_i^{\mathcal{G}}$ denote an estimator of $\omega_i^{\mathcal{G}}$ fitted using the observational sample. The following conditions hold:
\begin{enumerate}
    \item \emph{Structural Consistency:} The estimated CPDAG $\widehat{\mathcal{C}}$ is asymptotically consistent, satisfying
    \[
    \lim_{n \to \infty} \mathbb{P}(\widehat{\mathcal{C}} = \mathcal{C}) = 1;
    \]
    \item \emph{Finite Moment Conditions:} The observational variable has a finite second moment with non-degenerate residual variance, and the interventional quantities have finite first moments:
    \begin{equation}\nonumber
        \begin{gathered}
            0 < \operatorname{Var}(r_i^{\mathcal{G}}) \le \mathbb{E}[X_i^2] < \infty, \\
            \mathbb{E}[|X_i^I|] + \mathbb{E}\!\left[\left|\omega_i^{\mathcal{G}}\bigl(\operatorname{Pa}_{\mathcal{G}}(X_i^I)\bigr)\right|\right] < \infty;
        \end{gathered}
    \end{equation}
    \item \emph{Observational Estimation Consistency:} The empirical mean squared error of the conditional mean estimator under the observational distribution vanishes in probability as $n \to \infty$: 
    \[
    \frac{1}{n}\sum_{\ell=1}^{n}
    \left|
    \widehat\omega_i^{\mathcal G}
    \bigl(\operatorname{pa}_{\mathcal G}(x_{i\ell})\bigr)
    -
    \omega_i^{\mathcal G}
    \bigl(\operatorname{pa}_{\mathcal G}(x_{i\ell})\bigr)
    \right|^2
    \xrightarrow{p}0;
    \]
    \item \emph{Interventional Estimation Consistency:} The empirical mean absolute error of the observational regression estimator, when evaluated on the interventional samples, vanishes in probability as $n, m \to \infty$: 
    \[
    \frac{1}{m}\sum_{t=1}^{m}
    \left|
    \widehat\omega_i^{\mathcal G}
    \bigl(\operatorname{pa}_{\mathcal G}(x_{it}^{I})\bigr)
    -
    \omega_i^{\mathcal G}
    \bigl(\operatorname{pa}_{\mathcal G}(x_{it}^{I})\bigr)
    \right|
    \xrightarrow{p}0.
    \]
\end{enumerate}
\end{assumption}

\begin{theorem}[Asymptotic Consistency for Multiple Root Cause Recovery]\label{the:consistency}
Consider the nonlinear SEMs with fixed $p$ variables and a fixed mean-shift intervention $\boldsymbol{\delta}_\mathcal{R}$. Let $\mathcal{C}$ denote the CPDAG, whose MEC $[\mathcal{C}]$ contains the ground-truth DAG $\mathcal{G}^\star$, and let $\mathcal{R}$ denote the root cause set with $\#\mathcal{R} = k$. Suppose that Assumptions~\ref{ass:nonlinear_non_absorption} and~\ref{ass:estimation_regularity} hold. Then,
\[
\mathbb{P}(\widehat{\mathcal{R}} = \mathcal{R}) \longrightarrow 1 \qquad \text{as } n, m \to \infty,
\]
where $\widehat{\mathcal{R}}$ is the root-cause set returned by either Algorithm~\ref{alg:prim_standard} or Algorithm~\ref{alg:prim_local}.
\end{theorem}

Theorem~\ref{the:consistency} establishes the asymptotic consistency of both algorithms as the observational and interventional sample sizes increase, without requiring the intervention strengths to diverge. We next consider the setting where the abnormal sample size $m$ is fixed (including the single sample case $m = 1$, as in~\cite{li2025root}); we introduce the following signal-to-noise scaling assumption.

\begin{assumption}[Signal-to-Noise Scaling for Fixed Number of Anomalous Samples]\label{ass:few_sample_scaling}
Let abnormal sample size $m \ge 1$ be fixed and consider a mean-shift intervention vector $\boldsymbol{\delta}_{\mathcal R}$ with root cause support $\mathcal{R}$ ($\#\mathcal{R} = k$). For each $i \in [p]$ and $\mathcal{G} \in [\mathcal{C}]$, the following conditions hold as $n \to \infty$ and the intervention strengths of the root causes increase:
\begin{enumerate}
    \item \emph{Diverging Signal Margin:} The minimum population PRiM score over root causes diverges:
    \[
    \Delta(\boldsymbol{\delta}_\mathcal{R}) := \min_{\mathcal{G} \in [\mathcal{C}]} \min_{r:\, X_r \in \mathcal{R}} \left|\operatorname{PRiM}_r^{\mathcal{G}}\right| \longrightarrow \infty;
    \]
    \item \emph{Relative Residual Fluctuation:} The centered interventional residual fluctuation grows slower than $\Delta(\boldsymbol{\delta}_\mathcal{R})$:
    \[
    \mathbb{E}\!\left[\left|r_i^{I,\mathcal{G}} - \mathbb{E}[r_i^{I,\mathcal{G}}]\right|\right] = o\bigl(\Delta(\boldsymbol{\delta}_\mathcal{R})\bigr);
    \]
    \item \emph{Relative Interventional Estimation Error:} The empirical regression error on the interventional samples grows slower than $\Delta(\boldsymbol{\delta}_\mathcal{R})$:
    \[
    \frac{1}{m}\sum_{t=1}^{m} \left|\widehat{\omega}_i^{\mathcal{G}}\bigl(\operatorname{pa}_{\mathcal{G}}(x_{it}^I)\bigr) - \omega_i^{\mathcal{G}}\bigl(\operatorname{pa}_{\mathcal{G}}(x_{it}^I)\bigr)\right| = o_p\bigl(\Delta(\boldsymbol{\delta}_\mathcal{R})\bigr).
    \]
\end{enumerate}
\end{assumption}

\begin{corollary}[Asymptotic Consistency with Fixed Number of Anomalous Samples]\label{cor:single_sample_consistency}
Consider the nonlinear SEMs with fixed $p$ variables and a fixed number of anomalous samples $m \ge 1$. Suppose that Assumption~\ref{ass:nonlinear_non_absorption}, conditions~1)--3) of Assumption~\ref{ass:estimation_regularity}, and Assumption~\ref{ass:few_sample_scaling} hold. Then,
\[
\mathbb{P}(\widehat{\mathcal{R}} = \mathcal{R}) \longrightarrow 1 \qquad \text{as } n \to \infty \text{ and } \Delta(\boldsymbol{\delta}_\mathcal{R}) \to \infty,
\]
where $\widehat{\mathcal{R}}$ is the root cause set returned by either Algorithm~\ref{alg:prim_standard} or Algorithm~\ref{alg:prim_local}.
\end{corollary}
Corollary~\ref{cor:single_sample_consistency} shows that even with a single or a small fixed number of anomalous samples, both algorithms achieve consistent root cause recovery, provided that the intervention signals at the root causes dominate the residual fluctuations and estimation errors. 

\begin{remark}\label{rem:practical_estimators}
Assumptions~\ref{ass:estimation_regularity} and~\ref{ass:few_sample_scaling} provide modular regularity conditions that are naturally satisfied by standard structure learning and regression estimators. In practice, these conditions are instantiated and verified through the following components: 
\begin{enumerate}
    \item [(i)]  \textbf{Structure learning:} Condition~1) of Assumption~\ref{ass:estimation_regularity} holds for classical constraint- or score-based methods (such as the PC or GES algorithms) under causal faithfulness~\cite{spirtes2000causation,kalisch2007estimating,chickering2002optimal,nazaret2024extremely}. 

    \item [(ii)]~\textbf{Regression estimator:} 
    For linear SEMs with non-degenerate covariance matrices, ordinary least squares is $\sqrt{n}$-consistent ($\|\widehat{\boldsymbol{\beta}}_i^{\mathcal{G}} - \boldsymbol{\beta}_i^{\mathcal{G}}\| = o_p(1)$ as $n \to \infty$) and its centered residual fluctuation is independent of $\boldsymbol{\delta}_\mathcal{R}$, thereby automatically satisfying conditions~3)--4) of Assumption~\ref{ass:estimation_regularity} as well as conditions~2)--3) of Assumption~\ref{ass:few_sample_scaling} (since the error on $\operatorname{pa}_{\mathcal{G}}(x_{it}^I) = O_p(\Delta(\boldsymbol{\delta}_\mathcal{R}))$ scales as $o_p(1) \cdot O_p(\Delta(\boldsymbol{\delta}_\mathcal{R})) = o_p(\Delta(\boldsymbol{\delta}_\mathcal{R}))$). For nonlinear SEMs, Gaussian process regression with universal kernels achieves empirical consistency conditions~3)--4) under standard smoothness conditions~\cite{seeger2004gaussian,williams2006gaussian,vaart2008rates}, and satisfies conditions~2)--3) of Assumption~\ref{ass:few_sample_scaling} under bounded nonlinear mechanisms (\eg, $\tanh$, $\sin$, or $\arctan$) or when $n$ grows sufficiently fast relative to $\Delta(\boldsymbol{\delta}_\mathcal{R})$.
\end{enumerate}
\end{remark}

\section{Experiments}\label{sec:experiments}
In this section, we evaluate the finite sample performance of the proposed PRiM-score in identifying root causes using both synthetic and real-world datasets. Our source code is
available at \url{https://github.com/guoxichen0/PRiM}.

\subsection{Synthetic Data Experiments}\label{sec:synthetic-data}
In this subsection, we conduct three sets of synthetic experiments to comprehensively evaluate the proposed PRiM-score framework: (1) comparisons with existing baselines under linear and nonlinear SEMs; (2) an empirical assessment of the asymptotic consistency results in Theorem~\ref{the:consistency} and Corollary~\ref{cor:single_sample_consistency}; and (3) a runtime comparison between \texttt{PRiM-Score-Local} and \texttt{PRiM-Score-Standard}.

We generate observational and interventional samples according to models \eqref{model_observation} and \eqref{model_intervention}, respectively, considering both linear and nonlinear structural equation models (SEMs). The underlying causal DAG is generated using the Erd{\H{o}}s-R{\'e}nyi model ER$(p,d)$~\cite{erd6s1960evolution}, where $p$ denotes the number of vertices and $d$ represents the expected average degree. For the linear SEM, the nonzero entries of the coefficient matrix $\mathbf{B}$ are independently drawn from $\mathrm{Unif}([-1.5,-0.5] \cup \allowbreak [0.5,1.5])$. For the nonlinear SEM, the nonlinear functions are randomly selected from $\{\mathrm{quadratic}, \allowbreak \sin, \allowbreak \cos, \allowbreak \tanh, \allowbreak \arctan, \allowbreak \mathrm{softsign}\}$. In both settings, the exogenous noise terms are independently drawn from a Gaussian distribution, and the entries of the intercept vector $\boldsymbol{b}$ are 0.5.

For each experimental setting, we generate 10 independent SEM instances. For each instance, we generate $n$ normal observational samples and randomly select 10 root cause sets. For each root cause set, we generate $m$ interventional samples with intervention strength $\delta_*$. The same normal observational dataset is used for root cause recovery across the 10 root cause sets, while the interventional samples are generated separately for each set. Consequently, each experimental setting comprises 100 root cause set recovery tasks, involving a total of $100 \cdot m$ interventional samples with potentially different root cause sets. 

Unless otherwise specified, we estimate the CPDAG $\widehat{\mathcal{C}}$ from the observational data using Extremely Greedy Equivalence Search (XGES)~\cite{nazaret2024extremely} under linear SEMs and the PC algorithm~\cite{kalisch2007estimating} paired with the Randomized Conditional Independence Test (RCIT)~\cite{strobl2019approximate} under nonlinear SEMs. To estimate the conditional mean functions $\widehat{\omega}_i^{\mathcal{G}}$, we employ ordinary least squares (OLS) for linear SEMs and Gaussian process (GP) regression~\cite{seeger2004gaussian,williams2006gaussian} for nonlinear SEMs. For \texttt{PRiM-Score-Standard}, after selecting the candidate DAG $\widehat{\mathcal{G}}$ using $\#\mathcal{R}$, variables are ranked in descending order of $|\widehat{\mathrm{PRiM}}_i^{\widehat{\mathcal{G}}}|$ to evaluate $\mathrm{Recall}@k$.

\subsubsection{\textbf{Main Comparison under Linear and Nonlinear SEMs}}

We evaluate the algorithm under both linear and nonlinear SEMs. Unless otherwise specified, we set $p=50$, $d=3$, and $m=10$. We consider four scenarios with two settings for the exogenous noise variances. In scenarios~(i) and~(ii), we draw the variances independently from $\operatorname{Unif}(0.5,2)$, and in scenarios~(iii) and~(iv), we set all noise variances to $1$:  
\textbf{(i)} varying the normal observational sample size $n \in \{500,1500,2000\}$ with $\#\mathcal{R}=3$ and $\delta_{*}=1.5$; 
\textbf{(ii)} varying the number of root causes $\#\mathcal{R} \in \{1,5,10\}$ with $n=1000$ and $\delta_{*} =1.5$; 
\textbf{(iii)} varying the intervention strength $\delta_{*} \in \{1,1.5,2\}$ with $\#\mathcal{R}=3$ and $n=1000$; and 
\textbf{(iv)} varying the interventional sample size $m \in \{1, 5, 20\}$ with $n=1000$, $\#\mathcal{R}=3$, and $\delta_{*}=3$.

\noindent\textbf{Baseline Methods.} 
We evaluate the root-cause ranking performance of the proposed PRiM-score methods, namely \texttt{PRiM-Score-Standard} and \texttt{PRiM-Score-\allowbreak Local}, against several existing baselines, including \texttt{Squared-Z-Score} (\ie, $(\widehat{\mu}_j^I-\widehat{\mu}_j)^2/\widehat{\sigma}_j^2$ for each $j\in[p]$), \texttt{Score-Ordering} proposed by \cite{orchard2024root}, and \texttt{RC-Score} considered in \cite{li2025root}. We further consider an additional variant, termed \texttt{PRiM-Score-NOTEARS}, which first estimates a causal DAG using NOTEARS \cite{zheng2020learning} and then computes the PRiM-scores based on the parent sets in the estimated DAG. 

Following \cite{li2025root}, we construct two additional graph-based baselines, termed \texttt{NOTEARS-2$\allowbreak \#\mathcal{R}$} and \texttt{CPDAG-2$\#\mathcal{R}$}, which combine an estimated causal graph with an aberrant variable set. Specifically, the aberrant set consists of the top $2\#\mathcal R$ variables ranked by their Squared-Z-Scores, where $\#\mathcal R$ denotes the true number of root causes. Variables within this aberrant set are ranked according to the causal ordering derived from the estimated graph. For \texttt{CPDAG-2$\#\mathcal{R}$}, undirected edges are resolved using squared Z-scores,  giving priority to variables with larger scores. The remaining variables are ranked in descending order of their squared Z-scores. 

All methods are evaluated in the unknown causal graph setting, without access to the true DAG. In particular, \texttt{Squared-Z-Score} serves as a graph-agnostic baseline that relies solely on marginal mean deviations.

\noindent\textbf{Metrics.}
We evaluate the root cause ranking performance of different methods using Recall@$k$, defined as 
\[
\mathrm{Recall}@k
:=
\frac{1}{N}\sum_{i=1}^{N}
\frac{\#\bigl(\mathcal{R}_i\cap\widehat{\mathcal{R}}_i^{(k)}\bigr)}
{\#\mathcal{R}_i}.
\]
Here, $N=100$ denotes the number of experimental trials, and $\#$ denotes the cardinality of a set. For the $i$-th trial, $\mathcal{R}_i$ denotes the true root-cause set, and $\widehat{\mathcal{R}}_i^{(k)}$ denotes the set of top-$k$ ranked variables returned by a method. Recall@$k$ measures the average proportion of true root causes recovered among the top-$k$ candidates. A higher value indicates better root-cause ranking performance, with a value of 1 indicating that all true root causes are included among the top-$k$ candidates in every trial.

\begin{figure*}[tp]
    \centering
    \subfloat[Varying the normal sample sizes $n$\label{fig:nonlinear_gaussian_normal_size}]{
        \includegraphics[width=\textwidth, trim={0.2cm 1.9cm 0 0}, clip]{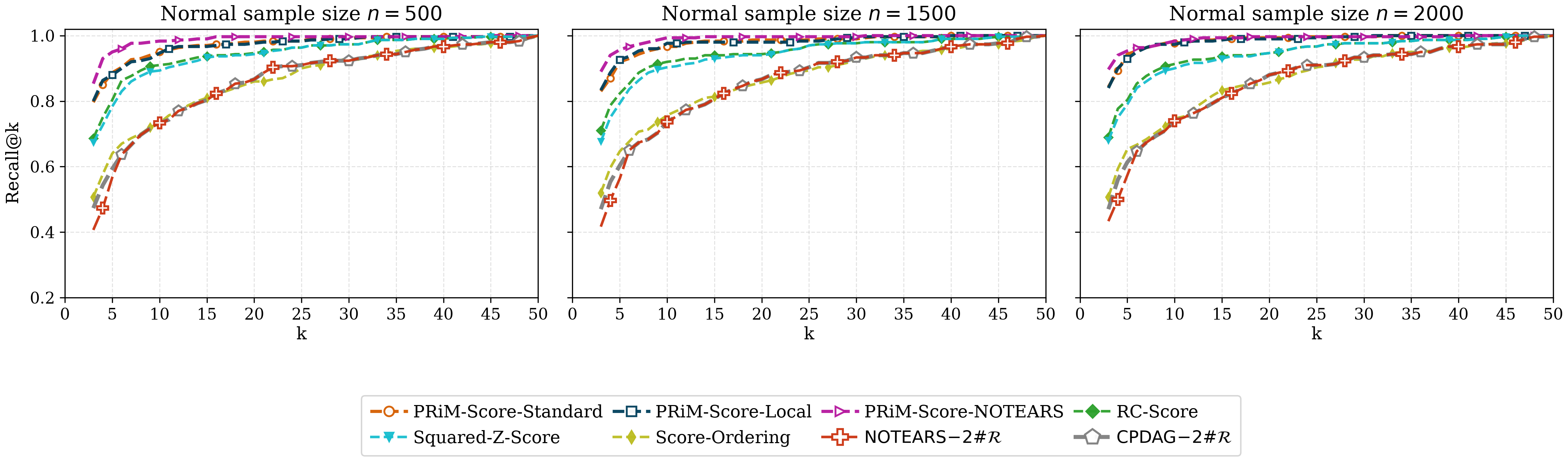}
    }\\
    \vspace{1em}
    \subfloat[Varying the number of root causes $\#\mathcal{R}$\label{fig:nonlinear_gaussian_roots}]{
        \includegraphics[width=\textwidth, trim={0.2cm 1.9cm 0 0}, clip]{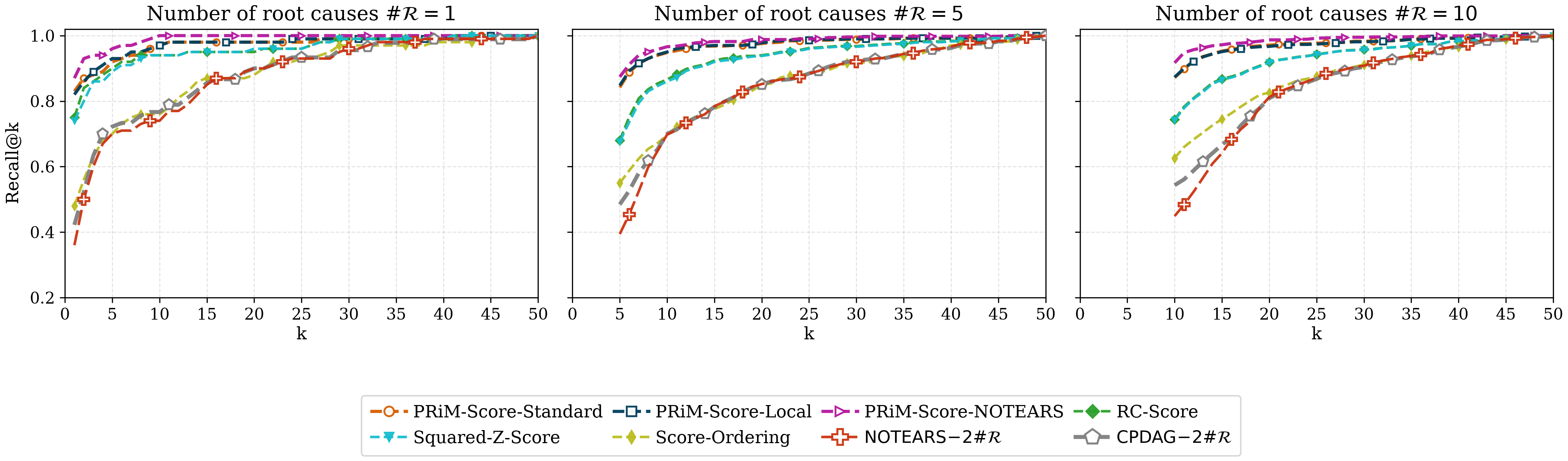}
        }\\
    \vspace{1em}
    \subfloat[Varying the intervention strength $\delta$\label{fig:nonlinear_gaussian_delta}]{
        \includegraphics[width=\textwidth, trim={0.2cm 1.9cm 0 0}, clip]{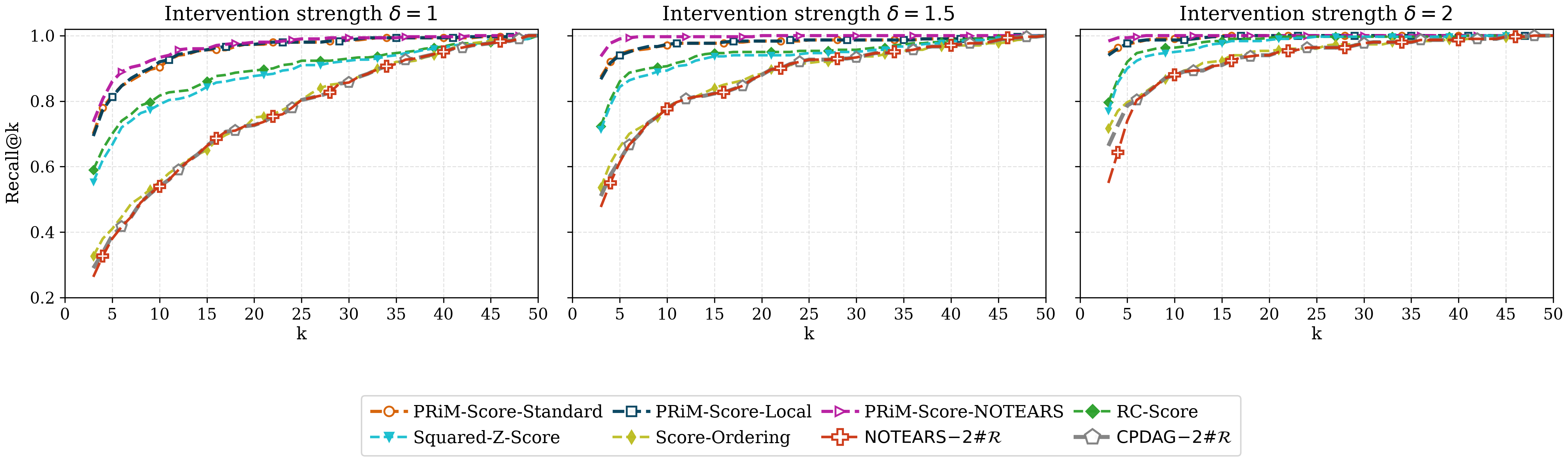}
        }\\
    \vspace{1em}
    \subfloat[Varying the number of anomalous samples $m$\label{fig:nonlinear_gaussian_abnormal_size}]{
        \includegraphics[width=\textwidth, trim={0.2cm 1.9cm 0 0}, clip]{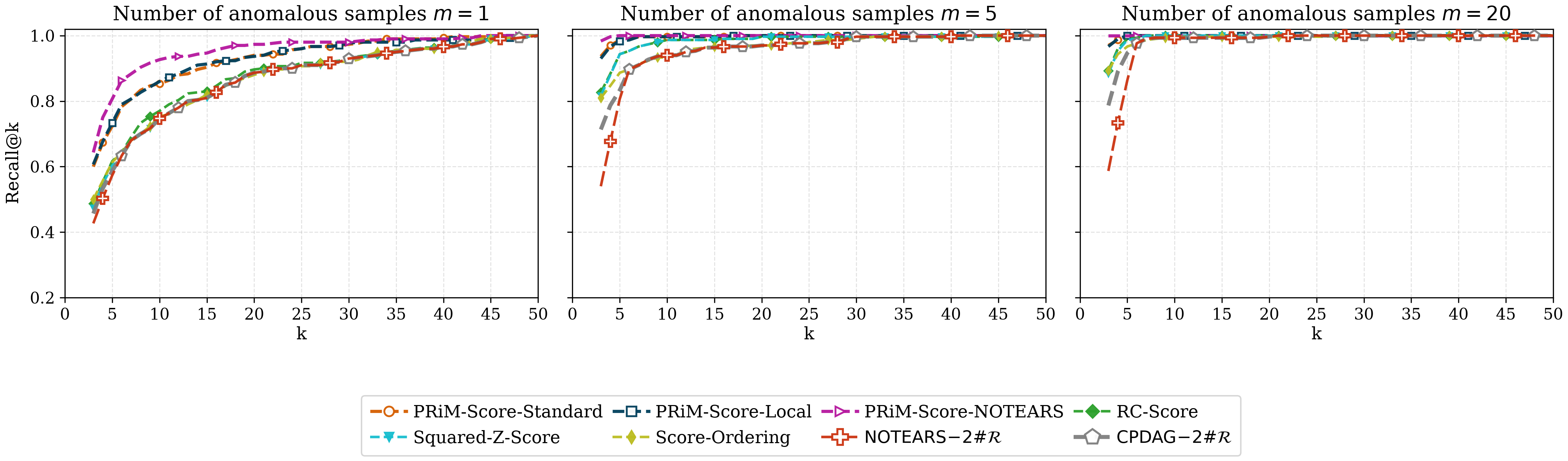}
        }\\
    
    \vspace{0.1em}
    \includegraphics[width=0.8\textwidth]{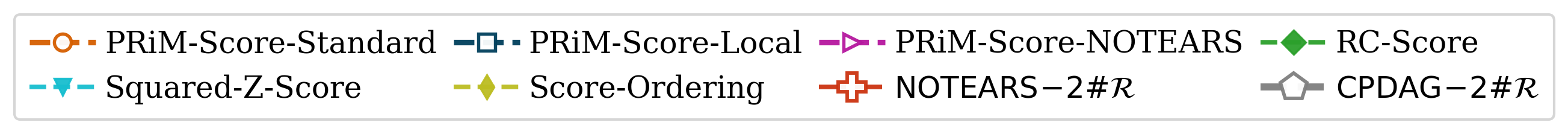}
    
    \caption{Recall@$k$ comparison of different methods under nonlinear Gaussian SEMs with varying normal sample sizes, numbers of root causes, intervention strengths, and numbers of anomalous samples.}
    \label{fig:recall_nonlinear_gaussian}
\end{figure*}

\begin{figure*}[tp]
    \centering
    \subfloat[
        Varying the observational sample size $n$
        \label{fig:linear_gaussian_normal_size}
    ]{
        \includegraphics[
            width=\textwidth,
            trim={0.2cm 1.9cm 0 0},
            clip
        ]{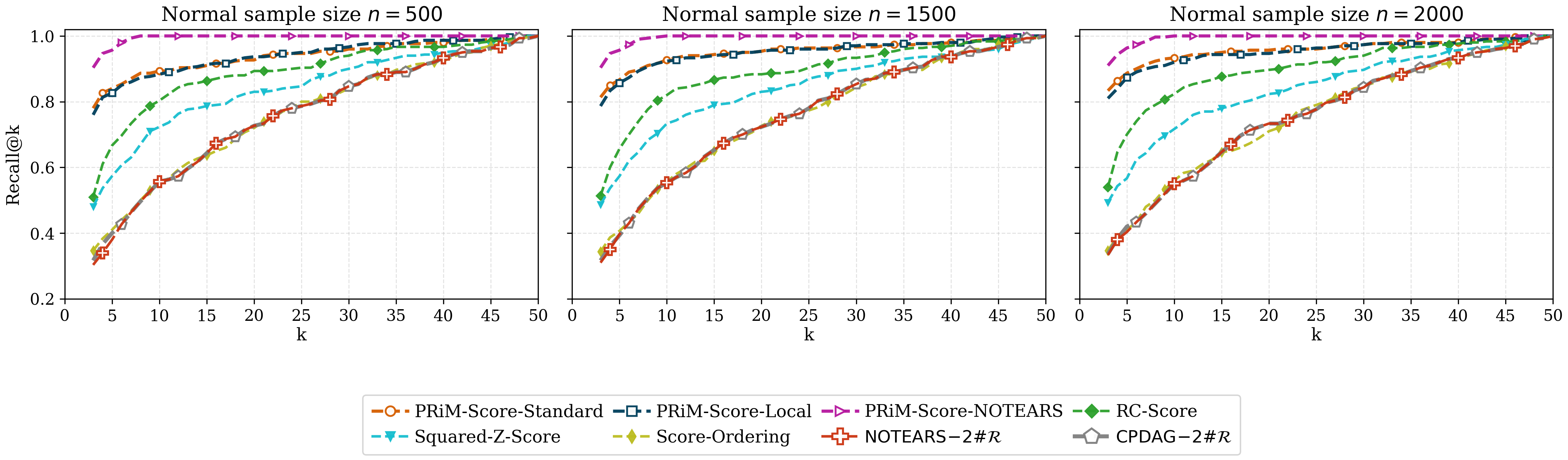}
    }\\
    \vspace{1em}
    \subfloat[
        Varying the number of root causes $\#\mathcal{R}$
        \label{fig:linear_gaussian_roots}
    ]{
        \includegraphics[
            width=\textwidth,
            trim={0.2cm 1.9cm 0 0},
            clip
        ]{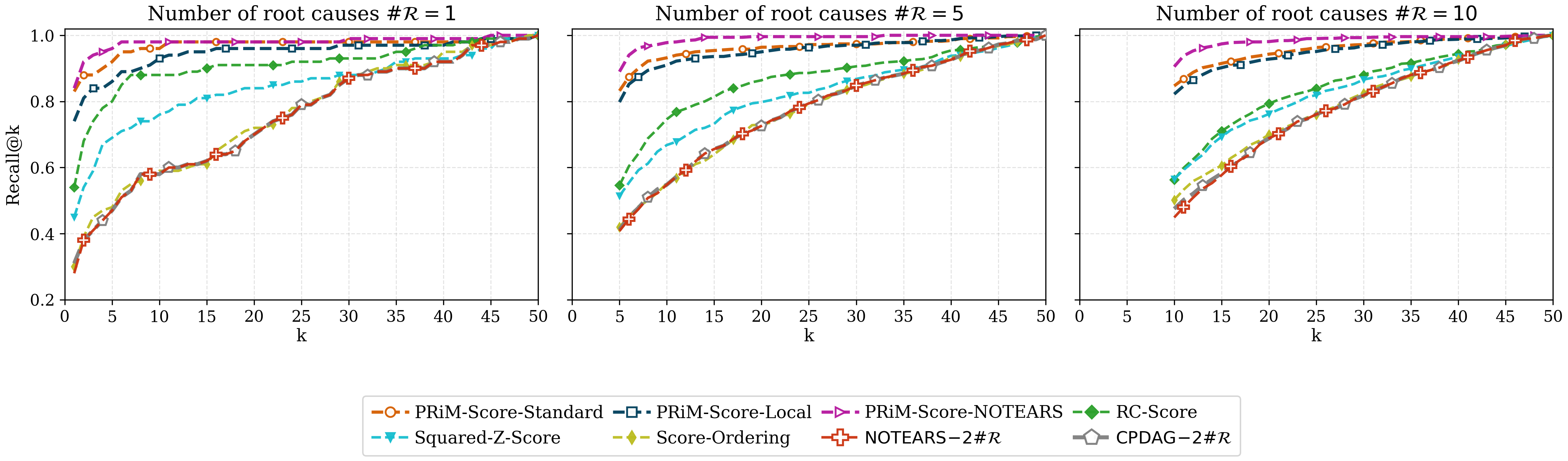}
    }\\
    \vspace{1em}
    \subfloat[
        Varying the intervention strength $\delta$
        \label{fig:linear_gaussian_delta}
    ]{
        \includegraphics[
            width=\textwidth,
            trim={0.2cm 1.9cm 0 0},
            clip
        ]{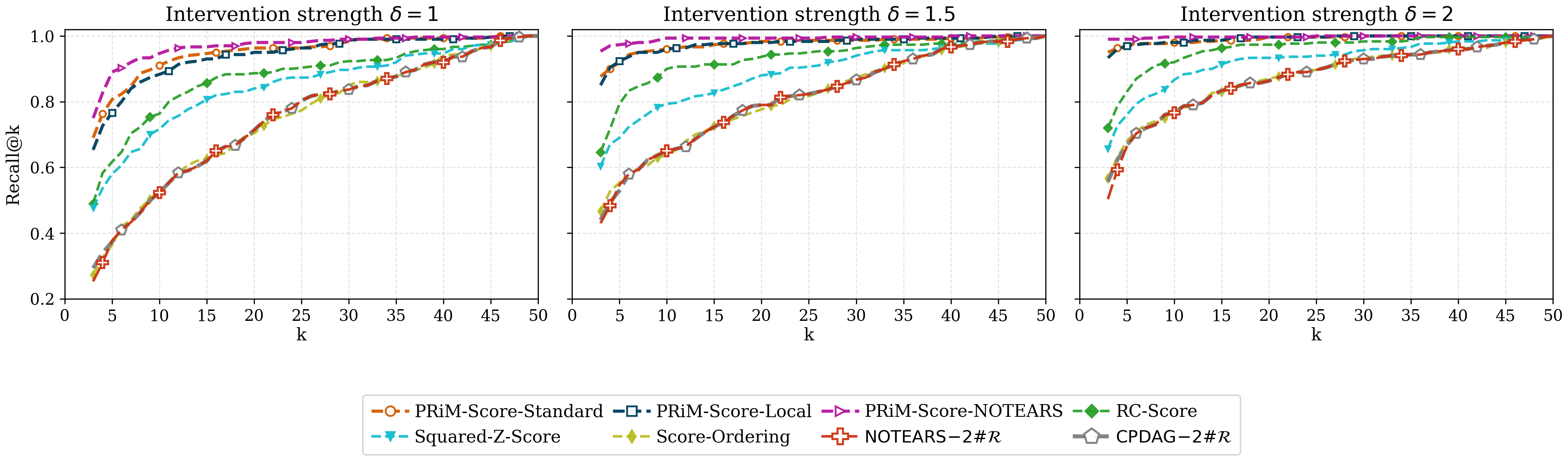}
    }\\
    \vspace{1em}
    \subfloat[
        Varying the number of anomalous samples $m$
        \label{fig:linear_gaussian_abnormal}
    ]{
        \includegraphics[
            width=\textwidth,
            trim={0.2cm 1.9cm 0 0},
            clip
        ]{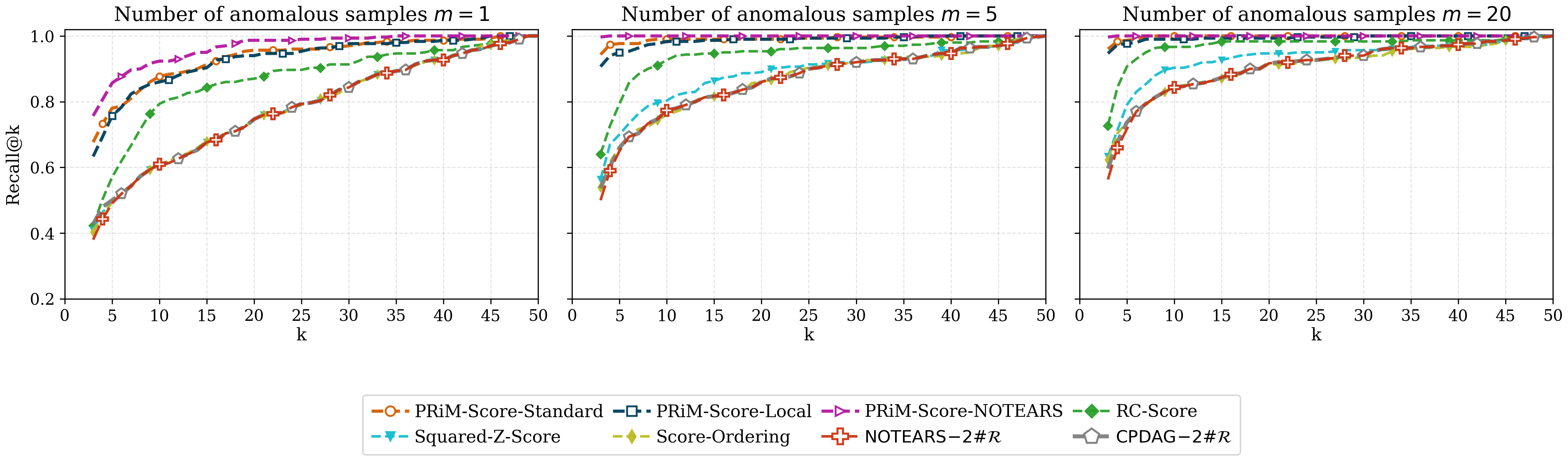}
    }\\
    \vspace{0.5em}
    \includegraphics[width=0.8\textwidth]{Figures/legend.png}

    \caption{Recall@$k$ comparison of different methods under linear Gaussian SEMs with varying observational sample sizes, numbers of root causes, intervention strengths, and numbers of anomalous samples.}
    \label{fig:recall_linear_gaussian}
\end{figure*}

\noindent\textbf{Results.}
Figures~\ref{fig:recall_nonlinear_gaussian} and \ref{fig:recall_linear_gaussian} compare the Recall@\(k\) curves of all methods under nonlinear and linear SEMs with Gaussian noise, respectively. As shown in the subfigures, the proposed PRiM-score methods (\ie, \texttt{PRiM-Score-Standard} and \texttt{PRiM-Score-Local}) generally outperform the competing baselines across varying normal sample sizes \(n\), numbers of root causes \(\#\mathcal{R}\), intervention strengths \(\delta\), and numbers of anomalous samples \(m\). In particular, they outperform the competing methods even in challenging settings with numerous root causes ($\#\mathcal{R}=10$) or a single anomalous sample ($m=1$). Moreover, consistent with our asymptotic guarantees in Theorem~\ref{the:consistency} and Corollary~\ref{cor:single_sample_consistency}, the Recall@\(k\) of the proposed methods steadily improves as \(n\), \(m\), or \(\delta\) increases, approaching nearly perfect recall at small \(k\) when \(m\) or \(\delta\) is sufficiently large. 

Notably, \texttt{PRiM-Score-NOTEARS} achieves the strongest overall performance in these synthetic settings, illustrating the flexibility of the PRiM-score framework when paired with different causal structure learners. This strong performance can be largely attributed to the high varsortability commonly present in synthetic SEMs \cite{reisach2021beware}, where marginal variances tend to increase along the causal order and allow MSE-based continuous structure learners such as NOTEARS to recover highly accurate DAGs. In contrast, \texttt{PRiM-Score-Standard} and \texttt{PRiM-Score-Local} operate purely within the estimated MEC without relying on varsortability, offering stronger theoretical robustness when such scale-dependent signals do not hold.

Among the competing baselines, \texttt{RC-Score} generally performs better than \texttt{Score-Ordering} and \texttt{Squared-Z-\allowbreak Score}, but remains less effective than the proposed methods, particularly when multiple root causes coexist. By contrast, \texttt{Squared-Z-Score} relies solely on marginal mean shifts and thus cannot distinguish direct interventions from changes propagated through causal relationships. Furthermore, \texttt{NOTEARS-2$\#\mathcal{R}$} and \texttt{CPDAG-2$\#\mathcal{R}$} exhibit substantially lower Recall@\(k\), suggesting that causal structure information alone is insufficient for accurate root cause identification without accounting for intervention-induced changes in the underlying mechanisms. Additional simulation results, including scalability across varying graph dimensions $p \in \{20, 50, 100\}$ under linear and nonlinear SEMs (Figure~\ref{fig:recall_by_dimension}), an ablation study assessing the impact of causal graph estimation (Figure~\ref{fig:ablation_oracle}), and main comparison under linear and nonlinear SEMs with Laplace noise (Figures~\ref{fig:recall_linear_laplace}--\ref{fig:recall_nonlinear_laplace}), are provided in Appendix~\ref{app:simulation}, further confirming the robustness and scalability of the proposed framework. 
\vspace{-2mm}

\begin{figure}[!b]
    \centering
    \subfloat[Recall@$3$]{%
        \includegraphics[width=0.8\linewidth, trim={0 0.57cm 0 0}, clip]{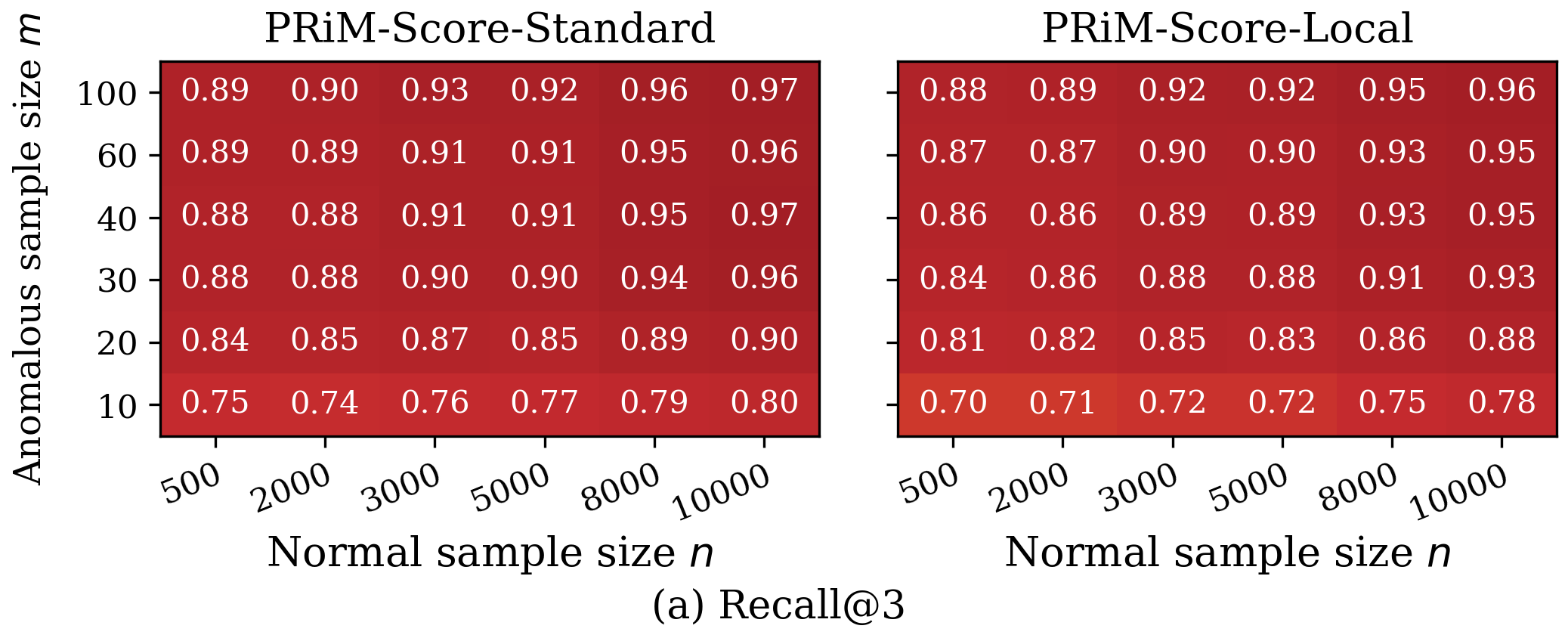}%
        \label{fig:heatmap_nm_mean}%
    }\\
    \vspace{1em}
    \subfloat[Exact recovery probability]{%
        \includegraphics[width=0.8\linewidth, trim={0 0.58cm 0 0}, clip]{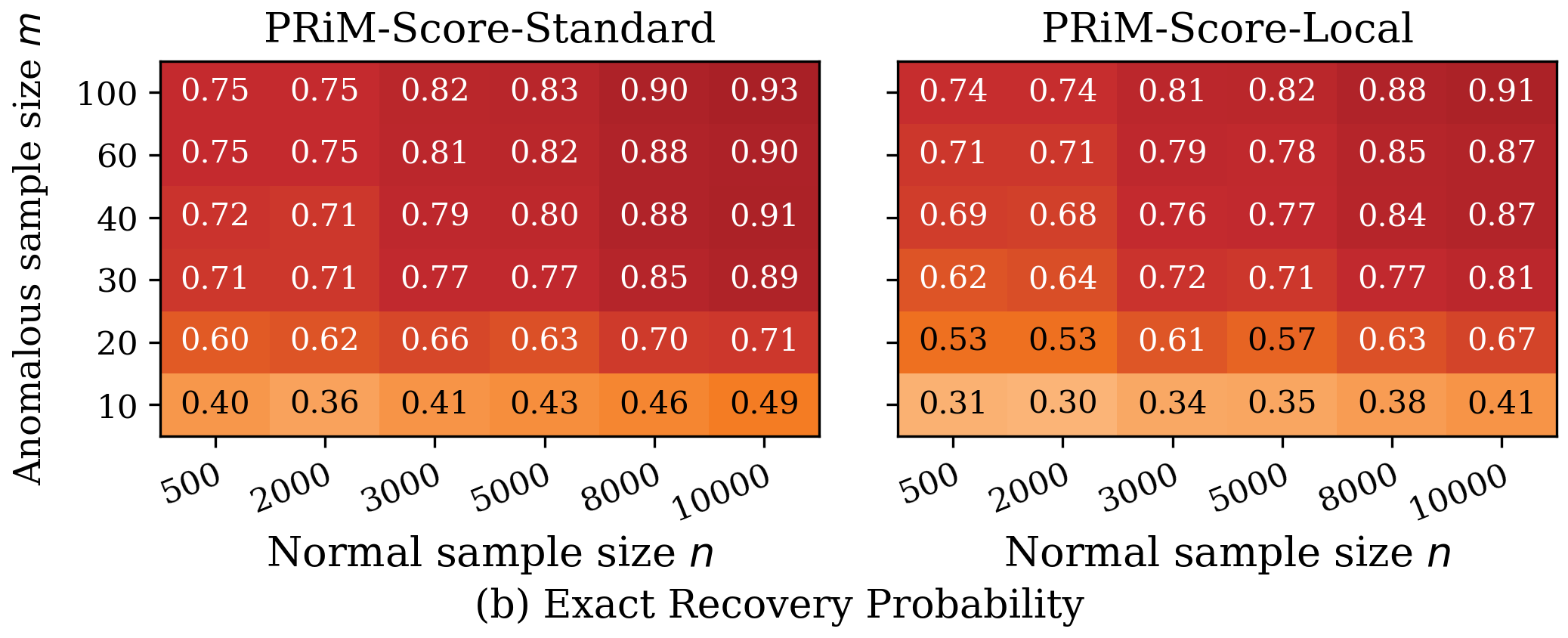}%
        \label{fig:heatmap_nm_exact}%
    }
    \caption{Empirical assessment of Theorem~\ref{the:consistency} under linear Gaussian SEMs  with fixed $\delta = 1.2$: heatmaps of (a)~Recall@$3$ and (b)~exact recovery probability across varying normal sample sizes $n$ and anomalous sample sizes $m$ for \texttt{PRiM-Score-Standard} and \texttt{PRiM-Score-Local}.}
    \label{fig:heatmap_nm}
\end{figure}

\subsubsection{\textbf{Empirical Assessment of Asymptotic Consistency}}

To examine the recovery trends predicted by Theorem~\ref{the:consistency} and Corollary~\ref{cor:single_sample_consistency}, we conduct two grid studies for both \texttt{PRiM-Score-Standard} and \texttt{PRiM-Score-Local} under linear Gaussian SEMs ($p = 50$, $d = 3$, $\#\mathcal{R} = 3$, $\varepsilon_i \sim \mathcal{N}(0,1)$, and $b_i = 0.5$). We consider $n\in\{500,2000,3000,5000,8000,10000\}$ in both studies: (i) jointly varying $(n,m)$ with fixed intervention strength $\delta=1.2$, corresponding to Theorem~\ref{the:consistency}; and (ii) jointly varying $(n,\delta)$ with fixed anomalous sample size $m=10$, corresponding to Corollary~\ref{cor:single_sample_consistency}. We report Recall@$3$ and the empirical exact recovery rate for each setting.

\textbf{Metrics.} In addition to Recall@$k$, we report the \emph{exact recovery rate} to empirically assess the asymptotic exact-recovery guarantees established in Theorem~\ref{the:consistency} and Corollary~\ref{cor:single_sample_consistency}. Specifically, we define 
\[
\operatorname{ExactRecovery} := \frac{1}{N} \sum_{i=1}^{N} \mathbb{I}\!\left(\widehat{\mathcal{R}}_i^{(\#\mathcal{R}_i)} = \mathcal{R}_i\right),
\]
where $\mathbb{I}(\cdot)$ is the indicator function. This metric measures the empirical proportion of trials in which the top-$\#\mathcal{R}$ ranked variables coincide exactly with the true root-cause set $\mathcal{R}_i$ (\ie, $\mathbb{P}(\widehat{\mathcal{R}} = \mathcal{R})$).

\begin{figure}[t]
    \centering
    \subfloat[Recall@$3$]{%
        \includegraphics[width=0.8\linewidth, trim={0 0.57cm 0 0}, clip]{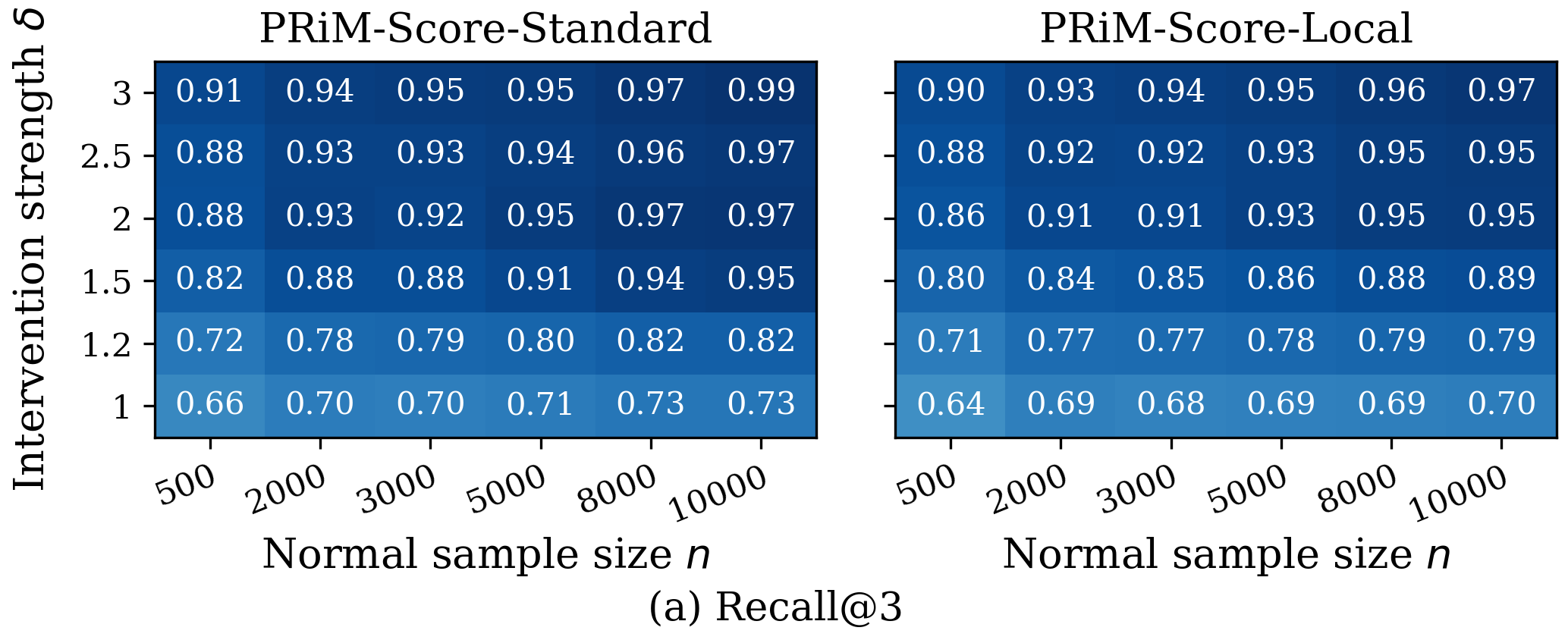}%
        \label{fig:heatmap_ndelta_mean}%
    }\\
    \vspace{1em}
    \subfloat[Exact recovery probability]{%
        \includegraphics[width=0.8\linewidth, trim={0 0.58cm 0 0}, clip]{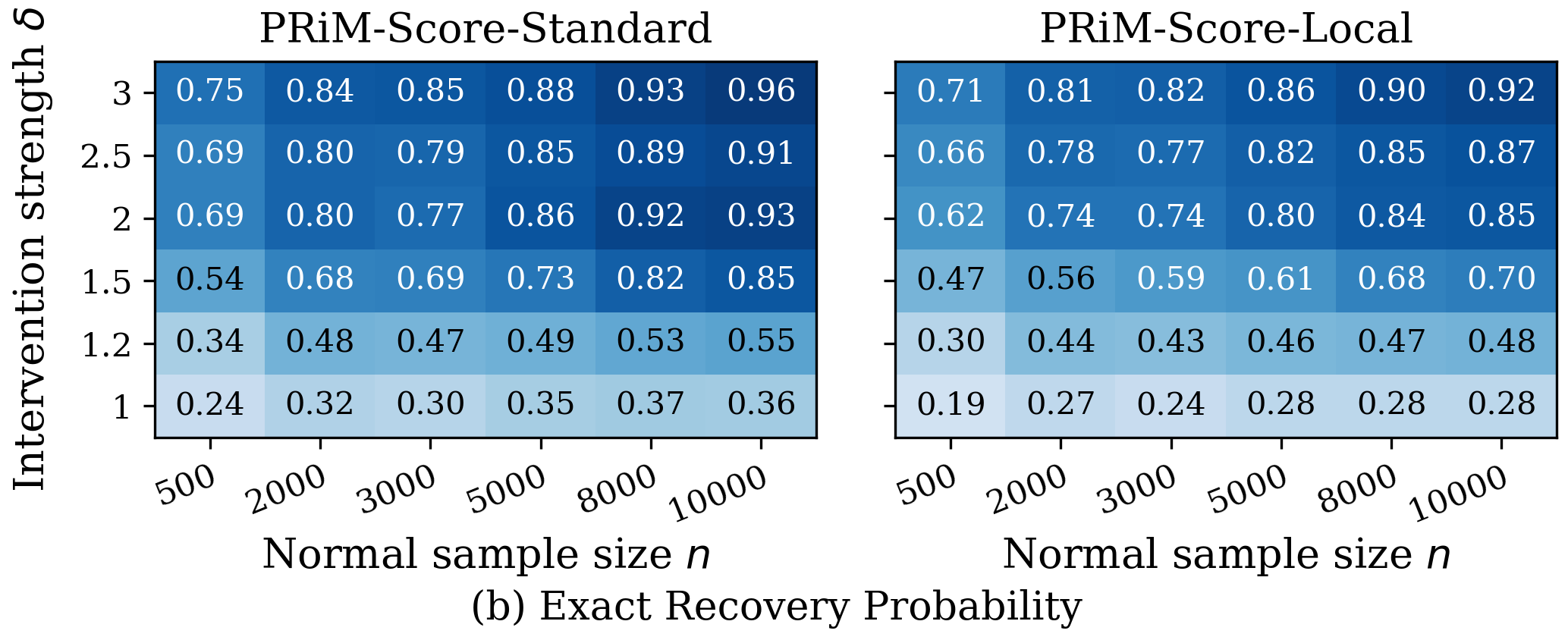}%
        \label{fig:heatmap_ndelta_exact}%
    }
    \caption{Empirical assessment of Corollary~\ref{cor:single_sample_consistency} under linear Gaussian SEMs with fixed $m = 10$: heatmaps of (a)~Recall@$3$ and (b)~exact recovery probability across varying normal sample sizes $n$ and intervention strengths $\delta$ for \texttt{PRiM-Score-Standard} and \texttt{PRiM-Score-Local}.}
    \label{fig:heatmap_ndelta}
\end{figure}

\textbf{Results.} Figures~\ref{fig:heatmap_nm} and~\ref{fig:heatmap_ndelta} show the empirical recovery performance in the two regimes. In the joint $(n,m)$ regime (Figure~\ref{fig:heatmap_nm}), both Recall@$3$ and the exact recovery rate generally improve as the normal and anomalous sample sizes increase. For \texttt{PRiM-Score-Standard}, Recall@$3$ rises from $0.75$ at $(n,m)=(500,10)$ to $0.97$ at $(10000,100)$, while the exact recovery rate rises from $0.40$ to $0.93$. The corresponding values for \texttt{PRiM-Score-Local} increase from $0.70$ to $0.96$ and from $0.31$ to $0.91$, respectively. Increasing $n$ alone yields a smaller improvement when $m=10$: at $n=10000$, the exact recovery rates are $0.49$ and $0.41$ for the two methods. This pattern highlights the contribution of anomalous-sample variability to finite sample recovery. In the joint $(n,\delta)$ regime (Figure~\ref{fig:heatmap_ndelta}), recovery improves as both $n$ and the intervention strength $\delta$ increase. At $(n,\delta)=(10000,3)$, \texttt{PRiM-Score-Standard} attains Recall@$3$ of $0.99$ and an exact recovery rate of $0.96$; \texttt{PRiM-Score-Local} attains $0.97$ and $0.92$, respectively. Across both regimes, the two methods show similar recovery patterns and broadly comparable performance. The observed improvements are consistent with the asymptotic behavior described in Theorem~\ref{the:consistency} and Corollary~\ref{cor:single_sample_consistency}.

\subsubsection{\textbf{Computational Efficiency: Standard vs.\ Local PRiM-Score}}
We compare the ranking accuracy and per-DAG runtime of global MEC enumeration (Algorithm~\ref{alg:prim_standard}) and local parent-set enumeration (Algorithm~\ref{alg:prim_local}) across 50 independent Erd\H{o}s--R\'enyi DAGs, with 10 root-cause sets per DAG. Data are generated from nonlinear Gaussian SEMs with $p=50$, $d=3$, $n=500$, $m=10$, $\delta=1.5$, and $\#\mathcal{R}=3$. The reported runtime includes only the root cause recovery stage, excluding CPDAG estimation, which is common to both methods. 

\begin{figure*}[t]
    \centering
    \includegraphics[width=\linewidth, trim={0 0.3cm 0 0}, clip]{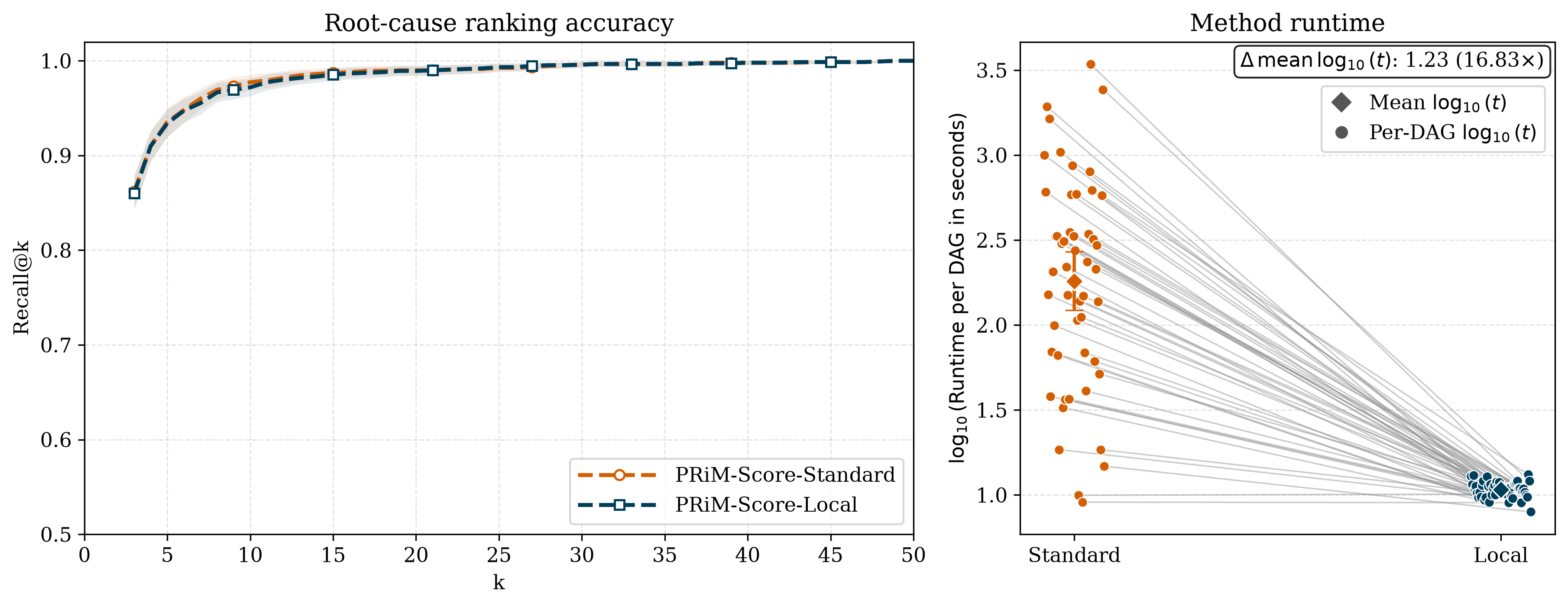}
    \caption{Accuracy and runtime comparison between \texttt{PRiM-Score-Standard} (Algorithm~\ref{alg:prim_standard}) and \texttt{PRiM-Score-Local} (Algorithm~\ref{alg:prim_local}) under nonlinear Gaussian SEMs ($p = 50$, $d = 3$, $n = 500$, $m = 10$, $\delta = 1.5$, $\#\mathcal{R} = 3$) across $50$ independent Erd\H{o}s--R\'enyi DAGs ($10$ root-cause sets per DAG). Left: Recall@$k$ curves with shaded $95\%$ confidence intervals across the $50$ DAGs. Right: per-DAG execution time on a $\log_{10}$ scale ($\log_{10}(t)$ in seconds, excluding the shared CPDAG estimation step); circles represent individual DAGs paired by gray lines, and diamonds with error bars indicate mean $\log_{10}(t)$ with $95\%$ confidence intervals, demonstrating a mean reduction of $1.23$ in $\log_{10}(t)$ (a $16.83\times$ geometric-mean speedup for \texttt{PRiM-Score-Local}).}
    \label{fig:runtime_comparison}
\end{figure*}

\textbf{Results.} As shown in Figure~\ref{fig:runtime_comparison}, \texttt{PRiM-Score-Standard} and \texttt{PRiM-Score-Local} produce nearly identical Recall@$k$ curves with narrow $95\%$ confidence bands across all $k$, confirming that avoiding global DAG enumeration incurs no loss in root-cause identification accuracy. In contrast, their runtimes differ substantially. Since \texttt{PRiM-Score-Standard} enumerates all DAGs 
in the estimated MEC and repeatedly fits nonlinear GP regression models, its per-DAG runtime varies considerably, with $\log_{10}(t)$ ranging from approximately $1.0$ to over $3.5$ (corresponding to roughly $10$ to over 
$3{,}400$ seconds), spanning more than two orders of magnitude. By enumerating only locally valid parent sets once per variable, \texttt{PRiM-Score-Local} maintains a stable runtime of $\log_{10}(t)\approx 1.0$ (approximately $10$ seconds) across all $50$ DAGs, achieving a mean reduction of $1.23$ in $\log_{10}(t)$, corresponding to a $16.83\times$ geometric-mean speedup over \texttt{PRiM-Score-Standard}.

\subsection{Application to Real-World Datasets}\label{sec_real_data}

\begin{figure}[ht]
    \centering
    \includegraphics[
        width=0.7\linewidth,
        trim={0mm 0.6cm 0mm 0mm},
        clip
    ]{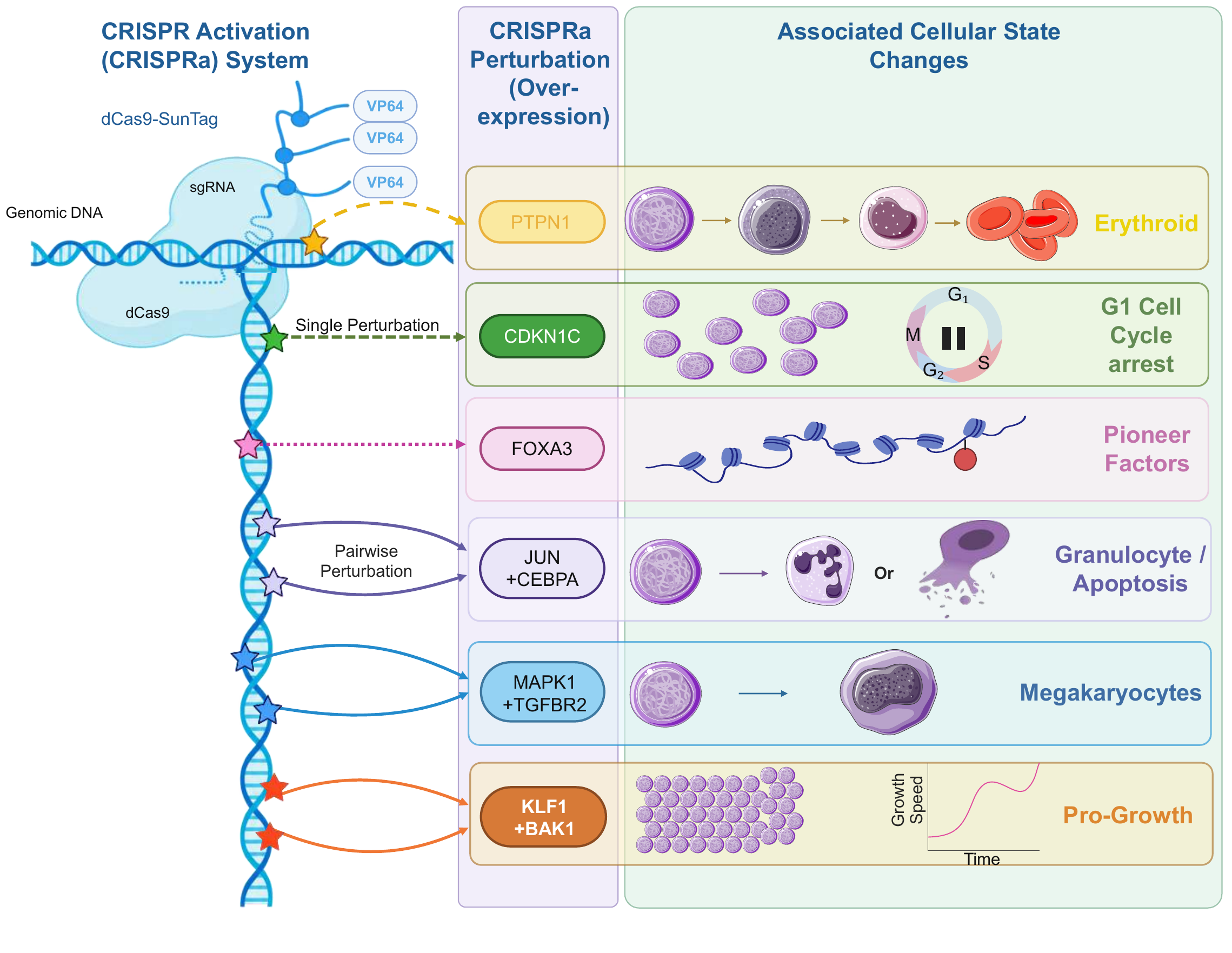}
    \caption{Schematic illustration of the CRISPRa Perturb-seq experiment in K562 cells. CRISPRa enables the overexpression of individual genes or gene pairs, which can induce distinct transcriptional responses and associated cellular states. Representative perturbations are shown for six gene programs: erythroid, G1 cell-cycle arrest, pioneer factors, granulocyte/apoptosis, megakaryocyte, and pro-growth. The schematic is based on the experimental findings of \cite{norman2019exploring} and the gene program annotations used in \cite{weinberger2023isolating}.
}
\label{fig:crispr_scheme}
\end{figure}

\begin{table}[t]
\centering
\caption{Ranked root-cause analysis results for single- and double-gene perturbations in the Perturb-seq dataset.}
\label{tab:perturb_combined_braces}
\footnotesize
\setlength{\tabcolsep}{3pt}
\renewcommand{\arraystretch}{1.15}

\resizebox{\textwidth}{!}{%
\begin{tabular}{@{}lcccc @{\hspace{1.2em}} lcccc@{}}
\toprule
\multicolumn{5}{c}{\textbf{(a) Single-Gene Perturbations}} & \multicolumn{5}{c}{\textbf{(b) Double-Gene Perturbations}} \\
\cmidrule(r{1.2em}){1-5} \cmidrule(l){6-10}
\textbf{Perturbation} & \textbf{PRiM (ours)} & \textbf{RC} & \textbf{Score-Ord} & \textbf{Sq-Z} & 
\textbf{Perturbation} & \textbf{PRiM (ours)} & \textbf{RC} & \textbf{Score-Ord} & \textbf{Sq-Z} \\
\midrule
\textit{CDKN1C} & \textbf{1}  & \textbf{1} & \underline{2} & \textbf{1} & \textit{UBASH3B, PTPN9} & \textbf{\{1, 2\}} & \underline{\{2, 3\}} & \{11, 8\} & \{3, 4\} \\
\textit{ETS2}   & \textbf{1}  & \textbf{1} & \underline{3} & \textbf{1} & \textit{FOXA3, HOXB9}   & \textbf{\{2, 3\}} & \underline{\{4, 2\}} & \{9, 1\} & \textbf{\{2, 3\}} \\
\textit{FOXA3}  & \textbf{1}  & \textbf{1} & \underline{2} & \textbf{1} & \textit{CNN1, UBASH3B}  & \textbf{\{1, 8\}} & \underline{\{1, 9\}} & \{3, 17\} & \underline{\{1, 9\}} \\
\textit{HOXC13} & \textbf{1}  & \textbf{1} & \underline{4} & \textbf{1} & \textit{POU3F2, FOXL2}  & \textbf{\{1, 9\}} & \{1, 37\} & \underline{\{1, 14\}} & \{1, 37\} \\
\textit{KLF1}   & \textbf{3}  & 5 & \textbf{3} & \underline{4} & \textit{FOXA3, FOXL2}   & \textbf{\{4, 25\}} & \{3, 95\} & \underline{\{37, 48\}} & \{6, 95\} \\
\textit{CEBPB}  & \textbf{40} & 70 & \underline{47} & 70 & \textit{UBASH3B, SAMD1} & \textbf{\{3, 42\}} & \{1, 314\} & \underline{\{10, 47\}} & \{5, 314\} \\
\textit{SPI1}   & \underline{9} & 13 & \textbf{5} & 10 & \textit{CEBPA, JUN}   & \textbf{\{9, 122\}} & \underline{\{3, 191\}} & \{16, 345\} & \{8, 191\} \\
\textit{CEBPA}  & 9 & \textbf{2} & 20 & \underline{8} & \textit{BAK1, KLF1}     & \underline{\{3, 4\}} & \{7, 3\} & \textbf{\{5, 1\}} & \{5, 3\} \\
 & & & & & \textit{CEBPA, KLF1}    & \underline{\{5, 123\}} & \{2, 409\} & \textbf{\{13, 91\}} & \{7, 409\} \\
 & & & & & \textit{CEBPA, CEBPB}   & \{9, 689\} & \underline{\{8, 655\}} & \textbf{\{31, 468\}} & \{12, 655\} \\
\midrule
\textbf{Median Rank} & \underline{2.0} & \textbf{1.5} & 3.5 & 2.5 & \textbf{Median Sum Rank} & \textbf{19.5} & 68.0 & \underline{38.5} & 69.5 \\
\textbf{Mean Rank}   & \textbf{8.1} & 11.8 & \underline{10.8} & 12.0 & \textbf{Mean Sum Rank} & \textbf{106.5} & 175.0 & \underline{117.6} & 177.0 \\
\bottomrule
\end{tabular}%
}

\vspace{4pt}
\begin{minipage}{\textwidth}
\footnotesize
\textit{Note:} Entries denote the rank of the true perturbed gene(s) (reported in the listed order for double perturbations), with smaller values indicating better performance. Best results in each row are shown in \textbf{bold} (evaluated by the sum of the two ranks for double perturbations), and the second-smallest distinct values are \underline{underlined}. Ties are highlighted equally. Abbreviations: PRiM (ours), PRiM-Score; RC, RC-Score; Score-Ord, Score-Ordering; Sq-Z, Squared-Z-Score.
\end{minipage}
\end{table}

We further evaluate the proposed method on real-world gene-expression data. Specifically, we analyze the single-cell Perturb-seq dataset introduced in Section~\ref{sec:introduction}, originally generated by Norman et al. (2019)~\cite{norman2019exploring}. The original study aimed to investigate genetic interactions and understand how individual genes and their combinations influence cellular states and transcriptional responses. To this end, CRISPR activation (CRISPRa) was used to induce the overexpression of individual genes or pairs of genes in K562 cells, and Perturb-seq was employed to measure the resulting transcriptional responses at single-cell resolution. These genetic perturbations can induce widespread changes in gene expression, leading to distinct cellular transcriptional programs, including erythroid, G1 cell-cycle arrest, pioneer-factor-associated, granulocyte/apoptosis, megakaryocyte-associated, and pro-growth programs, as illustrated in Fig.~\ref{fig:crispr_scheme}. Importantly, the identities of the perturbed genes are known, providing reference targets for evaluating whether root cause analysis methods can distinguish directly perturbed genes from downstream transcriptional changes. 

We use the labeled Perturb-seq dataset provided by Weinberger et al. (2023)~\cite{weinberger2023isolating}.\footnote{The combinatorial Perturb-seq dataset is available at \url{https://doi.org/10.6084/m9.figshare.24688110}. This dataset contains labeled cells and was preprocessed following \cite{weinberger2023isolating}.}
Our dataset comprises 7,275 control cells and 1,185 genes, each expressed in at least 5\% of the control cells. 
Motivated by the empirical effectiveness of linear models in characterizing transcriptional responses to genetic perturbations~\cite{norman2019exploring,lotfollahi2023predicting,ahlmann2025deep}, we employ linear regression to estimate the conditional mean functions required by \texttt{PRiM-score} (Algorithm \ref{alg:prim_local}), where the underlying CPDAG is estimated from the control cells via XGES~\cite{nazaret2024extremely} and the conditional mean functions via OLS. 
We consider 18 perturbation types, including 8 single-gene and 10 double-gene perturbations, with the number of perturbed cells ranging from 49 to 1,629 across different perturbation types. 
Following \cite{weinberger2023isolating}, we focus on perturbations associated with known gene program labels provided by the original authors.

\textbf{Results.} Table~\ref{tab:perturb_combined_braces} reports the ranks of the true perturbed genes obtained by \texttt{PRiM-score}, \texttt{RC-Score}, \texttt{Score-Ordering}, and \texttt{Squared-Z-Score} for single- and double-gene perturbations. For single-gene perturbations, \texttt{PRiM-score} achieves the best performance in six of the eight cases, with the remaining two genes, SPI1 and CEBPA, also ranked among the top 10. It also achieves the lowest mean rank, while \texttt{RC-Score} obtains the lowest median rank. For double-gene perturbations, \texttt{PRiM-score} achieves the best performance in seven of the ten cases and the second-best performance in two others. It also achieves the lowest median and mean sum ranks, followed by \texttt{Score-Ordering}. Notably, while the three competing methods, which primarily rely on marginal information or single root-cause identification, often rank one perturbed gene highly but fail to identify the other, \texttt{PRiM-score} more effectively identifies both genes. Overall, these results demonstrate the effectiveness of \texttt{PRiM-score} in root cause identification, particularly in settings involving multiple simultaneous perturbations.

\section{Conclusions}
\label{sec:conclusions}
\vspace{-1mm}
In this paper, we investigated the problem of identifying multiple root causes from observational data and a small number of anomalous samples under nonlinear structural equation models with additive mean-shift interventions. To distinguish direct interventions from downstream propagated effects, we proposed the Parent-based Residual Mean-shift (PRiM) score, which measures the standardized shift in structural residual means after adjusting for candidate parent variables. On the theoretical side, we proved that the multiple root-cause set is uniquely identifiable when the causal graph is known, and remains uniquely identifiable within the Markov equivalence class under a mild non-absorption condition when the causal graph is unknown. Moreover, we established a local characterization of the root-cause set based on locally valid candidate parent sets, avoiding the need to enumerate all DAGs in the equivalence class.

Building on these theoretical results, we developed two practical algorithms---the standard PRiM-score algorithm and the computationally efficient local PRiM-score algorithm---and proved their asymptotic consistency both when the observational and interventional sample sizes grow under fixed interventions and when the number of anomalous samples is fixed (including the single-sample case) under diverging root-cause signals. Extensive experiments on linear and nonlinear synthetic datasets, as well as real-world Perturb-seq datasets, demonstrated the effectiveness and robustness of our framework compared with existing baselines.

Several directions remain open for future work. First, our current framework assumes causal sufficiency (no latent confounders) and acyclicity. Extending the PRiM-score theory to settings with latent confounders or cyclic causal graphs is a promising direction. Second, generalizing our identifiability results beyond additive mean-shift interventions to broader forms of mechanism changes, including variance shifts and more general distributional interventions, warrants further investigation. Finally, developing principled data-driven procedures to automatically determine the number of root causes $k$ would further enhance the practical applicability of the proposed algorithms.

\bibliographystyle{plainnat}
\bibliography{reference.bib}

@article{li2025root,
  title={Root cause discovery via permutations and Cholesky decomposition},
  author={Li, Jinzhou and Chu, Benjamin B and Scheller, Ines F and Gagneur, Julien and Maathuis, Marloes H},
  journal={Journal of the Royal Statistical Society Series B: Statistical Methodology},
  pages={qkaf066},
  year={2025},
  publisher={Oxford University Press UK}
}

@book{spirtes2000causation,
	title={Causation, Prediction, and Search},
	author={Spirtes, Peter and Glymour, Clark and Scheines, Richard},
	year={2000},
	publisher={MIT press}
}

@book{pearl2009causality,
  title={Causality: Models, Reasoning, and Inference},
  author={ Pearl, Judea},
  edition={2nd},
  publisher={Cambridge University Press},
address={New York},
  year={2009}
}

@inproceedings{budhathoki2022causal,
  title={Causal structure-based root cause analysis of outliers},
  author={Budhathoki, Kailash and Minorics, Lenon and Bl{\"o}baum, Patrick and Janzing, Dominik},
  booktitle={International conference on machine learning},
  pages={2357--2369},
  year={2022},
  organization={PMLR}
}

@inproceedings{orchard2024root,
  title={Root Cause Analysis of Outliers with Missing Structural Knowledge},
  author={Orchard, William Roy and Okati, Nastaran and Mejia, Sergio Hernan Garrido and Bl{\"o}baum, Patrick and Janzing, Dominik},
  booktitle={The Thirty-ninth Annual Conference on Neural Information Processing Systems},
  year={2025}
}

@article{shimizu2006linear,
  title={A linear non-Gaussian acyclic model for causal discovery.},
  author={Shimizu, Shohei and Hoyer, Patrik O and Hyv{\"a}rinen, Aapo and Kerminen, Antti and Jordan, Michael},
  journal={Journal of Machine Learning Research},
  volume={7},
  number={10},
  year={2006}
}

@article{peters2014identifiability,
  title={Identifiability of Gaussian structural equation models with equal error variances},
  author={Peters, Jonas and B{\"u}hlmann, Peter},
  journal={Biometrika},
  volume={101},
  number={1},
  pages={219--228},
  year={2014},
  publisher={Oxford University Press}
}

@article{erd6s1960evolution,
  title={On the evolution of random graphs},
  author={Erd{\H{o}}s, Paul and R{\'e}nyi, Alfr{\'e}d},
  journal={Publications of the Mathematical Institute of the Hungarian Academy of Sciences},
  volume={5},
  pages={17--61},
  year={1960},
  publisher={Citeseer}
}

@article{strobl2024counterfactual,
  title={Counterfactual formulation of patient-specific root causes of disease},
  author={Strobl, Eric V},
  journal={Journal of Biomedical Informatics},
  volume={150},
  pages={104585},
  year={2024},
  publisher={Elsevier}
}

@article{strobl2023identifying,
  title={Identifying patient-specific root causes with the heteroscedastic noise model},
  author={Strobl, Eric V and Lasko, Thomas A},
  journal={Journal of Computational Science},
  volume={72},
  pages={102099},
  year={2023},
  publisher={Elsevier}
}

@article{susto2017anomaly,
  title={Anomaly detection approaches for semiconductor manufacturing},
  author={Susto, Gian Antonio and Terzi, Matteo and Beghi, Alessandro},
  journal={Procedia Manufacturing},
  volume={11},
  pages={2018--2024},
  year={2017},
  publisher={Elsevier}
}

@article{ikram2022root,
  title={Root cause analysis of failures in microservices through causal discovery},
  author={Ikram, Azam and Chakraborty, Sarthak and Mitra, Subrata and Saini, Shiv and Bagchi, Saurabh and Kocaoglu, Murat},
  journal={Advances in Neural Information Processing Systems},
  volume={35},
  pages={31158--31170},
  year={2022}
}

@article{mehling2026enabling,
  title={Enabling Joint Benchmarking of Automated Root Cause Analysis and Causal Discovery in Manufacturing Using the causRCA Dataset},
  author={Mehling, Carl Willy and Pieper, Sven and L{\"u}ke, Tobias and D{\"o}belt, Julius and Ihlenfeldt, Steffen},
  journal={Procedia CIRP},
  volume={139},
  pages={114--120},
  year={2026},
  publisher={Elsevier}
}

@inproceedings{budhathoki2021did,
  title={Why did the distribution change?},
  author={Budhathoki, Kailash and Janzing, Dominik and Bloebaum, Patrick and Ng, Hoiyi},
  booktitle={International Conference on Artificial Intelligence and Statistics},
  pages={1666--1674},
  year={2021},
  organization={PMLR}
}

@inproceedings{li2022causal,
  title={Causal inference-based root cause analysis for online service systems with intervention recognition},
  author={Li, Mingjie and Li, Zeyan and Yin, Kanglin and Nie, Xiaohui and Zhang, Wenchi and Sui, Kaixin and Pei, Dan},
  booktitle={Proceedings of the 28th ACM SIGKDD conference on knowledge discovery and data mining},
  pages={3230--3240},
  year={2022}
}

@article{varici2021scalable,
  title={Scalable intervention target estimation in linear models},
  author={Varici, Burak and Shanmugam, Karthikeyan and Sattigeri, Prasanna and Tajer, Ali},
  journal={Advances in Neural Information Processing Systems},
  volume={34},
  pages={1494--1505},
  year={2021}
}

@article{norman2019exploring,
  title={Exploring genetic interaction manifolds constructed from rich single-cell phenotypes},
  author={Norman, Thomas M and Horlbeck, Max A and Replogle, Joseph M and Ge, Alex Y and Xu, Albert and Jost, Marco and Gilbert, Luke A and Weissman, Jonathan S},
  journal={Science},
  volume={365},
  number={6455},
  pages={786--793},
  year={2019},
  publisher={American Association for the Advancement of Science}
}

@article{weinberger2023isolating,
  title={Isolating salient variations of interest in single-cell data with contrastiveVI},
  author={Weinberger, Ethan and Lin, Chris and Lee, Su-In},
  journal={Nature methods},
  volume={20},
  number={9},
  pages={1336--1345},
  year={2023},
  publisher={Nature Publishing Group US New York}
}

@article{vogelstein2013cancer,
  title={Cancer genome landscapes},
  author={Vogelstein, Bert and Papadopoulos, Nickolas and Velculescu, Victor E and Zhou, Shibin and Diaz Jr, Luis A and Kinzler, Kenneth W},
  journal={science},
  volume={339},
  number={6127},
  pages={1546--1558},
  year={2013},
  publisher={American Association for the Advancement of Science}
}

@article{fearon1990genetic,
  title={A genetic model for colorectal tumorigenesis},
  author={Fearon, Eric R and Vogelstein, Bert},
  journal={cell},
  volume={61},
  number={5},
  pages={759--767},
  year={1990},
  publisher={Elsevier}
}

@article{jungwirth2022mutational,
  title={Mutational analysis of driver genes defines the colorectal adenoma: in situ carcinoma transition},
  author={Jungwirth, Jiri and Urbanova, Marketa and Boot, Arnoud and Hosek, Petr and Bendova, Petra and Siskova, Anna and Svec, Jiri and Kment, Milan and Tumova, Daniela and Summerova, Sandra and others},
  journal={Scientific Reports},
  volume={12},
  number={1},
  pages={2570},
  year={2022},
  publisher={Nature Publishing Group UK London}
}

@article{smit2020driver,
  title={Driver mutations of the adenoma-carcinoma sequence govern the intestinal epithelial global translational capacity},
  author={Smit, Wouter Laurentius and Spaan, Claudia Nanette and Johannes de Boer, Ruben and Ramesh, Prashanthi and Martins Garcia, T{\^a}nia and Meijer, Bartolomeus Joannes and Vermeulen, Jacqueline Ludovicus Maria and Lezzerini, Marco and MacInnes, Alyson Winfried and Koster, Jan and others},
  journal={Proceedings of the National Academy of Sciences},
  volume={117},
  number={41},
  pages={25560--25570},
  year={2020},
  publisher={National Academy of Sciences}
}

@article{chickering2002optimal,
  title={Optimal structure identification with greedy search},
  author={Chickering, David Maxwell},
  journal={Journal of machine learning research},
  volume={3},
  number={Nov},
  pages={507--554},
  year={2002}
}

@inproceedings{nazaret2024extremely,
  title={Extremely greedy equivalence search},
  author={Nazaret, Achille and Blei, David},
  booktitle={Proceedings of the Fortieth Conference on Uncertainty in Artificial Intelligence},
  pages={2716--2745},
  year={2024}
}

@book{peters2017elements,
  title={Elements of causal inference: foundations and learning algorithms},
  author={Peters, Jonas and Janzing, Dominik and Sch{\"o}lkopf, Bernhard},
  year={2017},
  publisher={The MIT Press}
}

@inproceedings{liu2021microhecl,
  title={Microhecl: High-efficient root cause localization in large-scale microservice systems},
  author={Liu, Dewei and He, Chuan and Peng, Xin and Lin, Fan and Zhang, Chenxi and Gong, Shengfang and Li, Ziang and Ou, Jiayu and Wu, Zheshun},
  booktitle={2021 IEEE/ACM 43rd International Conference on Software Engineering: Software Engineering in Practice (ICSE-SEIP)},
  pages={338--347},
  year={2021},
  organization={IEEE}
}

@inproceedings{ikram2025root,
  title={Root cause analysis of failures from partial causal structures},
  author={Ikram, Azam and Lee, Kenneth and Agarwal, Shubham and Saini, Shiv Kumar and Bagchi, Saurabh and Kocaoglu, Murat},
  booktitle={The 41st Conference on Uncertainty in Artificial Intelligence},
  year={2025}
}

@inproceedings{lin2024root,
  title={Root cause analysis in microservice using neural granger causal discovery},
  author={Lin, Cheng-Ming and Chang, Ching and Wang, Wei-Yao and Wang, Kuang-Da and Peng, Wen-Chih},
  booktitle={Proceedings of the AAAI Conference on Artificial Intelligence},
  volume={38},
  number={1},
  pages={206--213},
  year={2024}
}

@article{maathuis2009estimating,
  title     = {Estimating high-dimensional intervention effects from observational data},
  author    = {Maathuis, Marloes H. and Kalisch, Markus and B{\"u}hlmann, Peter},
  journal   = {The Annals of Statistics},
  volume    = {37},
  number    = {6A},
  pages     = {3133--3164},
  year      = {2009},
  doi       = {10.1214/09-AOS685}
}

@article{peters2014causal,
  title   = {Causal Discovery with Continuous Additive Noise Models},
  author  = {Peters, Jonas and Mooij, Joris M. and Janzing, Dominik and Sch{\"o}lkopf, Bernhard},
  journal = {Journal of Machine Learning Research},
  year    = {2014},
  url     = {https://jmlr.org/papers/v15/peters14a.html}
}

@inproceedings{zhang2009identifiability,
  title     = {On the Identifiability of the Post-Nonlinear Causal Model},
  author    = {Zhang, Kun and Hyv{\"a}rinen, Aapo},
  booktitle = {Proceedings of the Twenty-Fifth Conference on Uncertainty in Artificial Intelligence},
  year      = {2009},
  url       = {https://arxiv.org/abs/1205.2599}
}

@article{kellogg2017our,
  title={Our current approach to root cause analysis: is it contributing to our failure to improve patient safety?},
  author={Kellogg, Kathryn M and Hettinger, Zach and Shah, Manish and Wears, Robert L and Sellers, Craig R and Squires, Melissa and Fairbanks, Rollin J},
  journal={BMJ quality \& safety},
  volume={26},
  number={5},
  pages={381--387},
  year={2017},
  publisher={BMJ Publishing Group Ltd}
}

@article{latino2015effectiveness,
  title={How is the effectiveness of root cause analysis measured in healthcare?},
  author={Latino, Robert J},
  journal={Journal of Healthcare Risk Management},
  volume={35},
  number={2},
  pages={21--30},
  year={2015},
  publisher={Wiley Online Library}
}

@article{whitney2013root,
  title={The root cause of failure in complex IT projects: Complexity itself},
  author={Whitney, Kaitlynn M and Daniels, Charles B},
  journal={Procedia Computer Science},
  volume={20},
  pages={325--330},
  year={2013},
  publisher={Elsevier}
}

@inproceedings{drasar2019operations,
  title={IT Operations Analytics: Root Cause Analysis via Complex Event Processing},
  author={Drasar, Martin and Jirsik, Tomas},
  booktitle={2019 IFIP/IEEE Symposium on Integrated Network and Service Management (IM)},
  pages={741--742},
  year={2019},
  organization={IEEE}
}

@inproceedings{nagalapatti2025robust,
  title={Robust root cause diagnosis using in-distribution interventions},
  author={Nagalapatti, Lokesh and Srivastava, Ashutosh and Sarawagi, Sunita and Sharma, Amit},
  booktitle={International Conference on Learning Representations},
  volume={2025},
  pages={25738--25765},
  year={2025}
}

@inproceedings{luo2014correlating,
  title={Correlating events with time series for incident diagnosis},
  author={Luo, Chen and Lou, Jian-Guang and Lin, Qingwei and Fu, Qiang and Ding, Rui and Zhang, Dongmei and Wang, Zhe},
  booktitle={Proceedings of the 20th ACM SIGKDD international conference on Knowledge discovery and data mining},
  pages={1583--1592},
  year={2014}
}

@inproceedings{assaad2023root,
  title={Root cause identification for collective anomalies in time series given an acyclic summary causal graph with loops},
  author={Assaad, Charles K and Ez-Zejjari, Imad and Zan, Lei},
  booktitle={International conference on artificial intelligence and statistics},
  pages={8395--8404},
  year={2023},
  organization={PMLR}
}

@inproceedings{nguyen2024root,
  title={Root cause explanation of outliers under noisy mechanisms},
  author={Nguyen, Phuoc and Tran, Truyen and Gupta, Sunil and Nguyen, Thin and Venkatesh, Svetha},
  booktitle={Proceedings of the AAAI conference on artificial intelligence},
  volume={38},
  number={18},
  pages={20508--20515},
  year={2024}
}

@inproceedings{schkoda2026root,
  title={Root cause analysis of outliers in unknown cyclic graphs},
  author={Schkoda, Daniela and Janzing, Dominik},
  booktitle={The 29th International Conference on Artificial Intelligence and Statistics},
  year={2026}
}

@article{xin2023causalrca,
  title={Causalrca: Causal inference based precise fine-grained root cause localization for microservice applications},
  author={Xin, Ruyue and Chen, Peng and Zhao, Zhiming},
  journal={Journal of Systems and Software},
  volume={203},
  pages={111724},
  year={2023},
  publisher={Elsevier}
}

@inproceedings{wang2020root,
  title={Root-cause metric location for microservice systems via log anomaly detection},
  author={Wang, Lingzhi and Zhao, Nengwen and Chen, Junjie and Li, Pinnong and Zhang, Wenchi and Sui, Kaixin},
  booktitle={2020 IEEE international conference on web services (ICWS)},
  pages={142--150},
  year={2020},
  organization={IEEE}
}

@inproceedings{zeng2014mining,
  title={Mining temporal lag from fluctuating events for correlation and root cause analysis},
  author={Zeng, Chunqiu and Tang, Liang and Li, Tao and Shwartz, Larisa and Grabarnik, Genady Ya},
  booktitle={10th International Conference on Network and Service Management (CNSM) and Workshop},
  pages={19--27},
  year={2014},
  organization={IEEE}
}

@inproceedings{lee2026root,
  title={Root Cause Analysis of Failures in Microservices via Bayesian Root Cause Discovery},
  author={Lee, Kenneth and Zhou, Zihan and Kocaoglu, Murat},
  booktitle={Forty-third International Conference on Machine Learning},
  year={2026}
}

@inproceedings{laurentino2025probabilities,
  title={Probabilities of Causation and Root Cause Analysis with Quasi-Markovian Models},
  author={Laurentino, Eduardo Rocha and Cozman, Fabio Gagliardi and Mau{\'a}, Denis Deratani and Lawand, Daniel Angelo Esteves and Coelho, Davi Goncalves Bezerra and Marques, Lucas Martins},
  booktitle={Brazilian Conference on Intelligent Systems},
  pages={362--376},
  year={2025},
  organization={Springer}
}

@article{lin2026stablerca,
  title={StableRCA: Robust Graph-Agnostic Mechanism-Level Root Cause Analysis},
  author={Lin, Xiaoyu and Tagliapietra, Nicholas and Li, Kehan and Halilaj, Lavdim and Luettin, Juergen},
  journal={arXiv preprint arXiv:2606.05636},
  year={2026}
}

@inproceedings{ebtekar2025toward,
  title={Toward Universal Laws of Outlier Propagation},
  author={Ebtekar, Aram and Wang, Yuhao and Janzing, Dominik},
  booktitle={Proceedings of the Forty-first Conference on Uncertainty in Artificial Intelligence},
  pages={1167--1183},
  year={2025}
}

@inproceedings{quintas2024multiply,
  title={Multiply-Robust Causal Change Attribution},
  author={Quintas-Martinez, Victor and Bahadori, Mohammad Taha and Santiago, Eduardo and Mu, Jeff and Heckerman, David},
  booktitle={Proceedings of the 41st International Conference on Machine Learning},
  pages={41821--41840},
  year={2024},
  volume={235},
  series={Proceedings of Machine Learning Research},
  publisher={PMLR},
  url={https://proceedings.mlr.press/v235/quintas-martinez24a.html}
}

@inproceedings{han2025root,
  title={Root cause analysis of anomalies in multivariate time series through granger causal discovery},
  author={Han, Xiao and Absar, Saima and Zhang, Lu and Yuan, Shuhan},
  booktitle={International Conference on Learning Representations},
  volume={2025},
  pages={45137--45153},
  year={2025}
}

@inproceedings{zheng2020learning,
  title={Learning sparse nonparametric dags},
  author={Zheng, Xun and Dan, Chen and Aragam, Bryon and Ravikumar, Pradeep and Xing, Eric},
  booktitle={International conference on artificial intelligence and statistics},
  pages={3414--3425},
  year={2020},
  organization={Pmlr}
}

@article{ahlmann2025deep,
  title={Deep-learning-based gene perturbation effect prediction does not yet outperform simple linear baselines},
  author={Ahlmann-Eltze, Constantin and Huber, Wolfgang and Anders, Simon},
  journal={Nature Methods},
  volume={22},
  number={8},
  pages={1657--1661},
  year={2025},
  publisher={Nature Publishing Group US, New York}
}

@article{lotfollahi2023predicting,
  title={Predicting cellular responses to complex perturbations in high-throughput screens},
  author={Lotfollahi, Mohammad and Klimovskaia Susmelj, Anna and De Donno, Carlo and Hetzel, Leon and Ji, Yuge and Ibarra, Ignacio L and Srivatsan, Sanjay R and Naghipourfar, Mohsen and Daza, Riza M and Martin, Beth and others},
  journal={Molecular systems biology},
  volume={19},
  number={6},
  pages={MSB202211517},
  year={2023},
  publisher={Springer}
}

@article{seeger2004gaussian, 
  title={Gaussian processes for machine learning},
  author={Seeger, Matthias},
  journal={International journal of neural systems},
  volume={14},
  number={02},
  pages={69--106},
  year={2004},
  publisher={World Scientific}
}

@article{vaart2008rates,
  title={Rates of contraction of posterior distributions based on {G}aussian process priors},
  author={van der Vaart, Aad W. and van Zanten, J. Harry},
  journal={The Annals of Statistics},
  volume={36},
  number={3},
  pages={1435--1463},
  year={2008}
}

@article{kalisch2007estimating,
  title={Estimating high-dimensional directed acyclic graphs with the PC-algorithm.},
  author={Kalisch, Markus and B{\"u}hlman, Peter},
  journal={Journal of Machine Learning Research},
  volume={8},
  number={3},
  year={2007}
}

@book{williams2006gaussian,
  title={Gaussian processes for machine learning},
  author={Williams, Christopher KI and Rasmussen, Carl Edward},
  volume={2},
  number={3},
  year={2006},
  publisher={MIT press, Cambridge, MA}
}

@article{zhuo2026abigx,
  title={ABIGX: A unified framework for eXplainable fault detection and classification},
  author={Zhuo, Yue and Qian, Jinchuan and Zheng, Junhua and Jiang, Xiaoyu and Song, Zhihuan and Chen, Duxin and Yu, Wenwu and Ge, Zhiqiang},
  journal={IEEE Transactions on Pattern Analysis and Machine Intelligence},
  year={2026},
  publisher={IEEE}
}

@article{li2026mechanisms,
  title={Mechanisms under Shifts: Interpretable Clustering with Self-Improving Heterogeneous Causal Graphs},
  author={Li, Wenrui and Zhang, Qinghao and Wang, Xiaowo},
  journal={IEEE Transactions on Pattern Analysis and Machine Intelligence},
  year={2026},
  publisher={IEEE}
}

@article{jiang2023partial,
  title={Partial cross mapping based on sparse variable selection for direct fault root cause diagnosis for industrial processes},
  author={Jiang, Qingchao and Jiang, Jiashi and Wang, Wenjing and Pan, Chunjian and Zhong, Weimin},
  journal={IEEE Transactions on Neural Networks and Learning Systems},
  volume={35},
  number={5},
  pages={6218--6230},
  year={2023},
  publisher={IEEE}
}

@article{liu2025semi,
  title={Semi-heterogeneous graph-perception network with gradient-weighted class activation mapping for class-incremental industrial fault recognition and root cause diagnosis},
  author={Liu, Jinping and Chen, Sheng and Cai, Meiling and Shao, Haidong and Gui, Weihua},
  journal={IEEE Transactions on Neural Networks and Learning Systems},
  volume={36},
  number={9},
  pages={16825--16839},
  year={2025},
  publisher={IEEE}
}

@article{huang2025opdiag,
  title={OpDiag: unveiling database performance anomalies through query operator attribution},
  author={Huang, Shiyue and Wang, Ziwei and Wu, Yinjun and Tu, Yaofeng and Wang, Jiankai and Cui, Bin},
  journal={IEEE Transactions on Knowledge and Data Engineering},
  volume={37},
  number={6},
  pages={3613--3626},
  year={2025},
  publisher={IEEE}
}

@article{reisach2021beware,
  title={Beware of the simulated dag! causal discovery benchmarks may be easy to game},
  author={Reisach, Alexander and Seiler, Christof and Weichwald, Sebastian},
  journal={Advances in Neural Information Processing Systems},
  volume={34},
  pages={27772--27784},
  year={2021}
}

@article{strobl2019approximate,
  title={Approximate kernel-based conditional independence tests for fast non-parametric causal discovery},
  author={Strobl, Eric V and Zhang, Kun and Visweswaran, Shyam},
  journal={Journal of Causal Inference},
  volume={7},
  number={1},
  pages={20180017},
  year={2019},
  publisher={De Gruyter}
}

\clearpage
\appendix

\crefalias{section}{appendix}
\crefalias{subsection}{appendix}
\crefalias{subsubsection}{appendix}

\section*{Appendix Contents}
\addcontentsline{toc}{section}{Appendix Contents}
\startcontents[appendix]
\printcontents[appendix]{}{1}{}

\clearpage
\section{More Details of Notations and Definitions}
\label{Appendix:definitions}

\begin{table}[ht]
    \centering
    \caption{List of main symbols used in this paper.}
    \label{table:list-symbols}
    \scriptsize
    \renewcommand{\arraystretch}{1.1}
    \setlength{\tabcolsep}{3pt}

    \begin{tabularx}{\columnwidth}{@{}p{0.28\columnwidth}X@{}}
        \toprule
        \textbf{Symbol} & \textbf{Description} \\
        \midrule

        $[p]$ 
        & The index set $\{1,\ldots,p\}$ \\

        $p$, $k$, $N$ 
        & The numbers of variables, root causes, and 
        experimental trials, respectively \\

        $n$, $m$ 
        & The numbers of observational (normal) and 
        interventional (abnormal) samples, respectively \\

        $\mathcal{D}_N$, $\mathcal{D}_A$ 
        & The observational and interventional datasets, 
        respectively \\

        $\{X_1,\ldots,X_p\}$, 
        $\{X_1^I,\ldots,X_p^I\}$ 
        & Variables under the observational and 
        interventional distributions, respectively \\

        $\boldsymbol{\delta}$, 
        $\boldsymbol{\delta}_{\mathcal{R}}$ 
        & The mean-shift intervention vector 
        $(\delta_1,\ldots,\delta_p)^\top$ and its subvector 
        of nonzero entries, respectively \\

        $\mathcal{R}$ 
        & The ground-truth root cause set 
        $\{X_i:\delta_i\neq 0\}$ \\

        $\mathcal{G}^\star$, $\mathcal{G}$, 
        $\mathcal{C}$, $[\mathcal{C}]$ 
        & The ground-truth DAG, a candidate DAG, a completed 
        partially directed acyclic graph (CPDAG), and the 
        Markov equivalence class represented by 
        $\mathcal{C}$, respectively \\

        $\Pa_{\mathcal{G}^\star}(X_i)$ or $\Pa(X_i)$, 
        $\Pa_{\mathcal{G}}(X_i)$ 
        & The true and candidate parent sets of $X_i$ 
        under $\mathcal{G}^\star$ and $\mathcal{G}$, 
        respectively \\

        $\mathit{sib}_i(\mathcal{C})$, 
        $\mathcal{P}_i(\mathcal{C})$ 
        & The set of siblings and the collection of locally 
        valid candidate parent sets of $X_i$ in 
        $\mathcal{C}$, respectively \\

        $\pi_i$ 
        & A candidate parent set of $X_i$ in 
        $\mathcal{P}_i(\mathcal{C})$ \\

        $\omega_i^{\mathcal{G}}(\cdot)$ 
        & The population regression function 
        $\mathbb{E}[X_i\mid\Pa_{\mathcal{G}}(X_i)]$ 
        under the observational distribution \\

        $r_i^{\mathcal{G}}$, $r_i^{I,\mathcal{G}}$ 
        & The observational and interventional structural 
        residuals of $X_i$ under $\mathcal{G}$, respectively \\

        $\operatorname{std}_i^{\mathcal{G}}$, $\operatorname{std}^{\mathcal{G}}$ & The population standard deviation of the observational residual $r_i^{\mathcal{G}}$ and the corresponding standard deviation vector, respectively \\

        $\operatorname{PRiM}_i^{\mathcal{G}}$, 
        $\operatorname{PRiM}^{\mathcal{G}}$ 
        & The PRiM score of $X_i$ and the PRiM score vector 
        under $\mathcal{G}$, respectively \\
        
        $\widehat{\cdot}$ 
        & An estimator or sample analogue of the 
        corresponding population quantity \\

        $M_i(\mathcal{C})$ 
        & The minimum absolute population PRiM score of 
        $X_i$ over $\mathcal{P}_i(\mathcal{C})$ \\

        $\Pi_i(\boldsymbol{\delta}_{\mathcal{R}})$, 
        $S_i(\boldsymbol{\delta}_{\mathcal{R}})$, 
        $A_i^{\mathcal{G}}(\boldsymbol{\delta}_{\mathcal{R}})$ 
        & The propagated structural shift, the total 
        intervention-induced mean shift, and the shift 
        absorbed by the candidate regression under 
        $\mathcal{G}$, respectively, for $X_i$ \\

        $\Delta(\boldsymbol{\delta})$ 
        & The minimum absolute population PRiM score 
        over $\mathcal{R}$ and $[\mathcal{C}]$ \\

        $\widehat{L}(\mathcal{G})$ 
        & The sample support-leakage score of 
        candidate DAG $\mathcal{G}$ \\

        $\mathbf{I}$, $\mathbf{B}$, $\boldsymbol{\beta}^{\mathcal{G}}$, 
        $\mathbf{D}_{\boldsymbol{\varepsilon}}$ & The identity, structural coefficient, population regression coefficient, and noise covariance matrices, respectively \\

        $P^{\mathcal{G}}$ 
        & The permutation matrix mapping the topological 
        ordering of $\mathcal{G}^\star$ to that of 
        $\mathcal{G}$ \\

        $\|\cdot\|_0$, $\|\cdot\|_\infty$ 
        & The $\ell_0$ pseudo-norm and $\ell_\infty$ norm, 
        respectively \\

        $|\cdot|$, $\#A$, $A^\complement$ 
        & The absolute value, cardinality of a set $A$, 
        and complement of $A$, respectively \\

        $\mathbb{P}$, $\mathbb{E}$ 
        & The probability measure and expectation 
        operator, respectively \\

        $\xrightarrow{p}$, $o_p(\cdot)$ 
        & Convergence in probability and stochastic 
        little-$o$ notation, respectively \\

        \bottomrule
    \end{tabularx}
\end{table}

\section{Proofs}\label{Appendix-Section-Proofs}
\subsection{Proof of Lemma \ref{lem:PRiM_known_graph}}

\begin{proof}
When the PRiM score is evaluated under the ground-truth DAG $\mathcal G^\star$, the candidate parent set of each variable $X_i$ coincides with its true parent set, i.e., $\Pa_{\mathcal G^\star}(X_i)=\Pa(X_i)$. By the definition of the population regression function and the independence of the exogenous noises, we have
$\omega_i^{\mathcal G^\star}(\mathbf{u})
=\mathbb E[f_i(\mathbf{u},\varepsilon_i)]$.
Under the observational and interventional SEMs, the corresponding residuals are given by
\[
\begin{aligned}
r_i^{\mathcal G^\star}
&=f_i(\Pa(X_i),\varepsilon_i)
  -\omega_i^{\mathcal G^\star}(\Pa(X_i)),\\
r_i^{I,\mathcal G^\star}
&=f_i(\Pa(X_i^I),\varepsilon_i^I)
  +\delta_i
  -\omega_i^{\mathcal G^\star}(\Pa(X_i^I)).
\end{aligned}
\]
Since $\varepsilon_i^I\overset{d}{=}\varepsilon_i$
and the exogenous noises are independent of their
corresponding parent variables, it follows that
\[
\mathbb E[r_i^{\mathcal G^\star}]=0,
\qquad
\mathbb E[r_i^{I,\mathcal G^\star}]=\delta_i.
\]
Therefore,
\[
\operatorname{PRiM}_i\bigl(\Pa_{\mathcal G^\star}(X_i)\bigr)
=
\frac{\mathbb E[r_i^{I,\mathcal G^\star}
-r_i^{\mathcal G^\star}]}
{\std(r_i^{\mathcal G^\star})}
=
\frac{\delta_i}{\std(r_i^{\mathcal G^\star})}.
\]
Since $0<\std(r_i^{\mathcal G^\star})<\infty$
by Definition~\ref{def:PRiM_score}, we conclude that $\operatorname{PRiM}_i\bigl(\Pa_{\mathcal G^\star}(X_i)\bigr)=0$ if and only if $\delta_i=0$.
\end{proof}

\subsection{Proof of Theorem~\ref{the:identifiability_known_dag}: Identifiability of Multiple Root Causes with a Known Causal Graph}\label{proof of the:identifiability_known_dag}
\begin{proof}
Suppose that the observational data $\mathbf X$ and
interventional data $\mathbf X^I$ are generated according to the nonlinear SEMs in \eqref{model_observation} and \eqref{model_intervention}, respectively. Since the ground-truth DAG $\mathcal G^\star$ is known, 
the true parent set $\Pa_{\mathcal G^\star}(X_i)$ is available for each $i \in [p]$. By Lemma~\ref{lem:PRiM_known_graph}, 
\[
\operatorname{PRiM}_i\bigl(\Pa_{\mathcal G^\star}(X_i)\bigr)
=
\frac{\delta_i}{\std(r_i^{\mathcal G^\star})},
\qquad i \in [p].
\]
Since $0<\std(r_i^{\mathcal G^\star})<\infty$
by Definition~\ref{def:PRiM_score}, it follows that
\[
\operatorname{PRiM}_i\bigl(\Pa_{\mathcal G^\star}(X_i)\bigr)
\neq 0
\quad \Longleftrightarrow \quad
\delta_i \neq 0.
\]
Recalling that the multiple root cause set is defined as $\mathcal R=\{X_i:\delta_i\neq 0\}$, we consequently obtain 
\[
\left\{X_i:
\operatorname{PRiM}_i\bigl(\Pa_{\mathcal G^\star}(X_i)\bigr)
\neq 0\right\}
=
\{X_i:\delta_i\neq 0\}
=
\mathcal R.
\]
Hence, $\mathcal R$ is uniquely identifiable from the nonzero PRiM scores.
\end{proof}

\subsection{Proof of Proposition~\ref{pro:single_linear_mec}: Identifiability of a Single Root Cause under the Linear Gaussian Model within the Markov Equivalence Class}
Before proving Proposition~\ref{pro:single_linear_mec}, we recall Lemma~\ref{lemma:D.2} from \cite[Lemma~D.2]{li2025root}. The lemma states that, if $LL^\top=AA^\top$, with $L$ being invertible and lower triangular and $A$ being lower triangular up to a simultaneous permutation of its rows and columns, then the $k$-th column of $L$ can be proportional to the $j$-th column of $A$ only when $k=j$. 

\begin{lemma}[Lemma D.2 of \cite{li2025root}]\label{lemma:D.2}
Let $LL^{\top} = AA^{\top}$, where $L \in \mathbb{R}^{p \times p}$ is an invertible lower triangular matrix and $A \in \mathbb{R}^{p \times p}$ satisfies that there exists a permutation matrix $P \in \mathbb{R}^{p \times p}$ such that $PAP^{\top}$ is lower-triangular. If the $k$-th column of $L$ is proportional to the $j$-th column of $A$, then $k = j$.
\end{lemma}

We refer the reader to \cite{li2025root} for the proof. An immediate consequence of Lemma~\ref{lemma:D.2} is that if the $j$-th column of $L^{-1}A$ is $1$-sparse, then its unique nonzero entry must occur at the $j$-th position. Indeed, if $L^{-1}Ae_j=ce_k$ for some $c\neq0$, then $Ae_j=cLe_k$, so that the $j$-th column of $A$ is proportional to the $k$-th column of $L$, and Lemma~\ref{lemma:D.2} gives $j=k$. Below, we prove Proposition~\ref{pro:single_linear_mec}. 

\begin{proof}
Suppose that the data are generated from the linear SEM with mutually independent Gaussian noise terms. Let $\mathcal G^\star$ denote the true causal DAG, and let $\mathcal G$ be an arbitrary DAG in its MEC $[\mathcal{C}]$. Let $\mathbf{X}^{\mathcal{G}^\star}$ and $\mathbf{X}^{\mathcal{G}}$ denote the variable vectors in topological order for the ground-truth DAG $\mathcal{G}^\star$ and the candidate DAG $\mathcal{G}$, respectively. Let $P^{\mathcal G}$ be the permutation matrix mapping the ordering of $\mathcal G^\star$ to that of $\mathcal G$, such that 
\begin{equation}
\label{eq:ordering_transform}
\mathbf X^{\mathcal G}=P^{\mathcal G}\mathbf X^{\mathcal G^\star}, \quad \mathbf X^{I,\mathcal G}=P^{\mathcal G}\mathbf X^{I,\mathcal G^\star}, \quad \boldsymbol\delta^{\mathcal G}=P^{\mathcal G}\boldsymbol\delta^{\mathcal G^\star}.
\end{equation}

Under the true causal DAG $\mathcal G^\star$, the observational and interventional regimes are generated according to 
\begin{equation}
\label{eq:true_linear_sem}
\begin{aligned}
\mathbf X^{\mathcal G^\star}
&=\mathbf b^{\mathcal G^\star}+\mathbf B^{\mathcal G^\star}\mathbf X^{\mathcal G^\star}+\boldsymbol\varepsilon^{\mathcal G^\star},
\\
\mathbf X^{I,\mathcal G^\star}
&=\mathbf b^{\mathcal G^\star}+\mathbf B^{\mathcal G^\star}\mathbf X^{I,\mathcal G^\star}+\boldsymbol\varepsilon^{I,\mathcal G^\star}+
\boldsymbol\delta^{\mathcal G^\star},
\end{aligned}
\end{equation}
where $\mathbf B^{\mathcal G^\star}$ is strictly lower triangular and $\mathbf D_{\boldsymbol\varepsilon}^{\mathcal G^\star}
:=\operatorname{Cov}\left(\boldsymbol\varepsilon^{\mathcal G^\star}\right)$ is diagonal with strictly positive diagonal entries. Taking expectations in \eqref{eq:true_linear_sem} and applying \eqref{eq:ordering_transform} yields the mean shift under the ordering of $\mathcal{G}$:
\begin{equation}\label{eq:mean_shift_candidate_order}
    \boldsymbol{\mu}_{\mathbf{X}^{I,\mathcal{G}}} - \boldsymbol{\mu}_{\mathbf{X}^{\mathcal{G}}} 
    = P^{\mathcal{G}}\bigl(\boldsymbol{\mu}_{\mathbf{X}^{I,\mathcal{G}^\star}} - \boldsymbol{\mu}_{\mathbf{X}^{\mathcal{G}^\star}}\bigr) 
    = P^{\mathcal{G}}(\mathbf{I} - \mathbf{B}^{\mathcal{G}^\star})^{-1}\boldsymbol{\delta}^{\mathcal{G}^\star}.
\end{equation}

For any candidate DAG $\mathcal{G} \in [\mathcal{C}]$, by regressing each variable $X_j^{\mathcal{G}}$ on its parents $\Pa_{\mathcal{G}}(X_j^{\mathcal{G}})$ under the observational distribution, we obtain the population intercept $\alpha_j^{\mathcal{G}}$ and regression coefficients $\beta_j^\mathcal{G}$, which collectively form the intercept vector $\boldsymbol{\alpha}^{\mathcal{G}}$ and the coefficient matrix $\boldsymbol{\beta}^{\mathcal{G}}$. Since the variables are in topological order with respect to $\mathcal{G}$, the matrix $\boldsymbol{\beta}^{\mathcal{G}}$ is strictly lower triangular. The observational residual vector is given by $\boldsymbol{r}^{\mathcal{G}} = (\mathbf{I} - \boldsymbol{\beta}^{\mathcal{G}})(\mathbf{X}^{\mathcal{G}} - \boldsymbol{\mu}_{\mathbf{X}^{\mathcal{G}}})$ (noting that $\boldsymbol{\alpha}^{\mathcal{G}} = (\mathbf{I} - \boldsymbol{\beta}^{\mathcal{G}})\boldsymbol{\mu}_{\mathbf{X}^{\mathcal{G}}}$), and the residual difference satisfies $\boldsymbol{r}^{I,\mathcal{G}} - \boldsymbol{r}^{\mathcal{G}} = (\mathbf{I} - \boldsymbol{\beta}^{\mathcal{G}})(\mathbf{X}^{I,\mathcal{G}} - \mathbf{X}^{\mathcal{G}})$. Let $\mathbf{D}_{\boldsymbol{r}}^{\mathcal{G}} := \operatorname{diag}\bigl((\operatorname{std}_1^{\mathcal{G}})^2, \dots, (\operatorname{std}_p^{\mathcal{G}})^2\bigr)$. By Definition~\ref{def:PRiM_score} and \eqref{eq:mean_shift_candidate_order}, the PRiM score vector under $\mathcal{G}$ is 
\begin{equation}\label{eq:prim_mean_shift}
\begin{aligned}
    \operatorname{PRiM}^{\mathcal{G}} 
    & = (\mathbf{D}_{\boldsymbol{r}}^{\mathcal{G}})^{-1/2} \mathbb{E}\bigl[\boldsymbol{r}^{I,\mathcal{G}} - \boldsymbol{r}^{\mathcal{G}}\bigr]\\ 
    &= (\mathbf{D}_{\boldsymbol{r}}^{\mathcal{G}})^{-1/2}(\mathbf{I} - \boldsymbol{\beta}^{\mathcal{G}})P^{\mathcal{G}}(\mathbf{I} - \mathbf{B}^{\mathcal{G}^\star})^{-1}\boldsymbol{\delta}^{\mathcal{G}^\star}.
\end{aligned}
\end{equation}

\textbf{First, we verify existence.} Since the true DAG itself belongs to its MEC, we may take $\mathcal G=\mathcal G^\star$. We have $P^{\mathcal{G}^\star} = \mathbf{I}$, $\boldsymbol{\beta}^{\mathcal{G}^\star} = \mathbf{B}^{\mathcal{G}^\star}$, and $\mathbf{D}_{\boldsymbol{r}}^{\mathcal{G}^\star} = \mathbf{D}_{\boldsymbol{\varepsilon}}^{\mathcal{G}^\star}$. Substituting these into \eqref{eq:prim_mean_shift} yields $$\operatorname{PRiM}^{\mathcal{G}^\star} = (\mathbf{D}_{\boldsymbol{\varepsilon}}^{\mathcal{G}^\star})^{-1/2}\boldsymbol{\delta}^{\mathcal{G}^\star},$$ which is $1$-sparse since $\#\mathcal{R}=1$ and $\mathbf{D}_{\boldsymbol{\varepsilon}}^{\mathcal{G}^\star}$ is diagonal with positive entries.

\textbf{Below, we prove uniqueness. }Since the observational distribution is a non-degenerate multivariate Gaussian distribution that is Markov with respect to both $\mathcal G^\star$ and $\mathcal G \in [\mathcal{C}]$, the regression residuals $\boldsymbol{r}^{\mathcal{G}}$ are mutually independent with covariance $\mathbf{D}_{\boldsymbol{r}}^{\mathcal{G}}$. Thus, the observational covariance $\Sigma_{\mathbf{X}^{\mathcal{G}}}$ admits two recursive factorizations:
\begin{equation}\label{eq:two_factorizations}
\begin{aligned} 
    \Sigma_{\mathbf{X}^{\mathcal{G}}} 
    &= P^{\mathcal{G}}(\mathbf{I} - \mathbf{B}^{\mathcal{G}^\star})^{-1}\mathbf{D}_{\boldsymbol{\varepsilon}}^{\mathcal{G}^\star}(\mathbf{I} - \mathbf{B}^{\mathcal{G}^\star})^{-\top}(P^{\mathcal{G}})^\top \\
    &= (\mathbf{I} - \boldsymbol{\beta}^{\mathcal{G}})^{-1}\mathbf{D}_{\boldsymbol{r}}^{\mathcal{G}}(\mathbf{I} - \boldsymbol{\beta}^{\mathcal{G}})^{-\top}.
\end{aligned}
\end{equation}
Define the matrices
\begin{equation}\label{eq:AL_definitions}
\begin{aligned}
    \mathbf{A} &:= P^{\mathcal{G}}(\mathbf{I} - \mathbf{B}^{\mathcal{G}^\star})^{-1}(\mathbf{D}_{\boldsymbol{\varepsilon}}^{\mathcal{G}^\star})^{1/2}(P^{\mathcal{G}})^\top, 
    \quad \text{and} \quad \\
    \mathbf{L} &:= (\mathbf{I} - \boldsymbol{\beta}^{\mathcal{G}})^{-1}(\mathbf{D}_{\boldsymbol{r}}^{\mathcal{G}})^{1/2}.
\end{aligned}
\end{equation}
From \eqref{eq:two_factorizations}, we immediately have $\mathbf{L}\mathbf{L}^\top = \mathbf{A}\mathbf{A}^\top = \Sigma_{\mathbf{X}^{\mathcal{G}}}$. Moreover, since $\boldsymbol\beta^{\mathcal G}$ is strictly lower triangular and $\mathbf D_{\boldsymbol r}^{\mathcal G}$ has strictly positive diagonal entries, $\mathbf L$ is an invertible lower-triangular matrix. And since $\mathbf B^{\mathcal G^\star}$ is strictly lower triangular, $(\mathbf I-\mathbf B^{\mathcal G^\star})^{-1}$ is lower triangular, $(P^{\mathcal{G}})^\top \mathbf{A} P^{\mathcal{G}} = (\mathbf{I} - \mathbf{B}^{\mathcal{G}^\star})^{-1}(\mathbf{D}_{\boldsymbol{\varepsilon}}^{\mathcal{G}^\star})^{1/2}$ is also lower-triangular. Hence, $\mathbf{L}$ and $\mathbf{A}$ satisfy the conditions of Lemma~\ref{lemma:D.2}.

Note from \eqref{eq:AL_definitions} that $\mathbf{L}^{-1} = (\mathbf{D}_{\boldsymbol{r}}^{\mathcal{G}})^{-1/2}(\mathbf{I} - \boldsymbol{\beta}^{\mathcal{G}})$ and $P^{\mathcal{G}}(\mathbf{I} - \mathbf{B}^{\mathcal{G}^\star})^{-1} = \mathbf{A}P^{\mathcal{G}}(\mathbf{D}_{\boldsymbol{\varepsilon}}^{\mathcal{G}^\star})^{-1/2}$. Substituting these relations into \eqref{eq:prim_mean_shift} simplifies $\operatorname{PRiM}^{\mathcal{G}}$ to
\begin{equation}\label{eq:prim_LA}
    \operatorname{PRiM}^{\mathcal{G}} = \mathbf{L}^{-1}\mathbf{A}P^{\mathcal{G}}(\mathbf{D}_{\boldsymbol{\varepsilon}}^{\mathcal{G}^\star})^{-1/2}\boldsymbol{\delta}^{\mathcal{G}^\star}.
\end{equation}
Let $X_r$ be the unique root cause ($\mathcal{R} = \{X_r\}$), and let $r$ and $j$ denote its indices in the topological orderings of $\mathcal{G}^\star$ and $\mathcal{G}$, respectively. Since $\#\mathcal R=1$, $\boldsymbol\delta^{\mathcal G^\star}
= \delta_r \mathbf e_{r}$, with $\delta_r\neq0$. By the definition of $P^{\mathcal G}$, $P^{\mathcal G}\mathbf e_{r}=\mathbf e_j$. Moreover, since 
$\mathbf D_{\boldsymbol\varepsilon}^{\mathcal G^\star}$ is diagonal,
\begin{equation}\label{eq:Q_root}
(\mathbf{D}_{\boldsymbol{\varepsilon}}^{\mathcal{G}^\star})^{-1/2}\boldsymbol{\delta}^{\mathcal{G}^\star} = \frac{\delta_r}{\operatorname{std}_r^{\mathcal{G}^\star}}\mathbf{e}_r.
\end{equation} 
Therefore, by \eqref{eq:prim_LA} and \eqref{eq:Q_root}, 
\begin{equation}\label{eq:prim_root_column}
    \operatorname{PRiM}^{\mathcal{G}} = \frac{\delta_r}{\operatorname{std}_r^{\mathcal{G}^\star}} \mathbf{L}^{-1}\mathbf{A}\mathbf{e}_j = \frac{\delta_r}{\operatorname{std}_r^{\mathcal{G}^\star}} (\mathbf{L}^{-1}\mathbf{A})_{\cdot j}.
\end{equation}
Since $\delta_r/\operatorname{std}_r^{\mathcal{G}^\star}\neq0$, multiplication by these quantities does not change the support. Consequently, 
\begin{equation}
\label{eq:support_equivalence}
\operatorname{supp}
\left(
\operatorname{PRiM}^{\mathcal G}
\right)
=
\operatorname{supp}
\left(
(\mathbf L^{-1}\mathbf A)_{\cdot j}
\right),
\end{equation}
and 
\begin{equation}\nonumber
\begin{aligned}
\{X_i^{\mathcal{G}} : i \in \mathrm{supp}(\mathrm{PRiM}^{\mathcal{G}})\}
&= \{X_i^{\mathcal{G}} : i \in \mathrm{supp}((\mathbf{L}^{-1}\mathbf{A})_{\cdot j})\}.
\end{aligned}
\end{equation}

If $\|\mathrm{PRiM}^{\mathcal{G}}\|_0 = 1$, by \eqref{eq:support_equivalence}, the $j$-th column of $\mathbf{L}^{-1}\mathbf{A}$ is also $1$-sparse. Let its unique nonzero entry occur at position $\ell$. Then there exists some $c \neq 0$ such that
\[
\mathbf{L}^{-1}\mathbf{A}\mathbf{e}_j = c\mathbf{e}_{\ell}.
\]
Multiplying both sides by $\mathbf{L}$ gives
\[
\mathbf{A}\mathbf{e}_j = c\mathbf{L}\mathbf{e}_{\ell},
\]
or equivalently, $\mathbf{A}_{\cdot j} = c\mathbf{L}_{\cdot \ell}$. Hence, the $\ell$-th column of $\mathbf{L}$ is proportional to the $j$-th column of $\mathbf{A}$. By Lemma 2, this is possible only if $\ell = j$. Therefore, the unique nonzero element of $\mathrm{PRiM}^{\mathcal{G}}$ occurs at position $j$, which corresponds to the true root cause $X_r$ under the topological ordering of $\mathcal{G}$. Returning to the variable labels, we obtain
\[
\{X_i^{\mathcal{G}} : i \in \mathrm{supp}(\mathrm{PRiM}^{\mathcal{G}})\} = \{X_j^{\mathcal{G}}\} = \{X_r\} = \mathcal{R}.
\]

In summary, the single root cause is uniquely identifiable under the linear model within the MEC.  
\end{proof}

\subsection{Proof of Theorem \ref{thm:identifiability_unknown_dag}: Identifiability of the Root Cause Set within the Markov Equivalence Class}

\begin{proof}
Suppose that the observational data $\mathbf X$ and interventional data $\mathbf X^I$ are generated according to the nonlinear SEMs in \eqref{model_observation} and
\eqref{model_intervention}, respectively, with ground-truth DAG $\mathcal G^\star$ and root cause set $\mathcal R$. For each $\mathcal G\in[\mathcal C]$, define 
\[
\mathcal T(\mathcal G)
:=
\left\{
X_i:\operatorname{PRiM}_i^{\mathcal G}\neq 0
\right\}.
\]
We show that $\mathcal R\subseteq\mathcal T(\mathcal G)$ for every $\mathcal G\in[\mathcal C]$, and that equality always holds when $\mathcal G=\mathcal G^\star$.

By the definition of the PRiM score (Definition \ref{def:PRiM_score}), for every
$i\in[p]$ and $\mathcal G\in[\mathcal C]$,
\begin{equation}
\label{eq:proof_prim_decomposition}
\begin{aligned}
\operatorname{PRiM}_i^{\mathcal G}
&=
\frac{
\mathbb E\!\left[r_i^{I,\mathcal G}\right]
-
\mathbb E\!\left[r_i^{\mathcal G}\right]
}{\std_i^{\mathcal G}}\\
&=
\frac{\mathbb E[X_i^I]-\mathbb E[X_i]}
{\std_i^{\mathcal G}}\\
&\quad-
\frac{
\mathbb E\!\left[
\omega_i^{\mathcal G}
\!\left(\Pa_{\mathcal G}(X_i^I)\right)
\right]
-
\mathbb E\!\left[
\omega_i^{\mathcal G}
\!\left(\Pa_{\mathcal G}(X_i)\right)
\right]
}{\std_i^{\mathcal G}}\\
&=
\frac{
S_i(\boldsymbol\delta_{\mathcal R})
-
A_i^{\mathcal G}(\boldsymbol\delta_{\mathcal R})
}{\std_i^{\mathcal G}}, 
\end{aligned}
\end{equation}
where $\omega_i^{\mathcal G}$ denotes the population regression function of $X_i$ on $\Pa_{\mathcal G}(X_i)$ under the observational distribution, and $0<\std_i^{\mathcal G}<\infty$.

First, consider the ground-truth DAG $\mathcal G^\star$.
By Lemma~\ref{lem:PRiM_known_graph},
\begin{equation}
\label{eq:proof_true_prim}
\operatorname{PRiM}_i^{\mathcal G^\star}
=
\frac{\delta_i}{\std_i^{\mathcal G^\star}},
\qquad i\in[p].
\end{equation}
Since the denominators are strictly positive and finite, and $\delta_i\neq 0$ if and only if $X_i\in\mathcal R$, we obtain 
\begin{equation}
\label{eq:proof_true_support}
\mathcal T(\mathcal G^\star)=
\left\{X_i:\delta_i\neq0\right\}=\mathcal R.
\end{equation}

Next, fix any $X_r\in\mathcal R$ and $\mathcal G\in[\mathcal C]$. If $\Pa_{\mathcal G}(X_r)=\Pa_{\mathcal G^\star}(X_r)$, the corresponding population regression functions
and PRiM scores coincide. Hence, by Equation~
\eqref{eq:proof_true_prim}, 
\[
\operatorname{PRiM}_r^{\mathcal G}
=
\operatorname{PRiM}_r^{\mathcal G^\star}
=
\frac{\delta_r}{\std_r^{\mathcal G^\star}}
\neq 0.
\]
If instead $\Pa_{\mathcal G}(X_r)\neq\Pa_{\mathcal G^\star}(X_r)$, Assumption~\ref{ass:nonlinear_non_absorption}
ensures that $X_r$ is not shift-absorbed by its 
candidate parent set, \ie, $S_r(\boldsymbol\delta_{\mathcal R})\neq A_r^{\mathcal G}(\boldsymbol\delta_{\mathcal R})$. Together with \eqref{eq:proof_prim_decomposition}
and $\std_r^{\mathcal G}>0$, this implies 
\[
\operatorname{PRiM}_r^{\mathcal G}
=
\frac{
S_r(\boldsymbol\delta_{\mathcal R})
-
A_r^{\mathcal G}(\boldsymbol\delta_{\mathcal R})
}{\std_r^{\mathcal G}}
\neq0.
\]
Thus, in either case, every true root cause has a nonzero PRiM score under every candidate DAG, 
$X_r\in\mathcal T(\mathcal G)$.
Since $X_r$ and $\mathcal G$ were arbitrary, we have 
\begin{equation}
\label{eq:proof_support_containment}
\mathcal R\subseteq\mathcal T(\mathcal G),
\qquad
\forall\,\mathcal G\in[\mathcal C].
\end{equation}

It follows that $\#\mathcal T(\mathcal G)\ge k$
for every $\mathcal G\in[\mathcal C]$.
Moreover, because $\mathcal G^\star\in[\mathcal C]$, Equation~\eqref{eq:proof_true_support} implies that
\[
\min_{\mathcal G\in[\mathcal C]}
\#\mathcal T(\mathcal G)=\#\mathcal R=k.
\]
For any DAG $\widetilde{\mathcal G}$ attaining
this minimum, 
\[
\mathcal R\subseteq\mathcal T(\widetilde{\mathcal G}),
\qquad
\#\mathcal T(\widetilde{\mathcal G})
=
\#\mathcal R.
\]
Since these sets are finite, they must be equal:
\[
\mathcal T(\widetilde{\mathcal G})=\mathcal R.
\]

Consequently, every minimizing DAG induces the
same support set $\mathcal R$, establishing that
$\mathcal R$ is the unique support set of minimum
cardinality among
$\{\mathcal T(\mathcal G):\mathcal G\in[\mathcal C]\}$.
\end{proof}

\subsection{Proof of Corollary~\ref{cor:local_identifiability}: Local Identifiability of the Root Cause Set}

\begin{proof}
Fix any variable $X_i$ ($i \in [p]$). By Lemma \ref{lem:ida_local}, the collection of locally valid candidate parent sets $\mathcal{P}_i(\mathcal{C})$ coincides exactly with the set of parent sets of $X_i$ induced by all DAGs in the MEC $[\mathcal{C}]$, \ie, $\mathcal{P}_i(\mathcal{C}) = \left\{\operatorname{Pa}_{\mathcal{G}}(X_i) : \mathcal{G} \in [\mathcal{C}]\right\}$. Since the population PRiM score $\operatorname{PRiM}_i^{\mathcal{G}}$ depends on a candidate DAG $\mathcal{G} \in [\mathcal{C}]$ solely through its parent set $\operatorname{Pa}_{\mathcal{G}}(X_i)$, taking the minimum absolute value over $\mathcal{P}_i(\mathcal{C})$ is equivalent to taking the minimum over all $\mathcal{G} \in [\mathcal{C}]$:
\[
M_i(\mathcal{C})
= \min_{\pi_i \in \mathcal{P}_i(\mathcal{C})} \left|\operatorname{PRiM}_i(\pi_i)\right|
= \min_{\mathcal{G} \in [\mathcal{C}]} \left|\operatorname{PRiM}_i^{\mathcal{G}}\right|.
\]

We consider the two cases $X_i \in \mathcal{R}$ and $X_i \notin \mathcal{R}$ separately:
\begin{itemize}
    \item \textbf{Case 1 ($X_i \in \mathcal{R}$):} By Assumption~\ref{ass:nonlinear_non_absorption}, 
    for every candidate DAG $\mathcal{G} \in [\mathcal{C}]$, $S_i(\boldsymbol{\delta}_{\mathcal{R}})
    -
    A_i^{\mathcal{G}}(\boldsymbol{\delta}_{\mathcal{R}})
    \neq 0$. Together with 
    $0 < \operatorname{Var}(r_i^{\mathcal{G}}) < \infty$,
    this implies that
    \[
    \left|\operatorname{PRiM}_i^{\mathcal{G}}\right|
    =
    \frac{
    \left|
    S_i(\boldsymbol{\delta}_{\mathcal{R}})
    -
    A_i^{\mathcal{G}}(\boldsymbol{\delta}_{\mathcal{R}})
    \right|
    }{
    \operatorname{std}(r_i^{\mathcal{G}})
    }
    > 0.
    \]
    Since $[\mathcal{C}]$ is finite, the minimum over $\mathcal{G} \in [\mathcal{C}]$ is strictly positive, \ie, $M_i(\mathcal{C})
    =
    \min_{\mathcal{G} \in [\mathcal{C}]}
    \left|\operatorname{PRiM}_i^{\mathcal{G}}\right|
    > 0$. 

    \item \textbf{Case 2 ($X_i \notin \mathcal{R}$):} Since the ground-truth DAG $\mathcal{G}^\star$ belongs to $[\mathcal{C}]$, the true parent set $\pi_i^\star := \operatorname{Pa}_{\mathcal{G}^\star}(X_i)$ belongs to $\mathcal{P}_i(\mathcal{C})$. By Lemma~1 and $\delta_i=0$, we have $\operatorname{PRiM}_i(\pi_i^\star)
    =
    \frac{\delta_i}
    {\operatorname{std}(r_i^{\mathcal{G}^\star})}
    = 0$. 
    Consequently,
    \[
    0 \le M_i(\mathcal{C}) \le \left|\operatorname{PRiM}_i(\pi_i^\star)\right| = 0,
    \]
    which yields $M_i(\mathcal{C}) = 0$.
\end{itemize}
Combining both cases establishes that $M_i(\mathcal{C}) > 0 \Longleftrightarrow X_i \in \mathcal{R}$ for every $i \in [p]$, and hence $$\mathcal{R} = \{X_i : M_i(\mathcal{C}) > 0\}.$$
\end{proof}

\subsection{Proof of Theorem \ref{the:consistency}: Asymptotic Consistency for Multiple Root Cause Recovery}\label{proof of the:sample_consistency}

\begin{proof}
We consider $1\le k<p$, since the cases $k=0$ and $k=p$ are immediate. For the analysis, define the regression fits for each fixed candidate parent set induced by $[\mathcal C]$. Conditioned on $\{\widehat{\mathcal{C}} = \mathcal{C}\}$, these coincide with the regression estimators employed by the respective methods, such as ordinary least squares for linear SEMs and Gaussian processes for nonlinear SEMs. 

\medskip
\noindent
\textbf{\textit{Step 1: Consistency of the estimated PRiM scores.}}

Fix $i\in[p]$ and $\mathcal G\in[{\mathcal C}]$. By Definition~1 and Equation~\eqref{eq:sample_score}, 
\[
\operatorname{PRiM}_i^{\mathcal G} = \frac{\mathbb E[r_i^{I,\mathcal G} - r_i^{\mathcal G}]}{\operatorname{std}(r_i^{\mathcal G})},
\qquad
\widehat{\operatorname{PRiM}}_i^{\mathcal G} = \frac{\bar r_i^{I,\mathcal G} - \bar r_i^{\mathcal G}}{\widehat{\operatorname{std}}(r_i^{\mathcal G})}.
\]
We first prove the consistency of the numerator $\widehat{\Delta\mu}_i^{\mathcal G} := \bar r_i^{I,\mathcal G} - \bar r_i^{\mathcal G}$ for $\Delta\mu_i^{\mathcal G} := \mathbb E[r_i^{I,\mathcal G} - r_i^{\mathcal G}]$, and then prove the consistency of the denominator $\widehat{\operatorname{std}}(r_i^{\mathcal G})$ for $\operatorname{std}(r_i^{\mathcal G}) > 0$.

For the numerator, we decompose the error as
\begin{equation}\label{eq:error_decomposed}
    \begin{aligned}
\widehat{\Delta\mu}_i^{\mathcal G}
-\Delta\mu_i^{\mathcal G}
={}& \underbrace{
\left(
\widetilde{\Delta\mu}_i^{\mathcal G}
-\Delta\mu_i^{\mathcal G}
\right)
}_{\text{Part I: Sample Mean Error}} \\
&+ \underbrace{
\left(
\widehat{\Delta\mu}_i^{\mathcal G}
-\widetilde{\Delta\mu}_i^{\mathcal G}
\right)
}_{\text{Part II: Regression Estimation Error}},
\end{aligned}
\end{equation}
where the oracle residual mean shift $\widetilde{\Delta\mu}_i^{\mathcal G}$ is defined as 
\[
\begin{aligned}
\widetilde{\Delta\mu}_i^{\mathcal G}
:={}& \frac{1}{m}\sum_{t=1}^{m}
\left\{x_{it}^{I}-\omega_i^{\mathcal G}(\operatorname{pa}_{\mathcal G}(x_{it}^{I}))\right\}\\
&-\frac{1}{n}
\sum_{\ell=1}^{n}\left\{
x_{i\ell}-\omega_i^{\mathcal G}(\operatorname{pa}_{\mathcal G}(x_{i\ell}))\right\},
\end{aligned}
\] 
and $\operatorname{pa}_{\mathcal G}(x_{i\ell})$ and $\operatorname{pa}_{\mathcal G}(x_{it}^{I})$ denote the candidate parent values in normal observation $\ell$ and abnormal observation $t$, respectively. 

In the following, we consider Part I, Part II, and the denominator $\widehat{\operatorname{std}}(r_i^{\mathcal G})$ (Part III ) separately. 
\begin{itemize}
    \item \textbf{Part I: Sample Mean Error of the Numerator.} 

Since $\mathbb E[X_i^2] < \infty$ implies $\mathbb E[|X_i|] < \infty$ and $\omega_i^{\mathcal G}(\operatorname{Pa}_{\mathcal G}(X_i))=\mathbb E[X_i\mid\operatorname{Pa}_{\mathcal G}(X_i)]$, conditional Jensen's inequality yields 
\begin{equation}\label{eq:regression_function}
\mathbb E\!\left[\left|
\omega_i^{\mathcal G}(\operatorname{Pa}_{\mathcal G}(X_i))
\right|\right] \le \mathbb E\bigl\{\mathbb E[|X_i|\mid\operatorname{Pa}_{\mathcal G}(X_i)]\bigr\}
= \mathbb E[|X_i|].
\end{equation}
Combining Equation~\eqref{eq:regression_function} with the triangle inequality yields 
\[
\begin{aligned}
\mathbb E\!\left[\left|X_i-\omega_i^{\mathcal G}(\operatorname{Pa}_{\mathcal G}(X_i))\right|\right]&\le\mathbb E[|X_i|]+
\mathbb E\!\left[\left|
\omega_i^{\mathcal G}(\operatorname{Pa}_{\mathcal G}(X_i))
\right|\right]\\
&\le 2\mathbb E[|X_i|]<\infty.
\end{aligned}
\]
For the abnormal residual, the moment conditions give
\[
\begin{aligned}
\mathbb E\!\left[\left|
X_i^I-\omega_i^{\mathcal G}(\operatorname{Pa}_{\mathcal G}(X_i^I))
\right|\right]&\le
\mathbb E[|X_i^I|]+\mathbb E\!\left[\left|
\omega_i^{\mathcal G}(\operatorname{Pa}_{\mathcal G}(X_i^I))
\right|\right]\\
&<\infty.
\end{aligned}
\]
Moreover, the tower property implies $\mathbb E\bigl[X_i-\omega_i^{\mathcal G}(\operatorname{Pa}_{\mathcal G}(X_i))\bigr]=0$. The weak law of large numbers therefore gives, separately,
\begin{equation}\label{eq:oracle_part1_converge}
\begin{aligned}
&\frac{1}{n}
\sum_{\ell=1}^{n}
\left\{x_{i\ell}-\omega_i^{\mathcal G}(\operatorname{pa}_{\mathcal G}(x_{i\ell}))\right\}\\
&\qquad\xrightarrow{p}
\mathbb E\!\left[X_i-\omega_i^{\mathcal G}(\operatorname{Pa}_{\mathcal G}(X_i))
\right]=0, \text{ as } n\to \infty,
\end{aligned}
\end{equation}
and
\begin{equation}\label{eq:oracle_part2_converge}
\begin{aligned}
&\frac{1}{m}\sum_{t=1}^{m}
\left\{x_{it}^{I}-\omega_i^{\mathcal G}(\operatorname{pa}_{\mathcal G}(x_{it}^{I}))\right\}\\
&\qquad\xrightarrow{p}
\mathbb E\!\left[X_i^I-\omega_i^{\mathcal G}(\operatorname{Pa}_{\mathcal G}(X_i^I))
\right]
=\Delta\mu_i^{\mathcal G}, \text{ as } m\to \infty.
\end{aligned}
\end{equation}
Thus, combining Equations~\eqref{eq:oracle_part1_converge} and~\eqref{eq:oracle_part2_converge}, we obtain 
\[
\widetilde{\Delta\mu}_i^{\mathcal G}
\xrightarrow{p}
\Delta\mu_i^{\mathcal G}.
\]

\item \textbf{Part II: Regression Estimation Error of the Numerator.}

Define
\[
H_{i,N}^{\mathcal G}
:=\frac{1}{n}
\sum_{\ell=1}^{n}
\left|\widehat\omega_i^{\mathcal G}
(\operatorname{pa}_{\mathcal G}(x_{i\ell}))
-\omega_i^{\mathcal G}(\operatorname{pa}_{\mathcal G}(x_{i\ell}))\right|, 
\]
and
\[
H_{i,I}^{\mathcal G}
:=\frac{1}{m}\sum_{t=1}^{m}
\left|\widehat\omega_i^{\mathcal G}(\operatorname{pa}_{\mathcal G}(x_{it}^{I}))
-\omega_i^{\mathcal G}(\operatorname{pa}_{\mathcal G}(x_{it}^{I}))\right|.
\]
By the Cauchy--Schwarz inequality and conditions 3)--4) of Assumption~\ref{ass:estimation_regularity}, 
\[
\begin{aligned}
H_{i,N}^{\mathcal G}
&\le
\left[
\frac{1}{n}\sum_{\ell=1}^{n}
\left|
\widehat\omega_i^{\mathcal G}(\operatorname{pa}_{\mathcal G}(x_{i\ell}))
-\omega_i^{\mathcal G}(\operatorname{pa}_{\mathcal G}(x_{i\ell}))
\right|^{2}
\right]^{1/2}\\
&= o_p(1),
\end{aligned}
\]
and $H_{i,I}^{\mathcal G} = o_p(1)$. Hence, by Equation~\eqref{eq:error_decomposed},
\begin{equation}\label{eq:numerator_converge}
\begin{aligned}
\left|\widehat{\Delta\mu}_i^{\mathcal G} - \Delta\mu_i^{\mathcal G}\right|
& \le \left|\widetilde{\Delta\mu}_i^{\mathcal G} - \Delta\mu_i^{\mathcal G}\right| + H_{i,N}^{\mathcal G} + H_{i,I}^{\mathcal G}\\
&= o_p(1).
\end{aligned}
\end{equation}

\item \textbf{Part III: Consistency of the Denominator $\widehat{\operatorname{std}}(r_i^{\mathcal G})$.}

Let $r_{i\ell}^{\mathcal G} := x_{i\ell} - \omega_i^{\mathcal G}(\operatorname{pa}_{\mathcal G}(x_{i\ell}))$ and $\tilde{\bar r}_i^{\mathcal G} := \frac{1}{n}\sum_{\ell=1}^{n} r_{i\ell}^{\mathcal G}$, and define the oracle sample residual standard deviation as
\[
\widetilde{\operatorname{std}}(r_i^{\mathcal G}) := \sqrt{\frac{1}{n}\sum_{\ell=1}^{n} \bigl(r_{i\ell}^{\mathcal G} - \tilde{\bar r}_i^{\mathcal G}\bigr)^2}.
\]
Since $\mathbb E[r_i^{\mathcal G}] = 0$ and $0 < \mathbb E[(r_i^{\mathcal G})^2] = \operatorname{Var}(r_i^{\mathcal G}) = \mathbb E[X_i^2] - \mathbb E[\omega_i^{\mathcal G}(\operatorname{Pa}_{\mathcal G}(X_i))^2] \le \mathbb E[X_i^2] < \infty$, the weak law of large numbers and the continuous mapping theorem yield 
\begin{equation}\nonumber
    \begin{aligned}
        &\widetilde{\operatorname{std}}(r_i^{\mathcal G})
= \sqrt{\frac{1}{n}\sum_{\ell=1}^{n} (r_{i\ell}^{\mathcal G})^2 - (\tilde{\bar r}_i^{\mathcal G})^2}\\
& \qquad \xrightarrow{p} \sqrt{\operatorname{Var}(r_i^{\mathcal G})} = \operatorname{std}(r_i^{\mathcal G}) > 0.
    \end{aligned}
\end{equation}
Moreover, let $d_{i\ell}^{\mathcal G} := \widehat r_{i\ell}^{\mathcal G} - r_{i\ell}^{\mathcal G} = -\bigl\{\widehat\omega_i^{\mathcal G}(\operatorname{pa}_{\mathcal G}(x_{i\ell})) - \omega_i^{\mathcal G}(\operatorname{pa}_{\mathcal G}(x_{i\ell}))\bigr\}$ and $\bar d_i^{\mathcal G} := \frac{1}{n}\sum_{\ell=1}^{n} d_{i\ell}^{\mathcal G} = \bar r_i^{\mathcal G} - \tilde{\bar r}_i^{\mathcal G}$. By the reverse triangle inequality for the empirical root mean square norm and condition 3) of Assumption~\ref{ass:estimation_regularity}, 
\begin{equation}\nonumber
\begin{aligned}
&\left|\widehat{\operatorname{std}}(r_i^{\mathcal G}) - \widetilde{\operatorname{std}}(r_i^{\mathcal G})\right|\\
&\le \sqrt{\frac{1}{n}\sum_{\ell=1}^{n} \bigl(d_{i\ell}^{\mathcal G} - \bar d_i^{\mathcal G}\bigr)^2}\\
&= \sqrt{\frac{1}{n}\sum_{\ell=1}^{n} (d_{i\ell}^{\mathcal G})^2 - (\bar d_i^{\mathcal G})^2} \\
&\le \sqrt{\frac{1}{n}\sum_{\ell=1}^{n} (d_{i\ell}^{\mathcal G})^2}\\
&= \left[ \frac{1}{n}\sum_{\ell=1}^{n} \left|\widehat\omega_i^{\mathcal G}(\operatorname{pa}_{\mathcal G}(x_{i\ell})) - \omega_i^{\mathcal G}(\operatorname{pa}_{\mathcal G}(x_{i\ell}))\right|^2 \right]^{1/2}\\
&= o_p(1).
\end{aligned}
\end{equation}

Consequently,
\begin{equation}\label{eq:denominator_converge}
\widehat{\operatorname{std}}(r_i^{\mathcal G}) \xrightarrow{p} \operatorname{std}(r_i^{\mathcal G}) > 0, \text{ as } n \to \infty.
\end{equation}
\end{itemize}

Combining Equations~\eqref{eq:numerator_converge} and~\eqref{eq:denominator_converge} with Slutsky's theorem yields %
\[
\widehat{\operatorname{PRiM}}_i^{\mathcal G}
= \frac{\widehat{\Delta\mu}_i^{\mathcal G}}{\widehat{\operatorname{std}}(r_i^{\mathcal G})}
\xrightarrow{p}
\frac{\Delta\mu_i^{\mathcal G}}{\operatorname{std}(r_i^{\mathcal G})}
= \operatorname{PRiM}_i^{\mathcal G}.
\]

For each variable, let $\mathcal{P}_i({\mathcal C}) := \left\{\operatorname{Pa}_{\mathcal G}(X_i): \mathcal G\in[{\mathcal C}]\right\}$. The same argument applies to every score $\widehat{\operatorname{PRiM}}_i(\pi_i)$ fitted directly from $\pi_i\in\mathcal{P}_i(\widehat{\mathcal C})$ in Algorithm~\ref{alg:prim_local}, we obtain 
\[\widehat{\operatorname{PRiM}}_i(\pi_i) \xrightarrow{p}
\operatorname{PRiM}_i(\pi_i).\]
Because $p$ is fixed, the collections of candidate DAGs and parent sets are finite. A finite union bound therefore gives
\[
\begin{aligned}
e_{n,m}
:=
\max\Bigg\{&
\max_{\substack{
i\in[p]\\\mathcal G\in[{\mathcal C}]}}
\left|{\operatorname{PRiM}}_i^{\mathcal G}
-
\operatorname{PRiM}_i^{\mathcal G}
\right|,
\\
&
\max_{\substack{
i\in[p]\\\pi_i\in\mathcal{P}_i({\mathcal C})}}
\left|
\widehat{\operatorname{PRiM}}_i(\pi_i)
-
\operatorname{PRiM}_i(\pi_i)
\right|
\Bigg\}
\xrightarrow{p}0.
\end{aligned}
\]

\medskip
\noindent
\textbf{\textit{Step 2: Exact root cause recovery on a high-probability event.}} %

To translate the uniform consistency into exact recovery, define 
\[
\Delta
:=
\min_{\mathcal G\in[\widehat{\mathcal C}]}
\min_{r:\,X_r\in\mathcal R}
\left|\operatorname{PRiM}_r^{\mathcal G}\right|
=
\min_{\mathcal G\in[\widehat{\mathcal C}]}
\min_{r:\,X_r\in\mathcal R}
\frac{\left|S_r(\boldsymbol \delta_\mathcal{R}) - A_r^{\mathcal G}(\boldsymbol \delta_\mathcal{R})\right|}{\operatorname{std}(r_r^{\mathcal G})}.
\] 
By the non-absorption condition and $0 < \operatorname{std}(r_r^{\mathcal G}) < \infty$, the population minimum PRiM score margin for true root causes is strictly positive: $\Delta >0$. Conversely, for any non-root cause $X_j \notin \mathcal R$, its population PRiM score under the true DAG $\mathcal G^\star$ is exactly zero, \ie, $\operatorname{PRiM}_j^{\mathcal G^\star} = 0$.

We construct a high-probability event where the uniform estimation error is strictly bounded by half of this margin:
\[
\mathcal E_{n,m}
:=
\{\widehat{\mathcal C}=\mathcal C\}
\cap
\left\{e_{n,m}<\frac{\Delta}{2}\right\}.
\]
Since CPDAG estimation is consistent and $e_{n,m} \xrightarrow{p} 0$ by Step~1, this event occurs with probability tending to one, i.e., 
\[
\mathbb P(\mathcal E_{n,m}^\complement)
\le
\mathbb P(\widehat{\mathcal C}\ne\mathcal C)
+
\mathbb P\!\left(e_{n,m}\ge\frac{\Delta}{2}\right) \longrightarrow0.
\]

On $\mathcal E_{n,m}$, the sample scores are strictly separated. For the true root causes, the minimum sample score is bounded below by the population margin minus the estimation error:
\[
\begin{aligned}
\min_{\mathcal G\in[\widehat{\mathcal C}]}
\min_{r:\,X_r\in\mathcal R}
\left|
\widehat{\operatorname{PRiM}}_r^{\mathcal G}
\right|
&\ge
\min_{\mathcal G\in[\widehat{\mathcal C}]}
\min_{r:\,X_r\in\mathcal R}
\left|
\operatorname{PRiM}_r^{\mathcal G}
\right|
-e_{n,m}
\\
&=\Delta-e_{n,m},
\end{aligned}
\]
and for the non-root causes under the true DAG, the maximum sample score is bounded above by the estimation error alone:
\[
\begin{aligned}
\max_{j:\,X_j\notin\mathcal R}
\left|
\widehat{\operatorname{PRiM}}_j^{\mathcal G^\star}
\right|
&=
\max_{j:\,X_j\notin\mathcal R}
\left|
\widehat{\operatorname{PRiM}}_j^{\mathcal G^\star}
-
\operatorname{PRiM}_j^{\mathcal G^\star}
\right|
\\
&\le e_{n,m}.
\end{aligned}
\]
Crucially, on the event $\mathcal E_{n,m}$, we strictly have $\Delta - e_{n,m} > e_{n,m}$. This separates every root-cause score under any candidate DAG from every non-root-cause score under the true DAG. 

Below, we show that this strict empirical separation forces each algorithm to exactly recover the set of root causes $\mathcal R$ on $\mathcal E_{n,m}$.

\begin{itemize}
\item \textbf{\textit{Algorithm~\ref{alg:prim_standard}.}}

On $\mathcal E_{n,m}$, $\mathcal G^\star\in[\widehat{\mathcal C}]$ and
\[
\begin{aligned}
\min_{r:\,X_r\in\mathcal R}
\left|
\widehat{\operatorname{PRiM}}_r^{\mathcal G^\star}
\right|
&\ge
\Delta-e_{n,m}\\
&>
e_{n,m}\\
&\ge
\max_{j:\,X_j\notin\mathcal R}
\left|
\widehat{\operatorname{PRiM}}_j^{\mathcal G^\star}
\right|.
\end{aligned}
\]
Since $\#\mathcal R=k$, it follows that
\[
\widehat T^{\mathcal G^\star}=\mathcal R,
\qquad
\widehat L(\mathcal G^\star)\le e_{n,m}.
\]

For any candidate $\mathcal G\in[\widehat{\mathcal C}]$ satisfying $\widehat T^{\mathcal G}\ne\mathcal R$, equality of the two set cardinalities implies the existence of $X_r\in\mathcal R\setminus\widehat T^{\mathcal G}$. Consequently,
\[
\begin{aligned}
\widehat L(\mathcal G)
&=
\max_{i:\,X_i\notin\widehat T^{\mathcal G}}
\left|
\widehat{\operatorname{PRiM}}_i^{\mathcal G}
\right|
\\
&\ge
\left|
\widehat{\operatorname{PRiM}}_r^{\mathcal G}
\right|
\\
&\ge
\Delta-e_{n,m}
>
e_{n,m}
\ge
\widehat L(\mathcal G^\star).
\end{aligned}
\]
Thus, every minimizer of $\widehat L$ has selected root cause set $\mathcal R$, and
\[
\widehat{\mathcal R}
=
\widehat T^{\widehat{\mathcal G}}
=
\mathcal R.
\]

\medskip
\noindent

\item \textbf{\textit{Algorithm~\ref{alg:prim_local}.}}

By the local parent-set characterization of IDA \cite[Lemma~3.1]{maathuis2009estimating}, on $\mathcal E_{n,m} \subseteq \{\widehat{\mathcal C} = \mathcal C\}$, the locally valid candidate parent sets $\pi_i = Q \cup \operatorname{Pa}_{\widehat{\mathcal C}}(X_i)$ enumerated in Lines~3--5 of Algorithm~\ref{alg:prim_local} are exactly $\mathcal{P}_i(\widehat{\mathcal C})$. Consequently, the score set constructed in Line~7 is $\Theta_i = \left\{\widehat{\operatorname{PRiM}}_i(\pi_i) : \pi_i \in \mathcal{P}_i(\widehat{\mathcal C})\right\}$, and Line~10 yields
\[
\left|\widehat{\operatorname{PRiM}}_i\right|
=
\min_{\theta\in\Theta_i} |\theta|
=
\min_{\pi_i\in\mathcal{P}_i(\widehat{\mathcal C})}
\left|
\widehat{\operatorname{PRiM}}_i(\pi_i)
\right|.
\]

For every $X_r\in\mathcal R$ and $\pi_r\in\mathcal{P}_r(\widehat{\mathcal C})$, there exists $\mathcal G\in[\widehat{\mathcal C}]$ with $\pi_r=\operatorname{Pa}_{\mathcal G}(X_r)$. Therefore,
\[
|\operatorname{PRiM}_r(\pi_r)|
=
|\operatorname{PRiM}_r^{\mathcal G}|
\ge\Delta,
\]
and
\[
\begin{aligned}
\left|\widehat{\operatorname{PRiM}}_r\right|
&=
\min_{\pi_r\in\mathcal{P}_r(\widehat{\mathcal C})}
\left|
\widehat{\operatorname{PRiM}}_r(\pi_r)
\right|
\\
&\ge
\min_{\pi_r\in\mathcal{P}_r(\widehat{\mathcal C})}
\left|
\operatorname{PRiM}_r(\pi_r)
\right|
-e_{n,m}
\\
&\ge\Delta-e_{n,m}.
\end{aligned}
\]

For every $X_j\notin\mathcal R$, the true parent set $\pi_j^\star:=\operatorname{Pa}_{\mathcal G^\star}(X_j)$ belongs to $\mathcal{P}_j(\widehat{\mathcal C})$ and satisfies $\operatorname{PRiM}_j(\pi_j^\star)=0$. Thus,
\[
\begin{aligned}
0\le
\left|\widehat{\operatorname{PRiM}}_j\right|
&\le
\left|
\widehat{\operatorname{PRiM}}_j(\pi_j^\star)
\right|
\\
&=
\left|
\widehat{\operatorname{PRiM}}_j(\pi_j^\star)
-
\operatorname{PRiM}_j(\pi_j^\star)
\right|
\\
&\le e_{n,m}.
\end{aligned}
\]
It follows that 
\[
\min_{r:\,X_r\in\mathcal R}
\left|\widehat{\operatorname{PRiM}}_r\right|
\ge
\Delta-e_{n,m}
>
e_{n,m}
\ge
\max_{j:\,X_j\notin\mathcal R}
\left|\widehat{\operatorname{PRiM}}_j\right|.
\]
Hence, Line~12 of Algorithm~\ref{alg:prim_local}, $\widehat{\mathcal R} \leftarrow \operatorname{TopK}\bigl(\bigl\{\bigl|\widehat{\operatorname{PRiM}}_i\bigr|\bigr\}_{i=1}^p, k\bigr)$, selects the $k$ largest local scores and recovers $\widehat{\mathcal R} = \mathcal R$ exactly.
\end{itemize}
For either algorithm,
\[
\mathcal E_{n,m}
\subseteq
\{\widehat{\mathcal R}=\mathcal R\}.
\]
Consequently,
\[
\mathbb P(\widehat{\mathcal R}\ne\mathcal R)
\le
\mathbb P(\mathcal E_{n,m}^\complement)
\longrightarrow0
\qquad\text{as }n,m\to\infty,
\]
which proves the result.
\end{proof}

\subsection{Proof of Corollary~\ref{cor:single_sample_consistency}: Consistency with Fixed Number of Anomalous Samples}\label{proof of the:sample_consistency_fixed}

\begin{proof}
Let the abnormal sample size $m \ge 1$ be fixed. Recall from Step~1 of the proof of Theorem~\ref{the:consistency} that $\widehat{\Delta\mu}_i^{\mathcal{G}} := \bar{r}_i^{I,\mathcal{G}} - \bar{r}_i^{\mathcal{G}}$ and $\Delta\mu_i^{\mathcal{G}} := \mathbb{E}[r_i^{I,\mathcal{G}} - r_i^{\mathcal{G}}]$. Note first that the sample residual standard deviation $\widehat{\operatorname{std}}(r_i^{\mathcal{G}})$ depends solely on the observational data $\mathcal{D}_N$ and does not depend on $m$ or $\boldsymbol{\delta}$. Therefore, Equation~\eqref{eq:denominator_converge} in Step~1 of the proof of Theorem~\ref{the:consistency} continues to hold as $n \to \infty$, which by Slutsky's theorem implies
\[
\widehat{\operatorname{std}}(r_i^{\mathcal{G}}) \xrightarrow{p} \operatorname{std}(r_i^{\mathcal{G}}) > 0 \qquad \text{and} \qquad
\frac{\operatorname{std}(r_i^{\mathcal{G}})}{\widehat{\operatorname{std}}(r_i^{\mathcal{G}})} \xrightarrow{p} 1.
\]

Next, we bound the sample PRiM scores for non-root causes and true root causes. For any non-root cause $X_j \notin \mathcal{R}$ under the true DAG $\mathcal{G}^\star$, Lemma~1 gives $\Delta\mu_j^{\mathcal{G}^\star} = \mathbb{E}[r_j^{I,\mathcal{G}^\star} - r_j^{\mathcal{G}^\star}] = \delta_j=0$ and $\operatorname{PRiM}_j^{\mathcal{G}^\star} = 0$, so
\[
\left|\widehat{\operatorname{PRiM}}_j^{\mathcal{G}^\star}\right|
= \left|\widehat{\operatorname{PRiM}}_j^{\mathcal{G}^\star} - \operatorname{PRiM}_j^{\mathcal{G}^\star}\right|
= \frac{\left|\widehat{\Delta\mu}_j^{\mathcal{G}^\star} - \Delta\mu_j^{\mathcal{G}^\star}\right|}{\widehat{\operatorname{std}}(r_j^{\mathcal{G}^\star})}.
\]
For any true root cause $X_r \in \mathcal{R}$ and any $\mathcal{G} \in [{\mathcal C}]$, the reverse triangle inequality yields
\begin{equation}\label{eq:prim_hat}
\begin{aligned}
\left|\widehat{\operatorname{PRiM}}_r^{\mathcal{G}}\right|
&= \frac{\left|\widehat{\Delta\mu}_r^{\mathcal{G}}\right|}{\widehat{\operatorname{std}}(r_r^{\mathcal{G}})}
\ge \frac{\left|\Delta\mu_r^{\mathcal{G}}\right| - \left|\widehat{\Delta\mu}_r^{\mathcal{G}} - \Delta\mu_r^{\mathcal{G}}\right|}{\widehat{\operatorname{std}}(r_r^{\mathcal{G}})} \\
&= \left|\operatorname{PRiM}_r^{\mathcal{G}}\right| \frac{\operatorname{std}(r_r^{\mathcal{G}})}{\widehat{\operatorname{std}}(r_r^{\mathcal{G}})} - \frac{\left|\widehat{\Delta\mu}_r^{\mathcal{G}} - \Delta\mu_r^{\mathcal{G}}\right|}{\widehat{\operatorname{std}}(r_r^{\mathcal{G}})}.
\end{aligned}
\end{equation}
By Markov's inequality and conditions~2)--3) of Assumption~\ref{ass:few_sample_scaling}, for every $i \in [p]$ and $\mathcal{G} \in [{\mathcal C}]$, the numerator error Equation \eqref{eq:numerator_converge} satisfies 
\begin{equation}\label{eq:error_slow}
\begin{aligned}
&\left|\widehat{\Delta\mu}_i^{\mathcal{G}} - \Delta\mu_i^{\mathcal{G}}\right|\\
&\le \frac{1}{m}\sum_{t=1}^{m}\left|r_{it}^{I,\mathcal{G}} - \mathbb{E}[r_i^{I,\mathcal{G}}]\right|
+ \left|\frac{1}{n}\sum_{\ell=1}^{n} r_{i\ell}^{\mathcal{G}}\right|
+ H_{i,N}^{\mathcal{G}} + H_{i,I}^{\mathcal{G}} \\
&= o_p\bigl(\Delta(\boldsymbol{\delta}_\mathcal{R})\bigr) + o_p(1) + o_p(1) + o_p\bigl(\Delta(\boldsymbol{\delta}_\mathcal{R})\bigr) \\
&= o_p\bigl(\Delta(\boldsymbol{\delta}_\mathcal{R})\bigr).
\end{aligned}
\end{equation}
Since $\widehat{\operatorname{std}}(r_i^{\mathcal{G}}) \xrightarrow{p} \operatorname{std}(r_i^{\mathcal{G}}) > 0$ and $[{\mathcal C}]$ is finite, by Equation \eqref{eq:error_slow}, Slutsky's theorem and a finite union bound imply that 
\[
\widetilde{e}_{n,m} := \max_{i \in [p],\, \mathcal{G} \in [{\mathcal C}]} \frac{\left|\widehat{\Delta\mu}_i^{\mathcal{G}} - \Delta\mu_i^{\mathcal{G}}\right|}{\widehat{\operatorname{std}}(r_i^{\mathcal{G}})} = o_p\bigl(\Delta(\boldsymbol{\delta}_\mathcal{R})\bigr).
\]
Note that the same bound applies to every local score $\widehat{\operatorname{PRiM}}_i(\pi_i)$ with $\pi_i \in \mathcal{P}_i({\mathcal C})$ in Algorithm~\ref{alg:prim_local}, since each $\pi_i = \operatorname{Pa}_{\mathcal{G}}(X_i)$ for some $\mathcal{G} \in [{\mathcal C}]$. Therefore, the high-probability event
\[
\begin{aligned}
\widetilde{\mathcal{E}}_{n,m}
:=\;& \{\widehat{\mathcal{C}} = \mathcal{C}\}
\cap \left\{
\min_{\substack{i \in [p],\\
\mathcal{G} \in [{\mathcal C}]}}
\frac{\operatorname{std}(r_i^{\mathcal{G}})}
{\widehat{\operatorname{std}}(r_i^{\mathcal{G}})}
> \frac{3}{4}
\right\}\\
&\cap \left\{
\widetilde{e}_{n,m}
< \frac{\Delta(\boldsymbol{\delta}_\mathcal{R})}{4}
\right\}
\end{aligned}
\]
satisfies $\mathbb{P}(\widetilde{\mathcal{E}}_{n,m}) \to 1$ as $n \to \infty$ and $\Delta(\boldsymbol{\delta}_\mathcal{R}) \to \infty$. On $\widetilde{\mathcal{E}}_{n,m}$, by Equation \eqref{eq:prim_hat}, every true root cause $X_r \in \mathcal{R}$ under any $\mathcal{G} \in [\widehat{\mathcal C}]$ satisfies
\[
\left|\widehat{\operatorname{PRiM}}_r^{\mathcal{G}}\right| \ge \frac{3}{4}\Delta(\boldsymbol{\delta}_\mathcal{R}) - \frac{1}{4}\Delta(\boldsymbol{\delta}_\mathcal{R}) = \frac{\Delta(\boldsymbol{\delta}_\mathcal{R})}{2},
\]
whereas every non-root cause $X_j \notin \mathcal{R}$ under the true DAG $\mathcal{G}^\star$ satisfies
\[
\left|\widehat{\operatorname{PRiM}}_j^{\mathcal{G}^\star}\right| \le \widetilde{e}_{n,m} < \frac{\Delta(\boldsymbol{\delta}_\mathcal{R})}{4}.
\]
Since $\Delta(\boldsymbol{\delta}_\mathcal{R})/2 > \Delta(\boldsymbol{\delta}_\mathcal{R})/4$, the exact same argument as in Step~2 of the proof of Theorem~\ref{the:consistency} ensures $\widetilde{\mathcal{E}}_{n,m} \subseteq \{\widehat{\mathcal{R}} = \mathcal{R}\}$, and hence $\mathbb{P}(\widehat{\mathcal{R}} = \mathcal{R}) \to 1$.
\end{proof}

\section{Supplementary Simulation Results for Section \ref{sec:synthetic-data}}\label{app:simulation}

\begin{figure*}[ht]
    \centering
    \subfloat[Linear Gaussian SEMs]{%
        \includegraphics[
            width=\textwidth,
            trim={0.2cm 1.9cm 0 0},
            clip
        ]{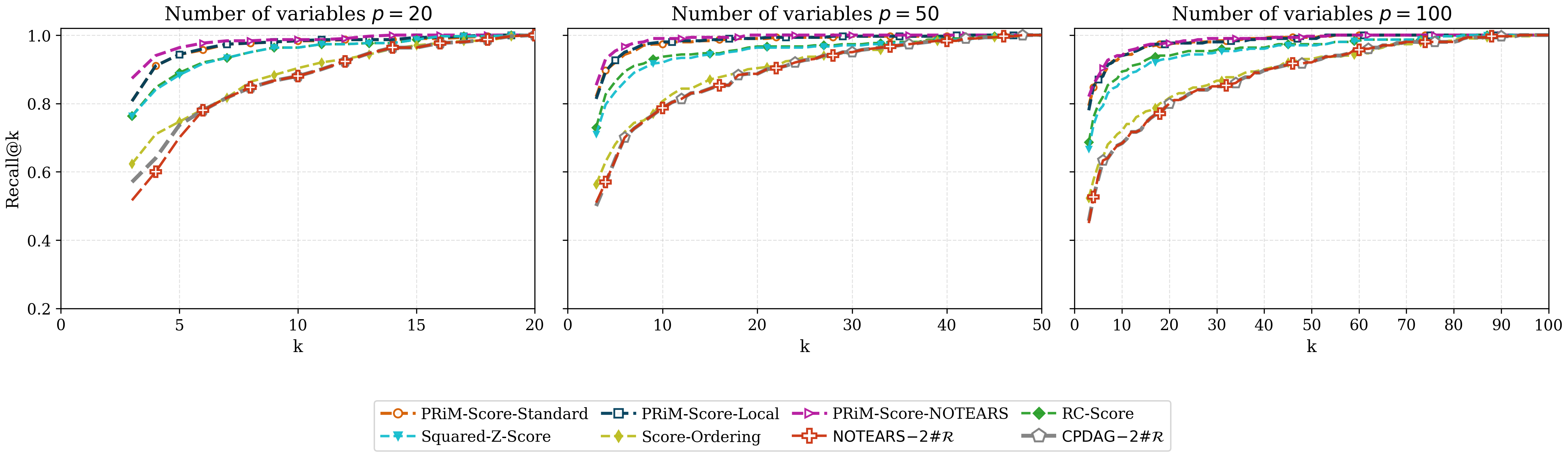}%
        \label{fig:recall_by_dimension_linear}%
    }\\
    \subfloat[Nonlinear Gaussian SEMs]{%
        \includegraphics[
            width=\textwidth,
            trim={0cm 1.9cm 0 0},
            clip
        ]{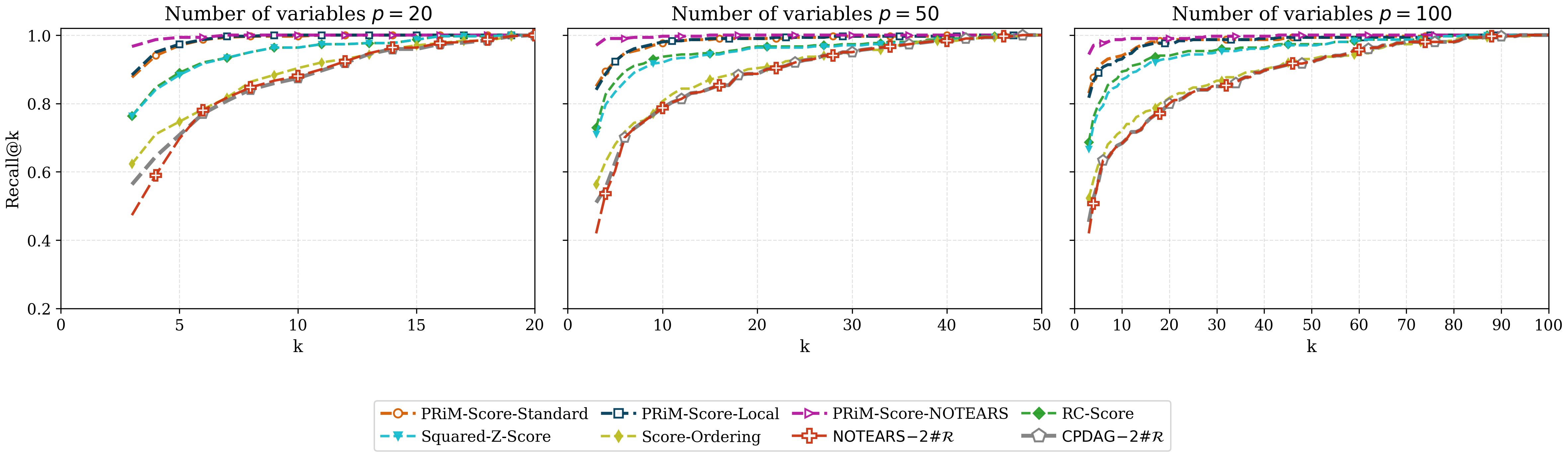}%
        \label{fig:recall_by_dimension_nonlinear}%
    }\\
    \includegraphics[width=0.8\textwidth]{Figures/legend.png}
    \caption{Recall@$k$ comparison of different methods across varying graph dimensions $p \in \{20, 50, 100\}$ under (a)~linear and (b)~nonlinear Gaussian SEMs ($d = 3$, $n = 500$, $m = 10$, $\#\mathcal{R} = 3$, $\delta = 1.5$).}
    \label{fig:recall_by_dimension}
\end{figure*}

In this subsection, we present three sets of supplementary simulation experiments: (1)~scalability across varying graph dimensions, (2)~an ablation study on causal structural knowledge, and (3)~additional comparisons under linear and nonlinear SEMs with non-Gaussian (Laplace) noise.

\subsection{\textbf{Scalability Across Graph Dimensions}}

To assess how ranking accuracy changes with graph dimension, we vary $p\in\{20,50,100\}$ under linear and nonlinear Gaussian SEMs on Erd{\H{o}}s-R{\'e}nyi DAGs ($d=3$). We fix $n=500$, $m=10$, $\#\mathcal{R}=3$, $\delta=1.5$, $\varepsilon_i\sim\mathcal{N}(0,1)$, and $b_i=0.5$. Results are averaged over 100 trials comprising 10 independent DAGs and 10 root-cause sets per DAG. 

\textbf{Results.} Figure~\ref{fig:recall_by_dimension} shows that the PRiM-score variants generally achieve higher Recall@$k$ than the baselines, particularly at small $k$. In the linear setting, the three PRiM-score variants perform similarly at $p=100$, with Recall@$3$ around $0.80$. In the nonlinear setting, \texttt{PRiM-Score-Standard} and \texttt{PRiM-Score-Local} remain closely aligned, both exceeding $0.83$ in Recall@$3$ at $p=100$; \texttt{PRiM-Score-NOTEARS} achieves Recall@$3$ above $0.95$ at all three dimensions. By contrast, the competing methods exhibit a more pronounced decline in Recall@$k$ as $p$ increases, particularly for small values of $k$: at $p = 100$, \texttt{RC-Score} and \texttt{Squared-Z-Score} drop below $0.70$ at $k = 3$, whereas \texttt{Score-Ordering}, \texttt{NOTEARS-2$\#\mathcal{R}$}, and \texttt{CPDAG-2$\#\mathcal{R}$} fall to around $0.43$–$0.55$. These results demonstrate that the PRiM-score framework scales robustly to higher-dimensional causal graphs under both linear and nonlinear mechanisms. 

\newpage

\subsection{\textbf{Ablation Study on Structural Knowledge}}

To disentangle the effect of causal structure estimation from that of the PRiM-score itself and to verify our identifiability results, we conduct an ablation study under the nonlinear Gaussian SEM with $p = 50$, $d = 3$, $n = 500$, $m = 10$, $\delta = 1.5$, and $\#\mathcal{R} = 3$. Specifically, we evaluate both Algorithm~\ref{alg:prim_standard} (\texttt{Standard}) and Algorithm~\ref{alg:prim_local} (\texttt{Local}) under three levels of structural knowledge: (i)~the ground-truth DAG $\mathcal{G}^\star$ (\texttt{True DAG}, corresponding to Theorem~\ref{the:identifiability_known_dag}), (ii)~the ground-truth CPDAG $\mathcal{C}$ (\texttt{True CPDAG}, corresponding to Theorem~\ref{thm:identifiability_unknown_dag} and Corollary~\ref{cor:local_identifiability}), and (iii)~the CPDAG $\widehat{\mathcal{C}}$ estimated from observational data (\texttt{Estimated CPDAG}).

\begin{figure}[!ht]
    \centering
    \includegraphics[
        width=0.7\linewidth,
        trim={0cm 0.1cm 0cm 0.05cm},
        clip
    ]{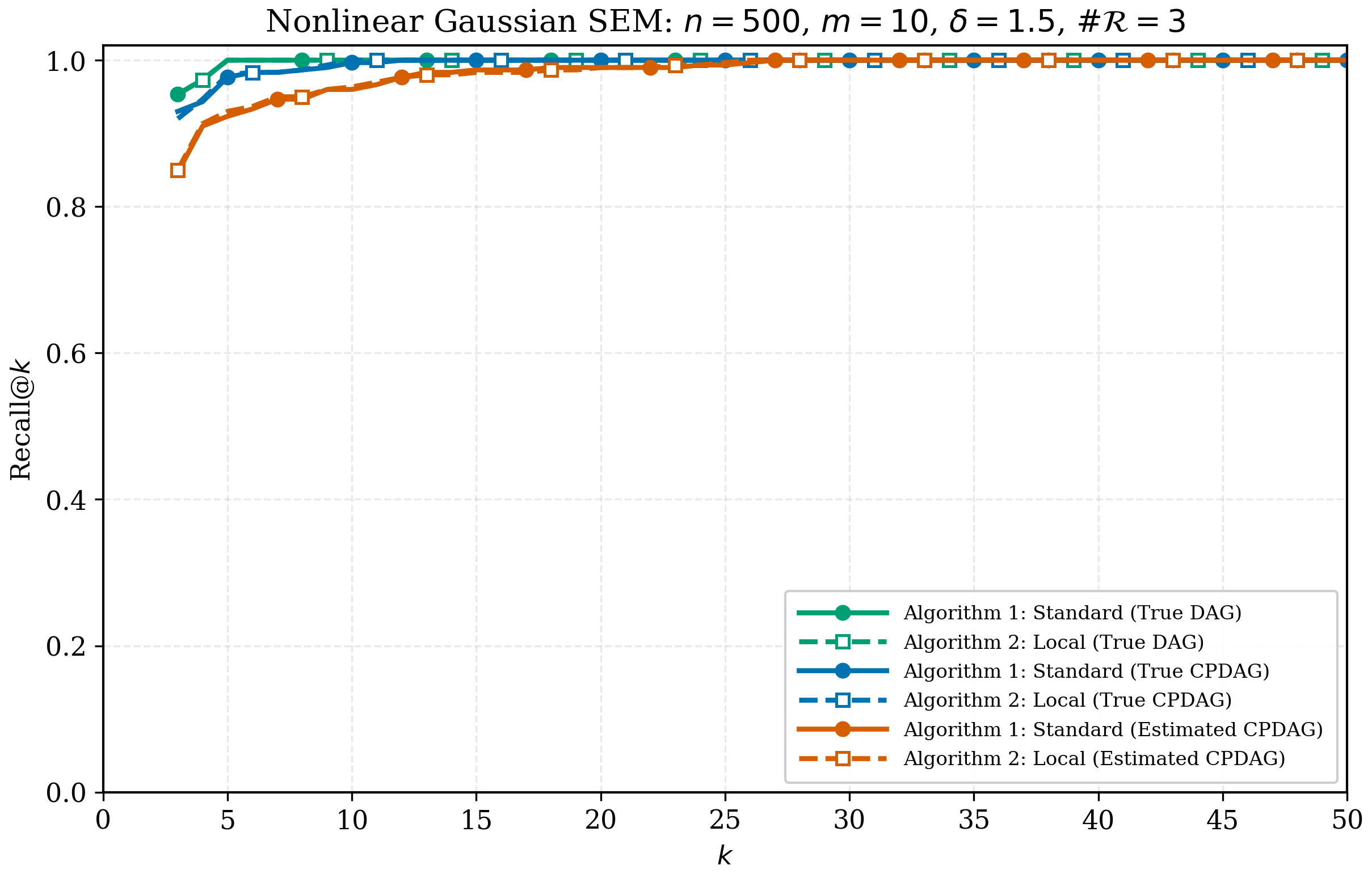}
    \caption{Recall@$k$ comparison of Algorithm~\ref{alg:prim_standard} (Standard) and Algorithm~\ref{alg:prim_local} (Local) under different levels of causal structural knowledge (True DAG, True CPDAG, and Estimated CPDAG) for nonlinear Gaussian SEMs ($p = 50$, $d = 3$, $n = 500$, $m = 10$, $\delta = 1.5$, $\#\mathcal{R} = 3$).}
    \label{fig:ablation_oracle}
\end{figure}
\textbf{Results.} As shown in Figure~\ref{fig:ablation_oracle}, four key observations emerge. First, under \texttt{True DAG}, both algorithms achieve a Recall@3 above $0.95$ and reach perfect recall by $k = 5$. Second, moving from \texttt{True DAG} to \texttt{True CPDAG} incurs only a negligible drop in Recall@$k$ (exceeding $0.92$ at $k = 3$ and reaching $1.0$ around $k = 10$), empirically supporting that root-cause identifiability is preserved within the Markov equivalence class without knowing the exact DAG. Third, the performance gap between \texttt{True CPDAG} and \texttt{Estimated CPDAG} (which still attains around $0.85$ at $k = 3$ and rapidly approaches $1.0$) indicates that finite-sample errors in the unknown-graph setting arise primarily from CPDAG estimation rather than the PRiM-score mechanism itself. Finally, across all three structural settings, \texttt{Algorithm~1 (Standard)} and \texttt{Algorithm~2 (Local)} produce nearly indistinguishable curves, also validating that local parent-set enumeration preserves the accuracy of global MEC enumeration. 

\subsection{\textbf{More simulation results with Non-Gaussian noise}}
Here, we present additional simulation results under both linear and nonlinear SEMs with Laplace noise to evaluate the performance of the proposed methods in non-Gaussian settings. Unless otherwise specified, we set $p=50$, $d=3$, 
and $m=10$. As in the main text, we consider four experimental settings, using 
$\varepsilon_* \sim \operatorname{Laplace}(0,\sqrt{v_*/2})$ with $v_* \sim U(0.5,2)$ for the first two settings and $\varepsilon_* \sim \operatorname{Laplace}(0,1/\sqrt{2})$ for the remaining two: 

\begin{itemize}
    \item varying the normal observational sample size $n \in \{500,1500,2000\}$ with $\#\mathcal{R}=3$ and $\delta_{*}=1.5$; 
    \item varying the number of root causes $\#\mathcal{R} \in \{1,5,10\}$ with $n=1000$ and $\delta_{*} =1.5$; 
    \item varying the intervention strength $\delta_{*} \in \{1,1.5,2\}$ with $\#\mathcal{R}=3$ and $n=1000$; 
    \item varying the interventional sample size $m \in \{1, 5, 20\}$ with $n=1000$, $\#\mathcal{R}=3$, and $\delta_{*}=3$. 
\end{itemize}

\begin{figure*}[!tp]
    \centering

    \subfloat[
        Varying the observational sample size $n$
        \label{fig:linear_laplace_normal_size}
    ]{
        \includegraphics[
            width=\textwidth,
            trim={0.2cm 1.9cm 0 0},
            clip
        ]{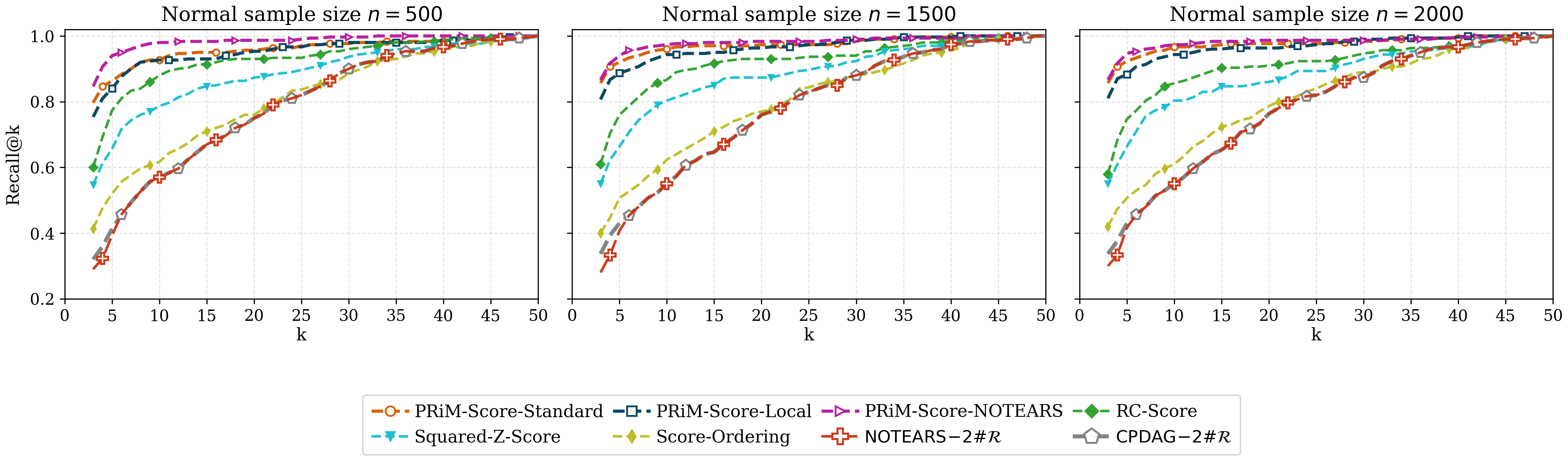}
    }
    \vspace{1em}
    \subfloat[
        Varying the number of root causes $\#\mathcal{R}$
        \label{fig:linear_laplace_roots}
    ]{
        \includegraphics[
            width=\textwidth,
            trim={0.2cm 1.9cm 0 0},
            clip
        ]{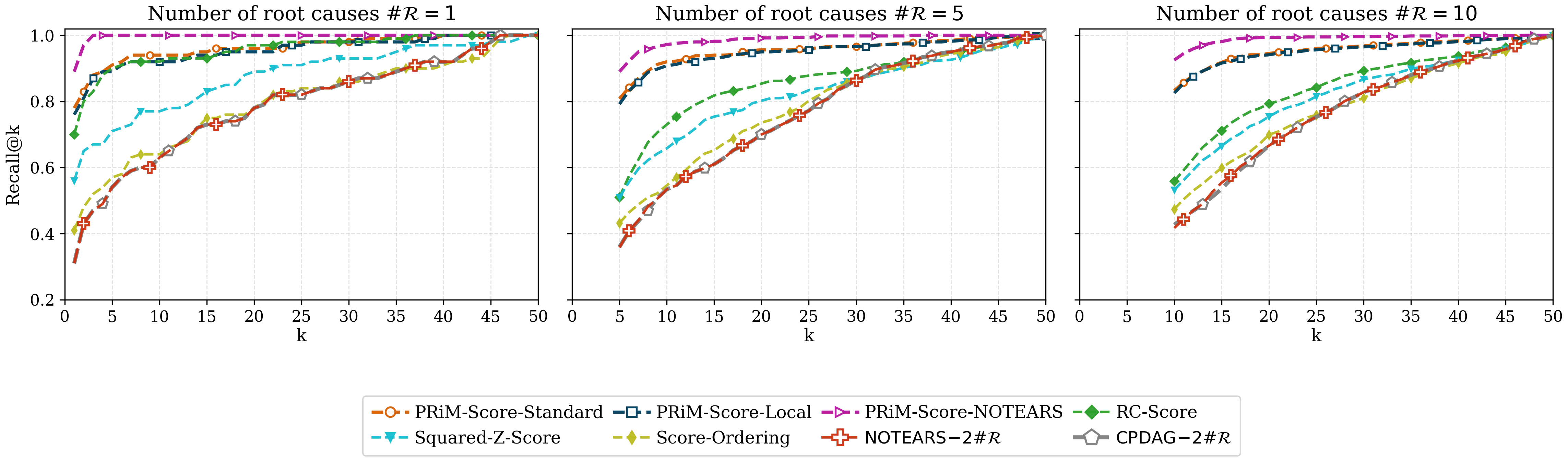}
    }
    \vspace{1em}
    \subfloat[
        Varying the intervention strength $\delta$
        \label{fig:linear_laplace_delta}
    ]{
        \includegraphics[
            width=\textwidth,
            trim={0.2cm 1.9cm 0 0},
            clip
        ]{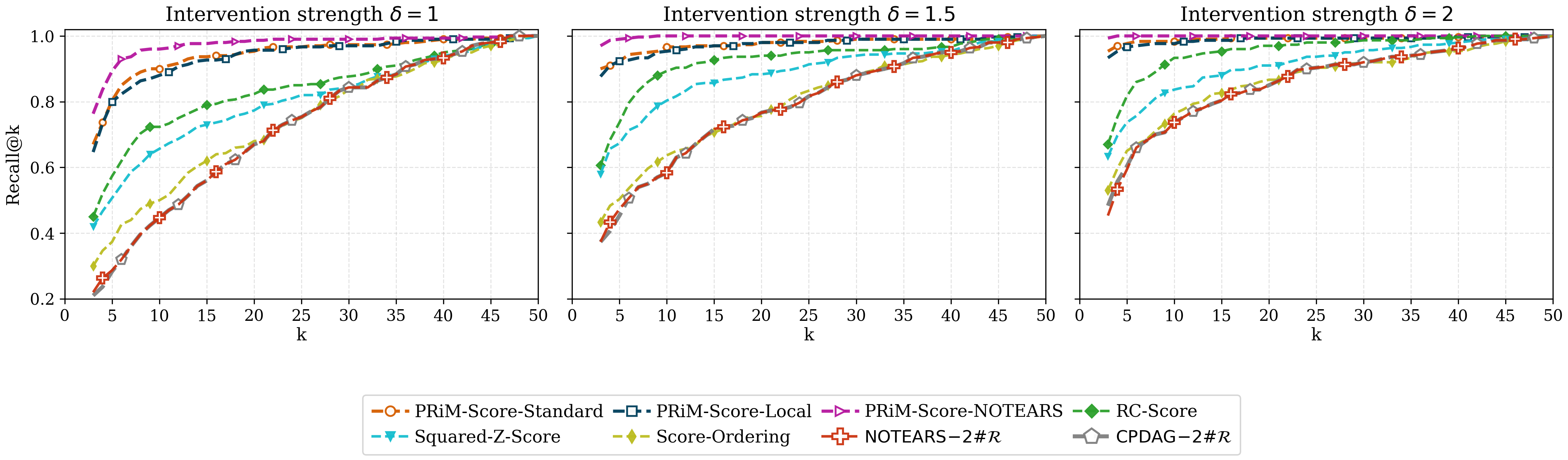}
    }
    \vspace{1em}
    \subfloat[
        Varying the number of anomalous samples $m$
        \label{fig:linear_laplace_abnormal}
    ]{
        \includegraphics[
            width=\textwidth,
            trim={0.2cm 1.9cm 0 0},
            clip
        ]{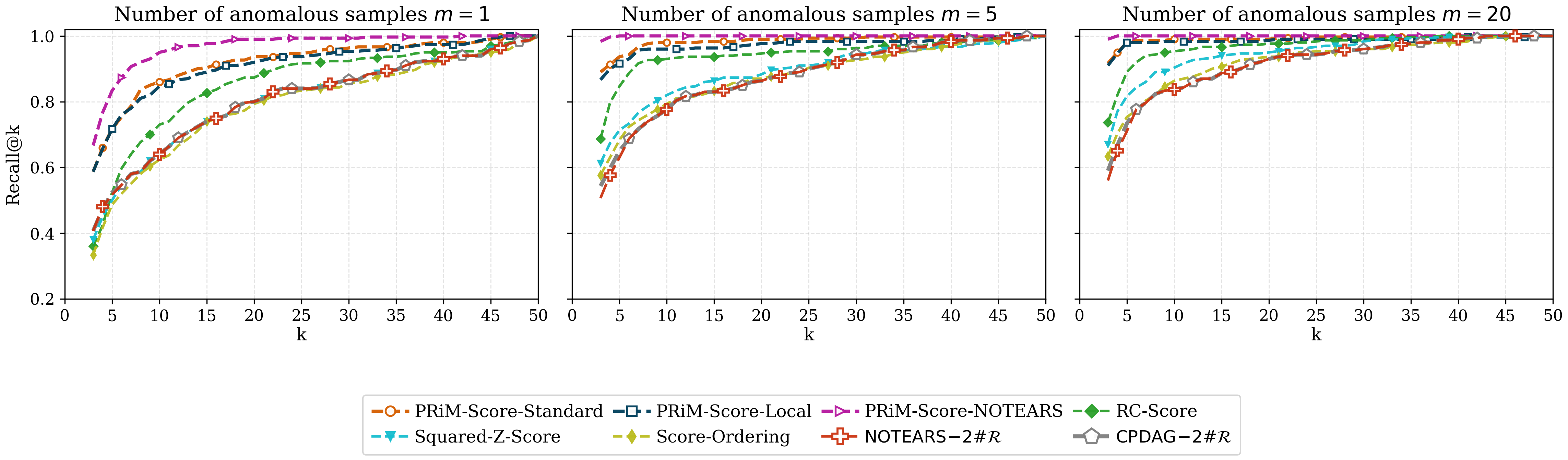}
    }

    \vspace{0.5em}

    \includegraphics[width=0.8\textwidth]{Figures/legend.png}

    \caption{Recall@$k$ comparison of different methods under linear Laplace SEMs with varying observational sample sizes, numbers of root causes, intervention strengths, and numbers of anomalous samples.}
    \label{fig:recall_linear_laplace}
\end{figure*}

\begin{figure*}[!tp]
    \centering
    \subfloat[
        Varying the observational sample size $n$
        \label{fig:nonlinear_laplace_normal_size}
    ]{
        \includegraphics[
            width=\textwidth,
            trim={0.2cm 1.9cm 0 0},
            clip
        ]{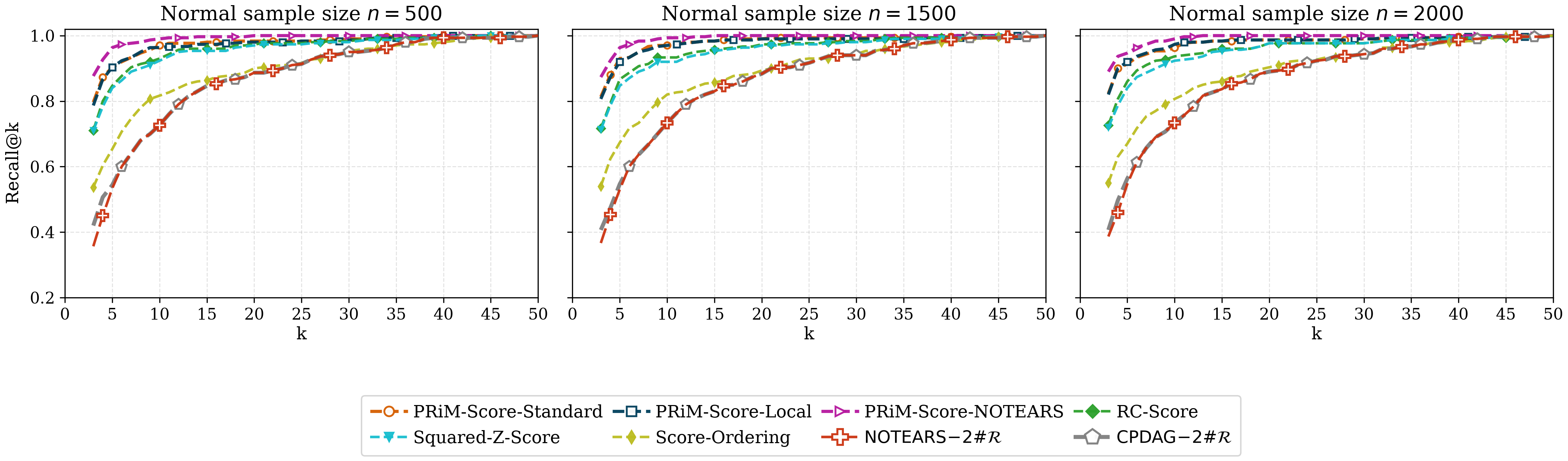}
    }
    \vspace{1em}
    \subfloat[
        Varying the number of root causes $\#\mathcal{R}$
        \label{fig:nonlinear_laplace_roots}
    ]{
        \includegraphics[
            width=\textwidth,
            trim={0.2cm 1.9cm 0 0},
            clip
        ]{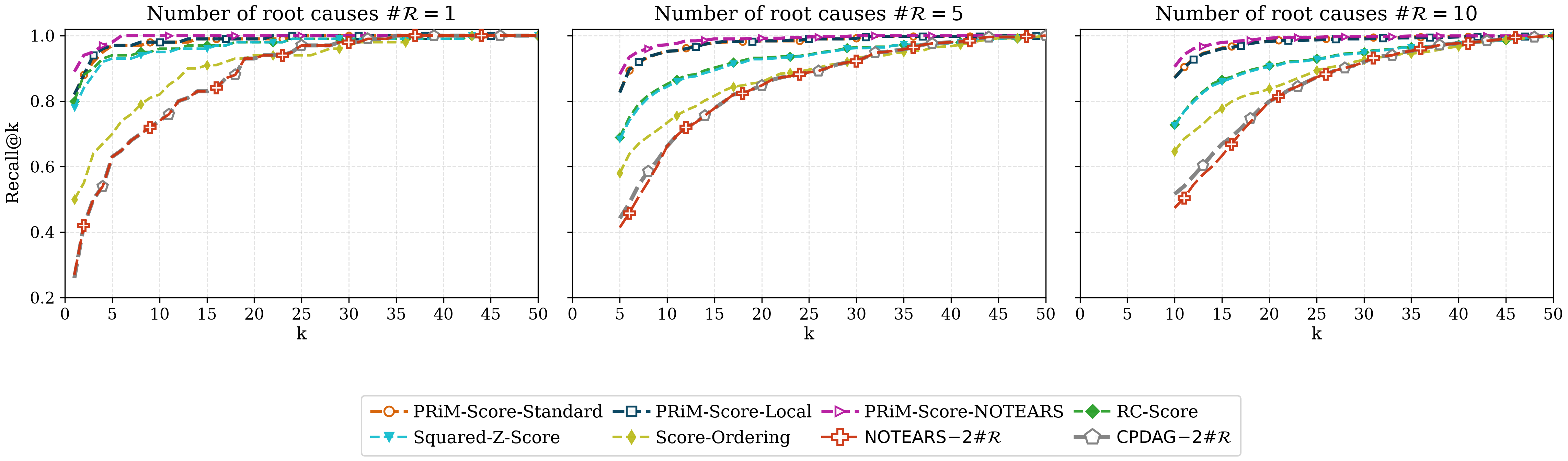}
    }
    \vspace{0.2em}
    \subfloat[
        Varying the intervention strength $\delta$
        \label{fig:nonlinear_laplace_delta}
    ]{
        \includegraphics[
            width=\textwidth,
            trim={0.2cm 1.9cm 0 0},
            clip
        ]{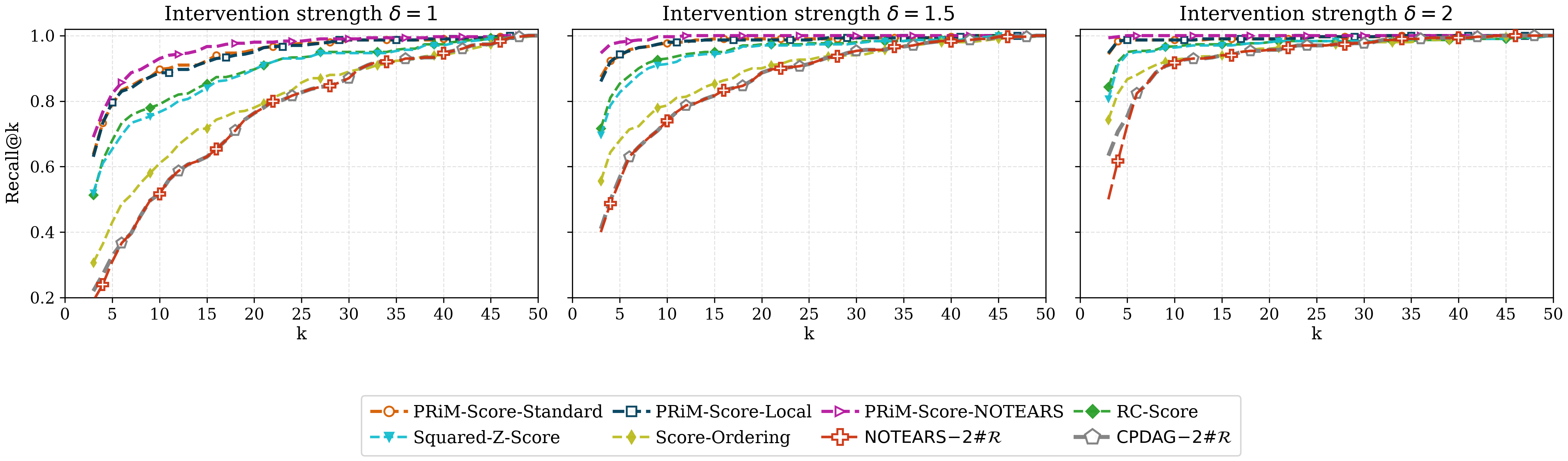}
    }
    \vspace{0.2em}
    \subfloat[
        Varying the number of anomalous samples $m$
        \label{fig:nonlinear_laplace_abnormal}
    ]{
        \includegraphics[
            width=\textwidth,
            trim={0.2cm 1.9cm 0 0},
            clip
        ]{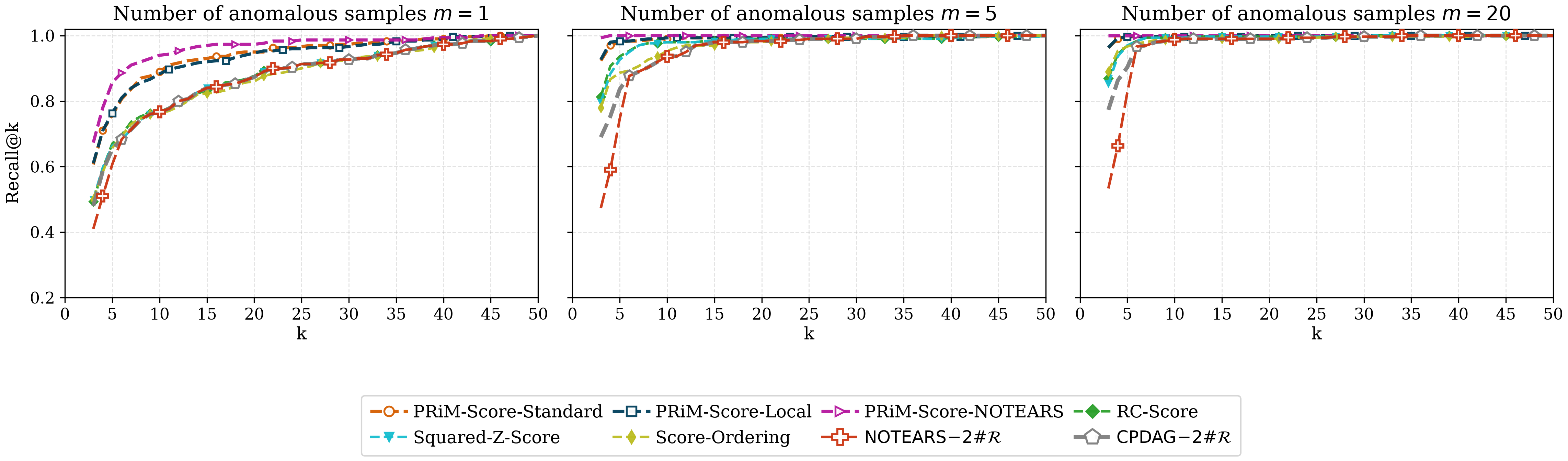}
    }
    \vspace{0.5em}
    \includegraphics[
        width=0.8\textwidth
    ]{Figures/legend.png}

    \caption{Recall@$k$ comparison of different methods
    under nonlinear Laplace SEMs with varying
    observational sample sizes, numbers of root causes,
    intervention strengths, and numbers of anomalous samples.}
    \label{fig:recall_nonlinear_laplace}
\end{figure*}

\textbf{Results.} Figures~\ref{fig:recall_linear_laplace} and~\ref{fig:recall_nonlinear_laplace} present the Recall@\(k\) curves under linear and nonlinear SEMs with Laplace noise, respectively, across varying observational sample sizes \(n\), numbers of root causes \(\#\mathcal{R}\), intervention strengths \(\delta\), and numbers of anomalous samples \(m\). Overall, all PRiM-score variants consistently outperform the baseline methods (\texttt{RC-Score}, \texttt{Squared-Z-Score}, \texttt{Score-Ordering}, and the graph-based traversal baselines) across all scenarios. Specifically, \texttt{PRiM-Score-Standard} and \texttt{PRiM-Score-Local} exhibit nearly identical Recall@$k$ curves, both slightly below that of \texttt{PRiM-Score-\allowbreak NOTEARS}, which generally achieves the best performance. The advantage of the PRiM-score family is most pronounced at small ranks \(k\) and under multiple root causes, indicating that true root causes are reliably concentrated near the top of the rankings. Moreover, consistent with our asymptotic theory, the performance of the proposed methods steadily improves as \(\delta\) or \(m\) increases, approaching nearly perfect recall at small \(k\) when \(\delta = 2\) or \(m = 20\), while remaining competitive even in the single-sample regime \(m = 1\). Together, these results confirm the effectiveness and robustness of the PRiM-score framework under non-Gaussian noise across both linear and nonlinear causal mechanisms.

\end{document}